\documentclass[12pt]{article}

\AtBeginDocument{%
   \setlength\abovedisplayskip{0.05in}
   \setlength\belowdisplayskip{0.08in}}

\usepackage[onehalfspacing]{setspace}

\makeatletter
\renewcommand\@footnotetext[1]{%
  \insert\footins{%
    \reset@font\footnotesize
    \interlinepenalty\interfootnotelinepenalty
    \splittopskip\footnotesep
    \splitmaxdepth \dp\strutbox \floatingpenalty \@MM
    \hsize\columnwidth \@parboxrestore
    {\setstretch{1.0}\protect\@makefntext{%
      \rule{\z@}{\footnotesep}\ignorespaces#1}}}}
\makeatother

\usepackage{geometry}
\usepackage{enumitem}
\usepackage{lineno}
\usepackage{booktabs}
\usepackage{amssymb}
\usepackage{amsmath}
\usepackage{amsthm}
\usepackage{caption}
\usepackage{epsfig}
\usepackage{graphicx}
\usepackage{graphics}
\usepackage{float}
\usepackage{subfigure}
\usepackage{multirow}
\usepackage{xcolor}
\usepackage{lineno}
\usepackage{fullpage}
\usepackage[normalem]{ulem} 
\usepackage{makeidx}
\usepackage{xspace}
\usepackage{wrapfig}
\usepackage{lscape}
\usepackage{mathrsfs}
\usepackage{adjustbox}
\usepackage{multirow}
\usepackage{varwidth}
\usepackage{rotating}
\usepackage{lscape}
\usepackage[x11names,dvipsnames]{xcolor}
\usepackage{tikz}
\usetikzlibrary{automata, positioning}
\usepackage[bottom]{footmisc}
\usepackage[colorlinks,citecolor=darkblue,urlcolor=darkblue,linkcolor=darkblue]{hyperref} 
\makeindex
\newtheorem{theorem}{Theorem}
\newtheorem{axiom}{Axiom}

\newtheorem{corollary}{Corollary}

\newtheorem{lemma}{Lemma}

\newtheorem{proposition}{Proposition}
\newtheorem{definition}{Definition}

\newtheorem{obs}{Observation}

\definecolor{purple}{rgb}{0.6, 0.4, 0.8}
\definecolor{darkred}{rgb}{1, 0.1, 0.3}
\definecolor{darkblue}{rgb}{0.0, 0.0, 0.55}
\definecolor{darkgreen}{rgb}{0,0.6,0.5}
\definecolor{forestgreen}{rgb}{0.0, 0.46, 0.37}
\definecolor{bittersweet}{rgb}{1.0, 0.44, 0.37}
\definecolor{navy}{rgb}{0.0, 0.0, 0.55}
\definecolor{brown}{rgb}{0.53, 0.18, 0.09}
\definecolor{Green}{rgb}{0.0, 0.47, 0.44}

\newcommand {\mm}[1] {\ifmmode{#1}\else{\mbox{$#1$}}\fi}

\newcommand\E{\mathbb{E}}
\newcommand\Proba{\mathbb{P}}
\newcommand\R{\mathbb{R}}

\usepackage{dsfont}

\newcommand{\KL}{D_{\mathrm{KL}}}

\usepackage{sectsty}
\sectionfont{\centering\Large}
\subsectionfont{\large}
\usepackage{fancyhdr}
\usepackage{natbib}

\usepackage{pst-node, pst-plot, pst-poly}
\usepackage{rotating}

\usepackage{tikz}
\usepackage{pstricks}
\usepackage{tikz-cd}
\usepackage{siunitx}
\usepackage{pgfplots}
\usepgfplotslibrary{fillbetween}
\usepackage{algorithm}
\usepackage{algorithmic}
\usepackage{bbm}
\usepackage{csquotes}

\usepackage{scalerel}
\usetikzlibrary{shapes,arrows,trees,calc}
\pgfplotsset{compat=1.12}
\newcommand{\ThetaS}{\Theta}
\newcommand{\one}{\mathbf 1}
\newcommand{\Var}{\operatorname{Var}}
\newcommand{\Tr}{\operatorname{tr}}

\newcommand{\cQ}{\mathcal Q}
\newcommand{\cW}{\mathcal W}
\newcommand{\cH}{\mathcal H_0}

\usetikzlibrary{trees}
\allowdisplaybreaks 
\begin{document}

\title{ \vspace{-3.9em}
\mbox{\small\bf\MakeUppercase{Network-based Information Costs}}\footnote{I am very grateful to Stephen Morris for his support and guidance throughout this project.
}
\vspace{-0.5em}
}
\author{\small\MakeUppercase{Florian Mudekereza}\footnote{Department of Economics, MIT, \href{mailto:florianm@mit.edu}{\texttt{\footnotesize florianm@mit.edu}}.}}
\date{}

\maketitle
\thispagestyle{empty}
\setcounter{page}{0}
\vspace{-0.3in}

\begin{abstract}
We introduce \textit{perceptual topology}, represented by a network over states, to model how the cost of acquiring information depends on which states are difficult to distinguish. Combining this structure with a measure of statistical precision, we axiomatize a tractable cost function. Changing incentives in one state influences behavior in perceptually related states, so states with identical payoffs and prior probabilities can induce different decisions. Greater perceptual difficulty can deter learning at low stakes and sustain decision errors even when stakes are high. We explore applications to perceptual tasks, route-choice problems, and regime-change games.
\end{abstract}

\begin{quote}
\noindent\footnotesize   \textit{Behind each complex system there is an intricate network that encodes the interactions between the system's components.}\hfill-- \citet[][p. 6]{network16}
\end{quote}

\section{Introduction}

When making decisions under uncertainty, economic agents often need to distinguish among possible states of the world, and some of these distinctions can be harder to make than others. Consider a physician deciding how to treat a new patient.
Two questions arise: which medical conditions must be
distinguished to determine the appropriate treatment,
and how accurately must they be distinguished?
Conditions with similar symptoms can require considerable
effort to tell apart, while the consequences of an incorrect diagnosis
determine how much information is worth acquiring. Experimental evidence in psychophysics suggests that
both the perceptual similarity of states and economic incentives matter for
decision accuracy \citep{Woodford2020,DeanNeligh2023}.
We axiomatize a tractable model of information
costs that relates the difficulty of distinguishing states to
the accuracy with which those distinctions are made. 

\par In many applied settings, networks organize the relations among economic objects or entities, such as individuals, firms, and products
\citep{Jackson2014}, and these relations can affect
how decision makers acquire and use information.  
For example, \citet{CohenFrazzini2008}
show that economic links among firms matter for understanding
investor inattention and the response of asset prices to news,
while \citet{MasatliogluSuleymanov2021} study consumer search
among products organized in a network, and \citet{xiong2025pricing} study how a monopolist strategically acquires information from networked consumers with correlated preferences. We bring this perspective to the theory of costly information
acquisition by representing the relations among
unknown states as a network, which we call the
\textit{perceptual topology} of the state space.
Its links identify directly confusable states,
and their weights measure the difficulty of
distinguishing them. In the physician's example, the nodes represent the medical
conditions and links arise when similar
symptoms or medical histories make some conditions
difficult to tell apart. 

\par Given the perceptual topology, we study a standard
costly-information-acquisition problem: before choosing an action, the decision maker acquires information by selecting a Blackwell experiment---an information structure that specifies the probabilities of receiving different signals in each state. The experiment determines how much the decision maker learns about state-dependent quantities of interest, such as the benefits of a medical
treatment, prices, or the returns to an investment.
We measure the information supplied by an experiment
using key ideas from regression analysis. Think of the
physician as a statistician who uses diagnostic signals
to predict the effectiveness of each available treatment. The fitted values of these regressions explain some of the variation in treatment effectiveness across medical conditions.  The ratio of explained to unexplained variation is a familiar measure of statistical precision called a signal-to-noise ratio. We extend this measure to account for the fact that an experiment can predict several state-dependent quantities simultaneously and refer to it as the experiment's \textit{predictive precision}.

\par The proposed information cost combines the topology and the experiment into a price-times-quantity representation. In this interpretation, the perceptual topology
determines the prices of state distinctions, the experiment
determines the quantities of predictive precision supplied to
them, and the total cost adds all the local expenditures.

\par The perceptual topology shapes  the demand for
information and behavior. Acquiring information has positive net value once
stakes exceed a threshold, which is increasing in
perceptual difficulty. Higher stakes increase 
the instrumental value of the optimal experiment per unit
of stakes and the resources devoted to acquiring it,
while greater difficulty in distinguishing two states
reduces the precision devoted to that distinction.
Moreover, incentives in one state influence behavior in
all perceptually connected states, so states with identical
payoffs and prior probabilities can induce different behavior.

\par These effects matter for the effectiveness of economic
incentives in improving decisions. Our model predicts that increasing incentives eliminates decision errors more slowly
than under other information costs in the literature. In symmetric
binary decision problems, mistakes decline at an
inverse-square-root rate as stakes increase, compared
with exponential and inverse-linear rates under
Shannon costs and \citeauthor{PomattoStrackTamuz2023}'s (\citeyear{PomattoStrackTamuz2023}) log-likelihood-ratio (LLR)
costs, respectively. This difference extends beyond high stakes: after the three costs are calibrated
to generate the same accuracy at a given stake level,
our model predicts a smaller improvement in decision accuracy
at every higher stake level. This weaker response
to incentives is qualitatively closer to
the aggregate-level evidence in \citet{DeanNeligh2023}.
At the individual level, variation in  economic incentives provides a way of
distinguishing these information costs
independently of their scales.

\par Our model measures the precision of every state
distinction against a common measure of residual
uncertainty across the state space. This way of pooling
uncertainty is natural in the physician's problem:
a diagnostic test, such as a blood test, is selected before the patient's
condition is known, and its predictive performance is
assessed across possible conditions. Residual uncertainty
about some conditions can therefore affect the cost of
distinguishing others. Moreover, the network structure
makes two conditions costly to distinguish when they are
connected through many difficult perceptual distinctions,
even if their direct link is weak. Conversely, relatively
weak links between conditions calling for different
treatments can make learning the appropriate treatment
inexpensive relative to achieving an exact diagnosis. In binary decision problems, our cost aggregates local differences
in choice probabilities through a quadratic form, so an interior
 response is determined by a linear system
linking payoffs across states, conditional on two scalar conditions. In contrast, under LLR costs and \citeauthor{HebertWoodford2021}'s (\citeyear{HebertWoodford2021}) neighborhood-based costs,
the  marginal costs of changing one response depend nonlinearly on
local response probabilities, which then need to be
determined jointly. Our model therefore
reduces the nonlinear part of the interior information
problem to determining two scalars, and this tractability yields explicit
response profiles in many environments.

\par We explore three applications of our cost function. The first studies our model's predictions in perceptual tasks investigated
experimentally by \citet{DeanNeligh2023}. We obtain a
closed-form characterization of how choice probabilities vary
across stimuli, known as psychometric curves. This explicit solution accounts for the
experimental finding that mistakes concentrate near decision
cutoffs and decline at a diminishing rate farther away. It also 
generates a testable prediction that higher economic incentives
sharpen behavioral sensitivity around the cutoff relative to more
distant states.

\par The second application illustrates how a physical network
determines the perceptual topology,
building on the route-choice problem under uncertain traffic conditions of
\citet{JiangFosgerauLo2019}. A traveler processes these conditions road by road, so two traffic states are perceptual neighbors when they differ in the condition of a single road. The cost of identifying the shorter route depends on how
frequently changes in individual road conditions reverse the
ranking of routes, while conditions on roads shared by both
routes can be disregarded. Our cost yields a closed-form characterization of interior route-choice probabilities and an explicit characterization of equilibrium route shares under congestion. Cheaper information reduces travel-time differences between routes, yet can increase total physical travel time when road conditions affect free-flow travel times.

\par The third application examines how perceptual difficulty shapes
strategic coordination and equilibrium selection in the
regime-change game of \citet{MorrisShin1998}. Our model provides closed-form interior investment probabilities conditional on two scalar conditions, which shows that investment responds most steeply at the threshold where the regime changes.
When extreme fundamentals determine the regime's outcome
independently of investment, sufficiently inexpensive information
selects a unique symmetric monotone equilibrium. In that
equilibrium, the information cost leaves the fundamentals at
which the regime changes unchanged, while individual investment
mistakes and information expenditure vanish at a
cube-root rate as information becomes cheaper.

\par We axiomatize our information cost using five axioms that combine insights from rational inattention, statistics, and
network economics. The first two axioms discipline
what an experiment produces. Recall the physician's example.
\textit{Predictive equivalence} (Axiom \ref{ax:pred})
requires two diagnostic tests to have the same cost
if they supply the same predictive precision,
regardless of how their results are reported.
This is reminiscent of a sufficiency principle
in linear-quadratic-Gaussian rational-inattention
models, where the information problem can be reduced
from a signal representation to the posterior
covariance, which records mean-squared
prediction errors
\citep[][]{KoszegiMatejka2020,Fulton2022,miao2022multivariate}.
It also parallels the representation-invariance
principle for Blackwell-equivalent experiments in
\citet{PomattoStrackTamuz2023}.
\textit{Additive equivalence}
(Axiom \ref{ax:qadd}) says that if a diagnostic
test can reproduce the predictive performance of
two conditionally independent tests whose forecasts
are combined additively, its cost equals the sum
of their individual costs. This is motivated by familiar notions of additive precision in rational inattention and statistics: independent Gaussian measurements add inverse-variance precision \citep{hellwig2009knowing,VanNieuwerburghVeldkamp2010,MyattWallace2012}, Fisher information adds across independent observations \citep{Fisher1925}, and information matrices add across replications in experimental design \citep{Kiefer1959}.

\par The remaining axioms discipline how the
perceptual topology prices information.
\textit{Additivity of perceptual frictions}
(Axiom \ref{ax:wadd}) says that if the physician faces
two sources of diagnostic difficulty, such as
similarities in symptoms and medical histories,
the resources required by a given test add across
these frictions.
This parallels the logic of network economics, where superimposing weighted
networks of pairwise interactions makes the corresponding
peer spillovers, potential functions, or disagreement
costs add across networks
\citep[][]{BallesterCalvoArmengolZenou2006,bramoulle2014strategic,bindel2015bad}.
Axiom \ref{ax:wadd} coincides with the additivity
axiom in the axiomatization of centrality
measures
\citep[][]{van2022degree,van2024degree}.
\textit{Locality of perceptual frictions}
(Axiom \ref{ax:edge}) says that the difficulty of
distinguishing two medical conditions does not
contribute to the cost of a test whose results are
identically distributed under both conditions.
This axiom mirrors the graph-gradient construction
in graph signal processing \citep[][]{ShumanEtAl2013}.
Finally, \textit{label neutrality}
(Axiom \ref{ax:anon}) says that renaming medical
conditions while preserving their perceptual relations
and their signal distributions leaves
the cost unchanged. Together, the axioms characterize our cost across perceptual environments up to positive scale.

\paragraph{Related literature}
Canonical rational-inattention models use Shannon
mutual information
\citep{Sims2003,MatejkaMcKay2015}; see
\citet{survey23} for a survey. These costs abstract
from perceptual topology by treating equally
probable states symmetrically. However, \citet{HebertWoodford2021} emphasize that exogenous states often possess a topological structure relevant for information acquisition. For example, \citet{AngeletosSastry2025} show that when attention costs depend on the perceptual distance between prices in general-equilibrium models, transformations of the price system can change learning costs and generate cognitive externalities. More generally, \citet{HebertWoodford2021} and \citet{PomattoStrackTamuz2023} allow learning difficulty to vary across states. 

\par \citet{PomattoStrackTamuz2023} propose LLR costs that attach difficulty to
ordered pairs of states and price expected log-likelihood
ratios, while we price predictive precision. Our
axiomatization also differs from theirs in that it requires no separate
continuity restriction or notion of proximity between experiments.
Appendix \ref{sec:comparison-pst} provides further comparisons.

\par \citet{HebertWoodford2021} combine a neighborhood
structure with uniformly posterior-separable 
costs, a subclass of \citeauthor{caplin_dean_leahy22}'s
(\citeyear{caplin_dean_leahy22}) posterior-separable
costs. Their neighborhood aggregation permits a state shared by multiple neighborhoods to be split into separate copies without changing the cost of an experiment. Our model does not assume this splitting invariance, so it preserves how overlapping perceptual relations jointly govern information costs. Appendix \ref{sec:comparison-hw} develops these
differences and shows that
our model can nest their Fisher-information cost
in Gaussian tracking problems. 

\par Another difference with existing models concerns the economics of combining information sources. While LLR and posterior-separable costs are affine under mixtures of experiments, our cost function is convex under mixtures. For conditionally independent experiments, LLR costs capture constant marginal costs, and \citeauthor{BordoliIijima2026}'s (\citeyear{BordoliIijima2026}) Max-R\'enyi costs allow for economies of scope. Our model instead captures diseconomies of scope in information processing. An interpretation for this property is that our cost includes the resources required to produce signals and the additional resources required to integrate or combine them. This 
 provides a different foundation for the increasing marginal costs studied by \citet{Baker2023}. Section \ref{sec:review} discusses other related work.

\section{Model}
\label{sec:framework}

Let $\ThetaS=\{1,\ldots,n\}$ be a finite state space for $n\geq2$.\footnote{Appendix \ref{sec:comparison-hw} extends our model to settings with a continuum of states.} 
Before choosing an action, a decision maker may acquire information about the unknown state
$\theta\in\ThetaS$ by selecting a Blackwell experiment $\mu$, observing its signal, and
updating beliefs by Bayes rule \citep{blackwell51}. 

\par Our information cost will combine two components: the perceptual
topology of $\ThetaS$ and the predictive precision of $\mu$.
We start by defining these two components separately.

\subsection{Perceptual topology}
\label{sec:perceptual-topology}

 The perceptual topology of the state space $\ThetaS$ is represented by a symmetric matrix $$W=(w_{ij})_{i,j\in\ThetaS}, \quad \text{where}
\quad w_{ij}\geq0, \text{ and } w_{ii}=0.$$ 
The diagonal entries $w_{ii}$ are normalized to zero by convention because there is no distinction
to make between a state and itself; self-weights therefore have no economic content. This normalization differs from
$w_{ij}=0$ for two distinct states $i\neq j$, which means that $i$ and $j$
are not direct perceptual neighbors---they may still be related indirectly through
other states. For distinct states, a positive weight $w_{ij}>0$ means that $i$ and $j$
are directly confusable, so we write $i\leftrightarrow j$, and a larger weight means that distinguishing them is relatively
more demanding. Section \ref{sec:infocost} shows that the symmetry of $W$ is without loss. 
\par The state space $\ThetaS$ and the graph $W$ are primitives that describe the environment in which information is acquired. Section \ref{sec:graph-examples} provides examples of perceptual topologies. 

\par To translate local confusions into the difficulty of learning economically
relevant information, consider a numerical \emph{state feature}
$f=(f_1,\ldots,f_n)^\top\in\mathbb{R}^n$, where $f_i$ is the value of a
state-dependent quantity when $\theta=i$. The word ``feature'' is shorthand
for a real-valued statistic of the state. For example, if state $i$ represents a physical magnitude $x_i$, the corresponding
feature is simply $f_i=x_i$; if instead the object of interest is whether the state
belongs to a category $\tilde{\Theta}\subset\ThetaS$, then
the feature becomes $f_i=\mathds{1}\{i\in \tilde{\Theta}\}$; and if a multidimensional state $x_i$ matters only through
a scalar index $\gamma^\top x_i$, then $f_i=\gamma^\top x_i$.  

\par The role of the topology is
to make some features easier to learn
than others, depending on how their values vary
across confusable states. Formally, we measure the perceptual difficulty of learning $f$ by summing its weighted squared variation across states:
\begin{equation}
\label{eq:perceptual-difficulty}
D_W(f)
:=
f^\top L_W f
=
\sum_{i<j}w_{ij}(f_i-f_j)^2,
\end{equation}
where the matrix $L_W:=\operatorname{diag}(W\one)-W$ is commonly known as the \textit{graph Laplacian}.\footnote{The graph Laplacian is the discrete analogue
of the negative Laplace operator from physics: it measures how
the value of a function at a node differs from its
values at neighboring nodes. Its quadratic form
in \eqref{eq:perceptual-difficulty} aggregates these local differences and is used in
network economics to measure, for example, social
disagreement costs \citep[e.g.,][]{bindel2015bad};
see \citet[][]{ShumanEtAl2013} and
\citet[][]{proskurnikov2017tutorial} for surveys in
graph signal processing and social networks,
respectively.} The term  $w_{ij}(f_i-f_j)^2$ measures the resource burden associated with learning feature $f$ that assigns different  values to  states $i$ and $j$. The quadratic function is a natural benchmark for a smooth and 
symmetric measure of perceptual difficulty, while $w_{ij}$ scales how difficult that distinction is. If $f_i=f_j$, learning $f$ requires no discrimination between $i$ and $j$, so this pair does not contribute to the aggregate difficulty measure $D_W(f)$.

\subsection{Experiments and their predictive content}
\label{sec:predictive-content}

A Blackwell experiment $\mu$ has a finite signal set $S$, where
$\mu_i(s)=\mathbb{P}_\mu(s|\theta=i),$ for $s\in S$. The decision maker chooses such an experiment
before learning the state. We distinguish the technological content of an experiment
from its value to the decision maker.  
The resources required to attain a given predictive performance using a diagnostic test or a physical measuring instrument need not change simply because
the decision maker holds different subjective beliefs about which state
is more likely. This motivates specifying the cost of an
experiment independently of the prior, as in 
\citet{DentiMarinacciRustichini2022} and \citet{PomattoStrackTamuz2023}.\footnote{Recent papers also advocate separating the prior from information cost; see \citet{woodford2012inattentive}, \citet{gentzkow2014costly}, \citet{mandler2024increasing}, \citet{ups25}, and \citet{BloedelDentiPomatto2026}.} We therefore evaluate each experiment under the uniform reference distribution $\pi=\one/n$; note that this is not a restriction on the decision maker's belief---the prior that governs choices and payoffs is introduced separately in Section \ref{sec:decision-problems}.\footnote{Uniformity can be relaxed very easily. The predictive-content construction extends to any
full-support reference distribution $\bar{\pi}$ by evaluating
prediction errors and the regression's $R^2$ under
$\bar{\pi}$. To account for unequal reference probabilities,
each centered feature value $f_i-\E_{\bar{\pi}}[f_\theta]$
is scaled by $\sqrt{\bar{\pi}_i}$, so that the sum of its
squared coordinates equals the variance of the feature
under $\bar{\pi}$.} 

Under the reference distribution, signal $s$ occurs with probability
$m_\mu(s):=\frac{1}{n}\sum_i\mu_i(s)$ and induces posterior $p_s$ via Bayes rule:
$p_s(i)=\frac{\mu_i(s)}{\sum_j\mu_j(s)}$ when $m_\mu(s)>0$. To evaluate
what the signal reveals, fix a nonconstant feature $f$. Before observing the signal,
the best predictor of $f_\theta$ under squared-error loss is its
unconditional mean. After observing the signal, the minimum-mean-square-error
predictor is the conditional mean $\E[f_\theta|s]$. 
The mean-squared prediction error is $\Var(f_\theta)$, while the residual
error after observing the signal is $\E[\Var(f_\theta|s)]$, so the coefficient of determination becomes
\begin{equation}
R_\mu^2(f)
:=
\frac{\Var\!\left(\E[f_\theta|s]\right)}
{\Var(f_\theta)}=1-\frac{\E[\Var(f_\theta|s)]}{\Var(f_\theta)},
\label{eq:r2}
\end{equation} which is simply the ordinary population $R^2$ from regression analysis that is obtained when the signal $s$ is used to predict the state-dependent variable $f_\theta$. More generally, since an experiment can predict many state features simultaneously, we extend this idea by defining 
the \textit{predictive content} of experiment $\mu$ as the matrix
\begin{equation}
K_\mu
:=
n\sum_{s\in S}
m_\mu(s)(p_s-\pi)(p_s-\pi)^\top.
\label{eq:K}
\end{equation}
Because adding a constant to a feature does not affect its
prediction error,  we work on
the centered space of features $\cH:=\{f\in\R^n:\one^\top f=0\}$,\footnote{Normalizing a centered feature to unit Euclidean norm when comparing directions fixes its scale: under the uniform reference distribution all such features have the same unconditional variance $1/n$. Differences in $R_\mu^2(f)$ or $D_W(f)$ can therefore be interpreted as differences in predictive
content or perceptual difficulty rather than changes in the units in which $f$ is measured.} 
with identity $I_0:=I-\one\one^\top/n$.

\begin{lemma}[Predictive content]\label{prop:Kmeaning}
For every $f\in\cH$ with $\|f\|_2=1$,
$R_\mu^2(f)=f^\top K_\mu f$ in \eqref{eq:r2}.
Moreover, $K_\mu\one=0$ and the restriction of $K_\mu$ to $\cH$ satisfies
$0\preceq K_\mu\preceq I_0$.
\end{lemma}

The proofs of the main results are in Appendix \ref{app:proof}, and all other proofs, including that of Lemma \ref{prop:Kmeaning}, are located in Appendix \ref{app:oproof}. Since $K_\mu$ is symmetric, its restriction to
$\cH$ admits an orthonormal eigenbasis. If
$K_\mu v_r=\rho_r v_r$ for some $v_r\in\cH$,
then Lemma \ref{prop:Kmeaning} implies
$R_\mu^2(v_r)=\rho_r$. The eigenvector $v_r$ identifies a direction of
state variation whose eigenvalue $\rho_r\in[0,1]$ measures how
well the experiment predicts that direction.

\subsection{Predictive precision}
\label{sec:precision-cost}
We now express the amount
learned from an experiment in units of statistical precision. To build intuition, fix a state feature $f$ and write
$\rho:=R_\mu^2(f)\in[0,1)$ for the experiment $\mu$'s prediction accuracy---the fraction of prediction error removed by its signal. The  ratio
$$\frac{\rho}{1-\rho}=\frac{\text{prediction error removed}}{\text{prediction error remaining}}$$ 
measures the signal-to-noise ratio for predicting feature $f$. Since  experiments can predict many state features simultaneously, the scalar signal-to-noise ratio above must be extended across all predictive directions. To achieve this, we evaluate experiments
with multidimensional predictive content by applying
the transformation $\rho\mapsto\rho/(1-\rho)$ to the
eigenvalues of $K_\mu$; Appendix \ref{sec:boundary} shows that this ratio is closely related to the $F$-statistic from classical hypothesis testing.  More formally, let $\mu$ be an imperfect experiment, i.e., every eigenvalue of $K_\mu$
is strictly below one, and define its \emph{predictive-precision} matrix as\footnote{Matrices with properties of $K_\mu$ and $Q_\mu$ are  called ``marginal'' and ``likelihood'' kernels, respectively, in machine learning and determinantal point processes; see \citet[]{kulesza2012determinantal} for a survey. }
\begin{equation*}
Q_\mu
:=
K_\mu(I-K_\mu)^{-1}.
\end{equation*}

Let
$\cQ:=\big\{Q_\mu:\mu\text{ is an imperfect experiment}\big\}.$
An element $Q\in\cQ$ is a finite predictive-precision profile attainable by a Blackwell experiment, and it is symmetric, positive semidefinite, satisfying $Q\one=0$. For every such  matrix $Q$, define
$$
\delta_{ij}(Q):=(e_i-e_j)^\top Q(e_i-e_j).
$$
The difference of basis vectors $e_i-e_j$ isolates the distinction between $i$ and $j$, so the number $\delta_{ij}(Q_\mu)$ measures the increase in inverse residual covariance in this direction.

\subsection{Network-based information cost}\label{sec:infocost}

Let $\cW$ denote the set of all symmetric nonnegative $n\times n$ matrices with zero diagonal.
\begin{definition}[Network-based costs]
 \normalfont   For a weighted graph $W\in \cW$ and scalar $\kappa\geq0$, the \emph{network-based cost} of an imperfect Blackwell experiment $\mu$ is defined as  \begin{equation}
C_W(\mu)
:=
\kappa\Tr\big(L_WK_\mu(I-K_\mu)^{-1}\big)
=
\kappa\sum_{i<j}w_{ij}\delta_{ij}(Q_\mu).
\label{eq:framework-cost}
\end{equation}
\end{definition}
Here, $\Tr(\cdot)$ denotes the trace operator. \eqref{eq:framework-cost} is the main representation of our information cost.\footnote{We can now see why symmetry of $W$ is without loss. If we began with nonnegative directed weights $a_{ij}$, then $\delta_{ij}(Q)=\delta_{ji}(Q)$ implies that $\sum_{i\neq j}a_{ij}\delta_{ij}(Q)=\sum_{i<j}(a_{ij}+a_{ji})\delta_{ij}(Q)$. Thus, every directed specification is cost-equivalent to a symmetric one, with any normalizing constant absorbed into $\kappa$. 
} The decision maker pays for the predictive precision used to separate states that
the perceptual environment makes difficult to distinguish. An experiment is
therefore inexpensive when it concentrates precision on features that vary little across
strong perceptual links, and expensive when it requires sharp prediction across those
links.

 The cost takes a simple functional form when an experiment learns only one feature.

\begin{obs}\label{cor:rankone}
Let
$K_\mu=\rho \upsilon\upsilon^\top,$ $\upsilon\in\cH,$ $\|\upsilon\|_2=1,$ and $ 0\leq\rho<1.$
Then, \eqref{eq:framework-cost} becomes
\begin{equation*}
C_W(\mu)
=
\kappa \frac{\rho}{1-\rho} D_W(\upsilon).
\end{equation*}
\end{obs}

Given two states and a link of weight $w$, the centered space $\cH$ has a single predictive direction $\upsilon=\frac{1}{\sqrt 2}(1,-1)^\top$, its difficulty is $D_W(\upsilon)=2w$, and its cost is
$C_W(\mu)
=2\kappa w\rho/(1-\rho)$. To build intuition, in a Gaussian learning environment with unit prior variance and noise variance $\sigma^2$, the explained variation or $R^2$  is
$\rho=1/(1+\sigma^2)$, so $\rho/(1-\rho)=1/\sigma^2$. Predictive precision therefore coincides with the classical inverse-noise-variance measure
of Gaussian precision reported by \citet{wilson1975informational}. 
Our cost also has \citeauthor{Denti2022}'s (\citeyear{Denti2022}) convex structure in this case. To see this, defining \citeauthor{caplin_dean_leahy22}'s (\citeyear{caplin_dean_leahy22}) concave uncertainty measure as $H(\cdot):=-2\|\cdot\|^2$ with two states, Bayes plausibility implies
$H(\pi)-\mathbb E_\pi[H(p_s)]
=J(\mu)$, where $J(\mu):=2\E_\pi[\lVert p_s-\pi\lVert^2]=\Tr(K_\mu)=\rho$. Thus, $C_W(\mu)=\psi(J(\mu))$, with $\psi(x):=2\kappa wx/(1-x)$ satisfying $\psi'>0$ and $\psi''>0$ when $w>0$ and $\kappa>0$.

Note that $\kappa>0$ if and only if there exist $W\in\cW$ and an imperfect $\mu$ such that $C_W(\mu)>0$. This excludes the trivial technology under which every experiment is free, so  we assume $\kappa>0$ hereafter. Section \ref{sec:axiomatization} axiomatizes the representation \eqref{eq:framework-cost}. Appendix \ref{sec:boundary} extends
\eqref{eq:framework-cost} to experiments that
perfectly reveal at least one nonconstant state
feature.

\subsection{Perceptual topology: interpretations and examples}
\label{sec:graph-examples}

Our assumption that the perceptual topology is a primitive of the environment is standard in the literature \citep{HebertWoodford2021,PomattoStrackTamuz2023,BloedelDentiPomatto2026}.  We now illustrate some examples of information problems with  a network structure.

\paragraph{Ordered magnitudes.}
When states represent ordered quantities, nearby magnitudes provide a natural local structure. 
For example, given the following $n=4$ ordered states,
$x_1<\cdots<x_4$, a simple representation of these relations is a path graph:
 \begin{center}
\begin{tikzpicture}[scale=1]
\node[circle,draw,minimum size=7mm] (1) at (0,0) {$x_1$};
\node[circle,draw,minimum size=7mm] (2) at (1.7,0) {$x_2$};
\node[circle,draw,minimum size=7mm] (3) at (3.4,0) {$x_3$};
\node[circle,draw,minimum size=7mm] (4) at (5.1,0) {$x_4$};
\draw[-] (1)--node[above]{}(2);
\draw[-] (2)--node[above]{}(3);
\draw[-] (3)--node[above]{}(4);
\end{tikzpicture}
\end{center}
This structure is natural when information consists of discriminating nearby quantities, such as sizes, prices, or stimulus magnitudes. Section \ref{sec:dot-application} explores an application where the path graph organizes the perceptual topology of the state space in lab experiments. The price-perception environment in
\citet[][Section II.D]{AngeletosSastry2025} provides another example: when nearby prices are more
difficult to distinguish in exchange economies,\footnote{For example, \citet[][p. 2277]{AngeletosSastry2025} argue that in these environments ``it is more difficult to perceive price changes from \$1.99 to \$2.00 than price changes from \$2.00 to \$2.10.''} 
a path graph over ordered price levels captures their perceptual  frictions.  

\paragraph{Diagnostic networks.}
\citet{mandler2024increasing} studies a physician or hospital that
identifies a patient's medical condition
through a tree of diagnostic questions.
The answers progressively narrow the set of possible
conditions. Consider an information problem in which each
terminal node identifies a distinct medical condition. These conditions constitute the states, and their shared diagnostic classifications can provide a perceptual topology as follows. For each internal node $b$, let $B_b\subseteq\ThetaS$ denote the conditions descending from that node, and let $\bar{w}_b\geq0$ measure the perceptual difficulty associated with their common classification. A perceptual topology
is given by
$w_{ij}
=
\sum_{b:\,i,j\in B_b}\bar{w}_b,$ for $i\neq j,$ and
 $w_{ii}=0$. This captures the fact that conditions sharing finer diagnostic
classifications can be harder to
distinguish than conditions separated at earlier
stages of the diagnosis. 

\paragraph{Social networks.}
Information seeding provides a social-network example.
\citet{banerjee2019using} study how to identify villagers who are effective at spreading information through a community. Consider a policymaker who, prior to initiating outreach, must learn which villager would be an effective seed. In this setting, the possible villagers are the states, and the social network supplies a topology over them, which captures the idea that it may be difficult to distinguish close friends in their ability to spread information. 
\par A different information problem arises in political networks. Legislators are connected through bill-cosponsorship and social ties that shape voting coalitions and legislative output \citep[][]{battaglini2018influencing}. Consider a lobbyist who wishes to learn which legislator is the pivotal vote on a policy before allocating political support. Here, the legislators are the states and the legislative network determines the perceptual topology: connected legislators co-sponsor bills, coordinate floor efforts, and vote together, generating similar observable voting records that make them harder to tell apart. 

\paragraph{Production and financial networks.}
A common information problem in network economies is to identify where a
shock or disturbance originated after its effects have begun to propagate.
In production networks, sectors are connected through input-output
relationships and sectoral shocks propagate through those connections
\citep{AcemogluCarvalhoOzdaglarTahbazSalehi2012}; in financial networks,
banks are connected through interbank liabilities and distress can propagate
across counterparties \citep{AcemogluOzdaglarTahbazSalehi2015}. If a regulator must identify
the source of such a disturbance before responding,
the sources constitute the states.
The network provides a natural perceptual
topology when directly connected sources generate
similar observable consequences, making their origins
difficult to distinguish.

\paragraph{Product networks.}
Product differentiation provides another topology. \citet{UshchevZenou2018} organize consumers' ideal varieties on a product-variety network, where a link between two varieties means they are direct substitutes. An information-acquisition problem in which a retailer must learn a consumer's ideal variety before acting maps this structure  into our framework: the possible ideal varieties are the unknown states and their network supplies the perceptual topology. In this environment, path and ring graphs would correspond, respectively, to the classical Hotelling and Salop product spaces \citep{Hotelling1929competition,Salop1979}; see \citet[][Figures 2.b--2.c]{UshchevZenou2018}.

\section{Properties}
\label{sec:prop}
We start with three questions that arise naturally from the functional form of our
information cost. First, does this cost function respect the Blackwell order? Second, how does the perceptual topology
price the allocation of predictive precision across different
state features? Third, how does the cost change when the
decision maker randomizes between experiments?
Propositions \ref{prop:blackwell}, \ref{prop:spectral-prices}, and \ref{prop:mixture-convexity} answer these questions,
respectively.

A perceptual graph is \emph{connected} if every pair of states can be joined by a path of links with positive weights. Connectedness captures a single, integrated perceptual environment in which states cannot be partitioned into unrelated subsets that are costless to tell apart. This structure holds naturally across the examples in Section \ref{sec:graph-examples}, including ordered quantities such as prices, diagnostic trees,  social groups, and financial systems \citep{AcemogluOzdaglarTahbazSalehi2015,banerjee2019using,AngeletosSastry2025}.

\begin{proposition}[Blackwell monotonicity]\label{prop:blackwell}
Let $\mu$ and $\nu$ be imperfect experiments. If $\mu$ Blackwell dominates $\nu$, then $C_W(\mu)\geq C_W(\nu)$ for all $W$. If $W$ is connected and the garbling strictly lowers $R^2$ for at least one nonconstant feature, then $C_W(\mu)>C_W(\nu)$.
\end{proposition}

 A garbling can only reduce predictive precision, so it can only reduce resource use. Connectedness gives the strict version: when every nonconstant direction crosses some costly chain of local distinctions, any loss of predictive content saves resources.

\paragraph{Sharp bounds.} Let $0=\lambda_1(W)<\lambda_2(W)\leq\cdots\leq\lambda_n(W)$ denote the eigenvalues of $L_W$ when $W$ is connected. The trace $\Tr(Q_\mu)$ is the total predictive precision supplied across an orthonormal basis of nonconstant state features. The next result shows that the graph places bounds on the price of total precision. Let $\operatorname{range}(Q_\mu):=\{Q_\mu\cdot x:x\in\mathbb R^n\}$.

\begin{proposition}\label{prop:spectral-prices}
If $W$ is connected, then every imperfect experiment $\mu$ satisfies
\begin{equation}
\kappa\lambda_2(W)\Tr(Q_\mu)
\leq C_W(\mu)\leq
\kappa\lambda_n(W)\Tr(Q_\mu).
\label{eq:spectral-price-bounds}
\end{equation}
The lower bound is attained if and only if $\operatorname{range}(Q_\mu)$ is contained in the eigenspace of $L_W$ associated with $\lambda_2(W)$. The upper bound is attained if and only if $\operatorname{range}(Q_\mu)$ is contained in the eigenspace associated with $\lambda_n(W)$.
\end{proposition}
 
The extreme eigenvalues correspond to
the cheapest and most expensive precision directions,
although these bounds need not be attainable at
every given level of $\Tr(Q_\mu)$.
A small $\lambda_2(W)$ relative to the larger
eigenvalues indicates that some directions of learning
are inexpensive relative to others, which can arise, for example, when tightly connected groups of states are separated
by weak perceptual links.

\paragraph{Randomization.}   A third property concerns how our cost responds to
randomized information acquisition. Consider two imperfect
experiments $\mu$ and $\nu$. For $\alpha\in[0,1]$, let
$\xi_\alpha$ denote the experiment that runs $\mu$ with
probability $\alpha$ and $\nu$ with probability $1-\alpha$,
independently of the state, and reveals which experiment
was selected together with its signal. When $\nu$ is uninformative in the sense that it produces a completely uninformative signal, $\xi_\alpha$ corresponds to
what \citet{PomattoStrackTamuz2023} call a
\textit{dilution} of $\mu$, denoted by $\alpha\cdot\mu$.

\begin{proposition}[Mixture convexity]
\label{prop:mixture-convexity}
For any imperfect experiments $\mu$ and $\nu$,
$\alpha\in[0,1]$, and perceptual graph $W$,
the mixture $\xi_\alpha$ is imperfect and satisfies
\begin{equation*}
C_W(\xi_\alpha)
\leq
\alpha C_W(\mu)+(1-\alpha)C_W(\nu).
\end{equation*}
If $W$ is connected, equality holds
for $\alpha\in(0,1)$ if and only if
$K_\mu=K_\nu$. If, in addition, $\mu$ is informative,
$\nu$ is uninformative, and $\alpha\in(0,1)$, then
$C_W(\alpha\cdot\mu)<\alpha C_W(\mu).$
\end{proposition}

Mixture convexity is a familiar property of information
costs \citep[e.g.,][]{DeOliveiraDentiMihmOzbek2017,
DewanNeligh2020,Denti2022,BordoliIijima2026}.
Its strict inequality implies that reducing the
frequency with which an informative experiment
is conducted lowers its resource cost more than
proportionally. This also shows that our cost is neither posterior
separable nor an LLR cost when $W$ is connected.\footnote{Posterior
separability has been tested on experimental data.
For example, \citet{Denti2022} finds that posterior
separability is not consistent with
\citeauthor{DeanNeligh2023}'s (\citeyear{DeanNeligh2023})
Experiment 1.1, which showed that adding new
alternatives to a choice set can increase the
likelihood of existing alternatives being chosen.}

\paragraph{Pairwise discrimination.}
For distinct states $i,j\in\ThetaS$, let $b_{ij}:=e_i-e_j$ and define
$\zeta^W_{ij}:=b_{ij}^\top L_W^\dagger b_{ij}$, where $L_W^\dagger$ is the Moore-Penrose pseudoinverse of $L_W$. The number $\zeta^W_{ij}$, known as the \emph{effective resistance} between states $i$ and $j$, is smaller when the perceptual topology connects $i$ and $j$ more strongly through direct or indirect paths.

\begin{theorem}\label{prop:effective-resistance}
Suppose $W$ is connected. For every $i\neq j$ and every precision $\iota\geq0$,
\begin{equation*}
\min_{\substack{Q=Q^\top,\;Q\succeq0,\;Q\one=0:\\
\delta_{ij}(Q)\geq\iota}}
\,\kappa\Tr(L_WQ)
=
\kappa\frac{\iota}{\zeta^W_{ij}}.
\end{equation*}
The minimizer is unique and equals 
$Q^*_{ij}(\iota)
=
\frac{\iota}{(\zeta^W_{ij})^2}
L_W^\dagger b_{ij}b_{ij}^\top L_W^\dagger$.
Then, the cost of every imperfect experiment $\mu$ satisfying $\delta_{ij}(Q_\mu)\geq\iota$ obeys
$C_W(\mu)\geq\kappa\frac{\iota}{\zeta^W_{ij}}.$ Moreover, for all sufficiently small $\iota\geq0$, this lower bound
is attained by an imperfect experiment.
\end{theorem}

Theorem \ref{prop:effective-resistance} shows that
pairwise discrimination depends on the entire
perceptual topology. The lower bound is inversely
proportional to effective resistance: multiple
high-weight paths make two states costly to
distinguish, whereas weak connections between
regions make coarse distinctions inexpensive.
The minimizing profile further identifies how
precision is allocated across local distinctions.
Given $h:=L_W^\dagger b_{ij}$, 
$Q^*_{ij}(\iota)$ assigns precision proportional
to $(h_k-h_\ell)^2$ to each link $\{k,\ell\}$; this profile is attainable by an imperfect
experiment for sufficiently small precision target $\iota$.

\subsection{Binary signals}
\label{sec:binary}

Binary experiments provide a clear view of how topology and precision interact. Let
$S=\{0,1\}$ and $\mu_i:=\mu_i(1)\in[0,1]$. Every
nonconstant binary experiment has rank-one predictive content: it learns only one
nonconstant direction of state variation. 
\begin{obs}\label{prop:binary}
If $\sum_{k=1}^n\mu_k(1-\mu_k)>0$, then our cost in \eqref{eq:framework-cost} becomes
\begin{equation}
C_W(\mu)
=
\kappa
\frac{\sum_{i<j}w_{ij}(\mu_i-\mu_j)^2}
{\sum_{k=1}^n\mu_k(1-\mu_k)}.
\label{eq:binarycost}
\end{equation}
If $W$ is connected, every nonconstant deterministic rule has infinite cost.
\end{obs}

The formula in \eqref{eq:binarycost} reveals how our cost
pools residual uncertainty across states. The numerator
aggregates how  the signal separates perceptually linked
states, while the denominator sums the signal's conditional
variance $\mu_k(1-\mu_k)$ across every state $k$. Each
distinction $\{i,j\}$ is therefore priced against a common measure of residual randomness rather than
against the signal's randomness at states $i$ and $j$ alone.
This means that the cost of any local distinction depends on the
signal probabilities across the entire state space: reducing
residual randomness at other states lowers
$\sum_{k=1}^n\mu_k(1-\mu_k)$ and makes separating $i$ from $j$
more expensive, even if $\mu_i$ and $\mu_j$ remain fixed. For comparison,
\citeauthor{HebertWoodford2021}'s (\citeyear{HebertWoodford2021}) neighborhood-based costs  do not pool
uncertainty across states, but instead evaluate information separately
within each neighborhood using only the signal probabilities of
the states in that neighborhood; see Appendix
\ref{sec:comparison-hw} for details.

\paragraph{Sharpening experiments.} The closed form in \eqref{eq:binarycost} permits some comparative statics. Let
$\bar\mu=\frac{1}{n}\sum_i\mu_i$ and, for a scalar $\beta\in[0,1]$, define
$\mu^{(\beta)}
:=
\bar\mu\one+\beta(\mu-\bar\mu\one).$
The transformation $\mu^{(\beta)}$ preserves the unconditional probability of signal $1$ while scaling
every cross-state difference by the common factor $\beta$. In this sense, the parameter $\beta$ changes the \emph{sharpness} of a fixed binary response pattern without changing its average signal frequency.

\begin{corollary}[Sharpening binary experiments]
\label{prop:binary-sharpening}
Suppose $W$ is connected, $\mu$ is nonconstant, and
$\sum_i\mu_i(1-\mu_i)>0$. Then, for every $\beta\in[0,1]$, \eqref{eq:framework-cost} becomes
\begin{equation}
C_W\big(\mu^{(\beta)}\big)
=
\kappa
\frac{\beta^2\mu^\top L_W\mu}
{n\bar\mu(1-\bar\mu)
-\beta^2\|\mu-\bar\mu\one\|_2^2}.
\label{eq:binary-sharpening}
\end{equation}
As a function of $\beta$, this cost is strictly increasing and strictly convex on
$[0,1]$.
\end{corollary} 

Corollary \ref{prop:binary-sharpening} isolates the intensive margin of information acquisition.  Sharpening asks how costly it is to make the same rule more decisive without changing which state distinctions the rule uses. The expression in \eqref{eq:binary-sharpening} shows that this refinement becomes progressively more expensive as the response is sharpened.
\paragraph{Identifying state categories.}
Another special case occurs when the signal is intended to identify a binary
category or classification of states. For a nonempty proper subset ${\tilde{\ThetaS}}\subset\ThetaS$, define its \textit{graph
boundary} as
$\operatorname{cut}_W({\tilde{\ThetaS}})
:=
\sum_{i<j}w_{ij}
\mathds{1}\big\{
\mathds{1}\{i\in {\tilde{\ThetaS}}\}\neq\mathds{1}\{j\in {\tilde{\ThetaS}}\}
\big\}$. 

\begin{corollary}[Cost of a binary category]
\label{cor:binary-cut}
Let ${\tilde{\ThetaS}}\subsetneq\ThetaS$ be nonempty and let $p\in(1/2,1)$. Define
$\mu_i^{\tilde{\ThetaS}}(p):=p$ for $i\in {\tilde{\ThetaS}}$ and $\mu_i^{\tilde{\ThetaS}}(p):=1-p$ for $i\notin {\tilde{\ThetaS}}$. Then, \eqref{eq:framework-cost} becomes
\begin{equation}
C_W\big(\mu^{\tilde{\ThetaS}}(p)\big)
=
\kappa
\frac{(2p-1)^2}{np(1-p)}\operatorname{cut}_W({\tilde{\ThetaS}}).
\label{eq:binary-cut}
\end{equation}
If $W$ is connected, then $\operatorname{cut}_W({\tilde{\ThetaS}})>0$.
\end{corollary}

Corollary \ref{cor:binary-cut} shows that the cost of identifying whether the state lies in $\tilde{\ThetaS}$ depends only on the links between $\tilde{\ThetaS}$ and $\ThetaS\setminus\tilde{\ThetaS}$, not on the category's size or on perceptual difficulty within either set. Weak links between $\tilde{\ThetaS}$ and $\ThetaS\setminus\tilde{\ThetaS}$ therefore make coarse classification inexpensive even when distinguishing states within each set is expensive. At a given accuracy $p$, categories are ranked in cost by the total weight of their graph boundaries.

\section{Information Acquisition in Decision Problems}
\label{sec:decision-problems}
 
This section introduces our information cost  in decision problems to study how the perceptual topology interacts with economic stakes and decision errors. Fix a finite action set $A$, a prior
$q\in\Delta(\ThetaS)$, and a utility function
$u:A\times\ThetaS\to\R$. The economic prior $q$ is a primitive of the decision problem and
need not equal the reference distribution $\pi=\one/n$ used to measure the technological content of an experiment in Section \ref{sec:predictive-content}. For an imperfect experiment $\mu$ with
signal set $S$, its \emph{gross instrumental value} is defined as
\begin{equation*}
\mathcal{I}_q(\mu;u)
:=
\sum_{s\in S}
\max_{a\in A}
\sum_{i\in\ThetaS}q_i\,\mu_i(s)\, u(a,i)
-
\max_{a\in A}
\sum_{i\in\ThetaS}q_i\, u(a,i),
\end{equation*}
which satisfies $\mathcal{I}_q(\mu;u)\geq0$ because the decision maker can always ignore the signal.

Let $v\geq0$ scale the stakes, so that payoffs become
$v\, u(a,i)$ while the information technology remains unchanged. The optimized
\emph{net value of information} then becomes
\begin{equation}
\mathcal V_W(v;q,u)
:=
\sup_{\mu}
\big\{
v\,\mathcal{I}_q(\mu;u)-C_W(\mu)
\big\},
\label{eq:net-information-value}
\end{equation}
where the supremum is over imperfect experiments.\footnote{If beliefs affect the difficulty
of state distinctions, we can extend the model by
allowing $W=W(q)$ while holding $Q_\mu$ fixed.
This parallels the Bayesian extension of LLR costs
in \citet{PomattoStrackTamuz2023}.}  This supremum is
attained when $W$ is connected and its value is
unchanged if perfect experiments are allowed; see Observation \ref{prop:experiment-existence} in Appendix
\ref{sec:boundary}. The uninformative
experiment is feasible with zero cost, so $\mathcal V_W(v;q,u)\geq0$. Define the \emph{information-acquisition threshold} 
\begin{equation}
v^*(W,q,u)
:=
\inf_{\mu:\,\mathcal{I}_q(\mu;u)>0}
\,\frac{C_W(\mu)}{\mathcal{I}_q(\mu;u)}, \qquad \text{where }\inf\emptyset=+\infty.
\label{eq:information-threshold}
\end{equation}

\begin{theorem}
\label{prop:decision-value}
For every decision problem $(A,q,u)$ and perceptual environment $W$:
\begin{enumerate}
\item[(i)]
$\mathcal V_W(v;q,u)=0$ for $v\leq v^*(W,q,u)$, while
$\mathcal V_W(v;q,u)>0$ for every $v>v^*(W,q,u)$.

\item[(ii)]
$\mathcal V_W(v;q,u)$ is nondecreasing and convex in $v$.

\item[(iii)]
If another perceptual environment $W'$ satisfies $w'_{ij}\geq w_{ij}$ for every $i<j$, then
$$
\mathcal V_{W'}(v;q,u)
\leq
\mathcal V_W(v;q,u)
\quad\text{and}\quad
v^*(W',q,u)
\geq
v^*(W,q,u).
$$
Moreover, 
$v^*(aW,q,u)=a\,v^*(W,q,u)$ for all $a>0$,
and the same homogeneity holds when the cost parameter $\kappa$ is multiplied by $a$.

\item[(iv)]
Suppose optimal experiments $\mu_1$ and $\mu_2$ exist at stakes
$0\leq v_1<v_2$. Then,
$$
\mathcal{I}_q(\mu_2;u)\geq \mathcal{I}_q(\mu_1;u)
\quad\text{and}\quad
C_W(\mu_2)\geq C_W(\mu_1).
$$
\end{enumerate}
\end{theorem}

The threshold in \eqref{eq:information-threshold}
is the lowest resource cost per unit of instrumental
value available to the decision maker. Greater
perceptual difficulty can therefore deter learning
at low stakes, while higher stakes weakly increase
both the instrumental value per unit of stakes and
the resource expenditure of an optimal experiment.

\begin{corollary}[Demand for predictive precision]
\label{cor:precision-demand}
Fix a decision problem $(A,q,u)$ and stakes $v$.
Suppose $W'$ differs from $W$ only in that
$w'_{ij}>w_{ij}$ for some $i<j$.
If $\mu$ and $\mu'$ are optimal experiments under
$W$ and $W'$, respectively, then
$\delta_{ij}(Q_{\mu'})
\leq
\delta_{ij}(Q_\mu).$
\end{corollary}

Corollary \ref{cor:precision-demand} is a law of
demand for state distinctions: an increase
in the difficulty of distinguishing two states weakly
reduces the optimal precision devoted to that
distinction. 

\paragraph{Stochastic choice.}
Consider a binary-action problem with $A=\{1,2\}$,
let $s_i$ denote the probability of choosing action $1$
in state $i$, and let $g_i:=vq_i[u(1,i)-u(2,i)]$ denote the
prior-weighted payoff difference. Measuring payoffs
relative to always choosing action $2$, Observation
\ref{prop:binary} and Blackwell monotonicity  imply that the decision maker solves\footnote{For deterministic rules, i.e., when $\sum_i s_i(1-s_i)=0$, the generalized version of our cost in Appendix \ref{sec:boundary} is zero if $s^\top L_Ws=0$ and infinite otherwise.}
\begin{equation}
\max_{s\in[0,1]^n}
\left\{
g^\top s-\kappa
\frac{s^\top L_Ws}{\sum_i s_i(1-s_i)}
\right\}.
\label{eq:binary-choice-problem}
\end{equation}
For rules with positive residual randomness, let
$D:=\sum_i s_i(1-s_i)$ and $r:=s^\top L_Ws/D$.

\begin{proposition}[State-dependent stochastic choice]
\label{prop:general-graph-smoothing}
Suppose $W$ is connected. An interior nonconstant rule
$s$ is optimal in \eqref{eq:binary-choice-problem}
if and only if
\begin{equation}
s=\frac{D}{2\kappa}(L_W+rI)^{-1}g
+\frac12\one.
\label{eq:general-graph-smoothing}
\end{equation}
Whenever such a rule exists, it is the unique optimum.
\end{proposition}

Under Shannon costs, states with positive prior
probabilities and the same payoff difference induce
the same choice probability at an interior optimum,
irrespective of their perceptual relations to other
states \citep{MatejkaMcKay2015}.
Proposition \ref{prop:general-graph-smoothing}
shows that the response to incentives in one state
depends on incentives in perceptually related states, so two states with identical consequences
and prior probabilities can induce different behavior
because they occupy different positions in the
perceptual topology.\footnote{When $r\in\{1,2\}$, the operator $(L_W+rI)^{-1}$ takes a familiar form: it coincides with the equilibrium graph-smoothing operator in network opinion games \citep[e.g.,][Claim 2.1; Section 3]{bindel2015bad}.}

\par  The first-order condition associated
with \eqref{eq:general-graph-smoothing} is linear in the
effective perceptual weights $\kappa w_{ij}$, so
variation in payoffs and observed state-dependent
choice probabilities can be used to test whether
behavior is consistent with a common perceptual
topology.

\paragraph{Binary decision problems.}
The threshold admits a closed-form expression in
binary decision problems where $\ThetaS=A=\{1,2\}$.
The prior probability of state $1$ is $q\in[1/2,1)$,
and the decision maker receives payoff $v$ if her
action matches the state and zero otherwise.
There is a single perceptual link of weight
$w:=w_{12}>0$, so \eqref{eq:binary-choice-problem}
specializes to $g=v(q,-(1-q))^\top$.
Without information, action $1$ is optimal whenever
$q>1/2$.

\begin{corollary}
\label{prop:binary-threshold}
The information-acquisition threshold in this binary environment  becomes
\begin{equation*}
v^*(q)
=
\begin{cases}
8\kappa w(2q-1),
&\displaystyle \frac12\leq q\leq\frac34,\\[2mm]
\displaystyle \frac{\kappa w}{1-q},
&\displaystyle \frac34\leq q<1.
\end{cases}
\end{equation*}
Hence, $v^*(1/2)=0$, while $v^*(q)$ is continuous and strictly
increasing on $(1/2,1)$ and diverges as $q\uparrow1$.
\end{corollary}

Corollary \ref{prop:binary-threshold} provides a closed-form extensive margin of attention. A more concentrated
prior makes the uninformed decision more attractive, so greater stakes are required
before information acquisition begins. The threshold also rises proportionally with
both the primitive perceptual difficulty $w$ and the resource price $\kappa$.
The two branches characterizing $v^*$ reflect a change in the cheapest way
to depart from the uninformed decision. When the prior is moderately asymmetric,
the least-cost initial response smooths the behavioral adjustment across both states.
Once $q\geq3/4$, information changes behavior only
in the less likely state at every stake level
above the acquisition threshold.

The symmetric prior isolates the intensive margin. To see this, let $q=1/2$, and let $m(v)$
denote the optimal probability of choosing the correct action in either state.

\begin{proposition}[Decision errors]
\label{prop:binary-incentives}
Suppose $q=1/2$. For every $v>0$, the unique optimal rule chooses the correct
action with a common probability $m(v)\in(1/2,1)$ satisfying
$v
=
\kappa w
\frac{2m(v)-1}
{2m(v)^2(1-m(v))^2}.$
As stakes become small, $m(v)-\frac12
\sim
\frac{v}{16\kappa w}$ $\text{as }v\downarrow0.$
\par As stakes become large, the optimal error probability
$1-m(v)$ satisfies
\begin{equation}
1-m(v)
\sim
\sqrt{\frac{\kappa w}{2v}}
\qquad\text{as }v\to\infty.\label{eq:binary-error-rate}
\end{equation}
Moreover, the optimized net value of information in \eqref{eq:net-information-value} satisfies
\begin{equation}
\mathcal V_W(v;q,u)
=v/2-\sqrt{2\kappa wv}+o(\sqrt v)
\qquad\text{as }v\to\infty.
\label{eq:binary-value-asymptotic}
\end{equation}
\end{proposition}

Proposition \ref{prop:binary-incentives} shows that decision errors vanish more slowly under our cost
than under Shannon and symmetric LLR costs, which
produce exponential and inverse-linear rates,
respectively
\citep{MatejkaMcKay2015,PomattoStrackTamuz2023}.
Since our cost is proportional to the signal-to-noise ratio $\rho/(1-\rho)$, it is strictly convex in the explained fraction $\rho$. As in the Gaussian example of Section \ref{sec:infocost}, where $\rho/(1-\rho)=1/\sigma^2$, halving the noise variance requires twice as many independent Gaussian measurements and therefore doubles the resource cost. At high accuracy, this convexity raises the marginal cost of further reducing the error probability so steeply that higher stakes reduce decision errors only at the inverse-square-root rate in \eqref{eq:binary-error-rate}. This also has a welfare implication:
\eqref{eq:binary-value-asymptotic} shows that the
optimized net value approaches the perfect-information
benchmark $v/2$ in relative terms, while its absolute
shortfall grows at rate $\sqrt{2\kappa wv}$. Thus, high stakes make accurate information worthwhile without making near-perfect discrimination inexpensive.

\begin{corollary}[Responsiveness to incentives]
\label{cor:incentive-responsiveness}
Consider positive stakes $v_1<v_2$ and common
correct-choice probabilities $m_1,m_2\in(1/2,1)$.
These observations are consistent with optimal behavior
under a common network-based cost if and only if
\begin{equation}
\frac{v_2}{v_1}
=
\frac{2m_2-1}{2m_1-1}
\left(\frac{m_1(1-m_1)}{m_2(1-m_2)}\right)^2.
\label{eq:incentive-responsiveness}
\end{equation}
If the network-based, symmetric LLR,
and Shannon costs are calibrated to induce the same
accuracy at $v_1$, their predicted accuracies at
$v_2$ are 
$m_{\mathrm{Nb}}(v_2)
<
m_{\mathrm{LLR}}(v_2)
<
m_{\mathrm{Sh}}(v_2).$
\end{corollary}

\par
\begin{figure}[hbt!]
\centering
\begin{tikzpicture}
\begin{axis}[
    width=.80\textwidth,
    height=.450\textwidth,
    xlabel={Reward for a correct choice (probability points)},
    ylabel={Probability of correct choice},
    xmin=0,xmax=100,
    ymin=.5,ymax=.95,
    xtick={5,40,70,95},
    ytick={.5,.6,.7,.8,.9},
    yticklabel style={
        /pgf/number format/fixed,
        /pgf/number format/precision=2
    },
    axis lines=left,
    ymajorgrids=true,
    grid style={gray!20},
    legend style={
        at={(0.5,0)},
        anchor=north,
        yshift=-3.5em,
        legend columns=-1,
        draw=black,
        font=\footnotesize,
        /tikz/every even column/.append style={column sep=0.35cm}
    }
]

\addplot[darkblue,very thick,mark=none,
    domain=.5001:.804,samples=200]
    ({
        40*(2*x-1)/.42*
        (.2059/(x*(1-x)))^2
    },{x});
\addlegendentry{Network-based}

\addplot[orange,very thick,dash pattern=on 7pt off 3.5pt,mark=none,
    domain=.5001:.857,samples=200]
    ({
        40*(ln(x/(1-x))+(2*x-1)/(2*x*(1-x)))/
        (ln(.71/.29)+.42/(2*.2059))
    },{x});
\addlegendentry{LLR}

\addplot[gray,very thick,dashdotted,mark=none,
    domain=0:100,samples=150]
    {1/(1+exp(-ln(.71/.29)*x/40))};
\addlegendentry{Shannon}

\addplot[black,densely dotted,forget plot]
    coordinates {(40,.5) (40,.95)};

\addplot[green!60!black,thick,only marks,mark=*,
    mark size=1.8pt,
    mark options={draw=green!60!black,fill=green!60!black}]
    coordinates {
        (5,.67)
        (40,.71)
        (70,.72)
        (95,.75)
    };
\addlegendentry{Experimental data}

\end{axis}
\end{tikzpicture}
\caption{Decision accuracy and incentives.}
\label{fig:incentive-responsiveness}
\end{figure}
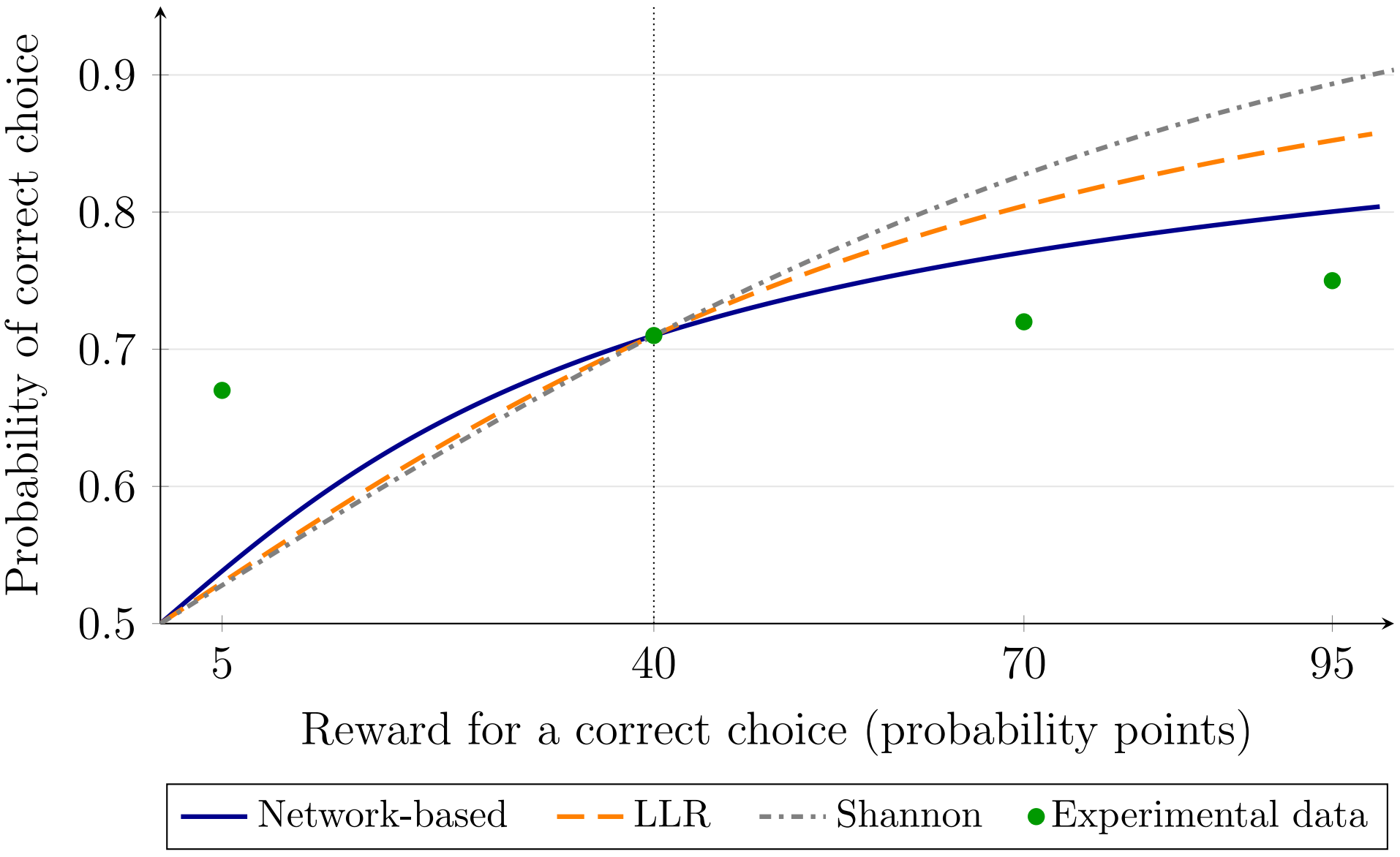

 Corollary \ref{cor:incentive-responsiveness}
relates to \citeauthor{DeanNeligh2023}'s
(\citeyear{DeanNeligh2023}) Experiment 1.2, where
subjects face a fixed binary perceptual task while
the reward for a correct choice varies.
 Figure \ref{fig:incentive-responsiveness} calibrates
the three costs to the accuracy of $71\%$
at a reward of 40 probability points using their
Table 3. Raising the reward from 40 to 95 increases observed
accuracy by four percentage points, compared with
nine under our cost, fourteen under LLR cost, and eighteen
under Shannon cost. Although none of these costs matches the aggregate-level data perfectly, our model better captures
the limited improvement in decision accuracy at higher
stakes. More generally, individual-level data would be useful to test \eqref{eq:incentive-responsiveness}. 

\section{Axiomatization}\label{sec:axiomatization}

We now ask which economically interpretable axioms on experiment costs select the proposed cost function in \eqref{eq:framework-cost}. For each matrix $W\in\cW$, let $C_W(\mu)\in\R_+$ denote the resource cost of an imperfect Blackwell experiment $\mu$ in perceptual environment $W$. 

For an imperfect experiment $\mu$ and a state feature $f\in\R^n$, define its minimum
expected squared prediction error by
$$
\mathcal R_\mu(f)
:=
\min_{g:S\to\R}\
\frac1n\sum_{i=1}^n\sum_{s\in S}
\mu_i(s)\bigl(f_i-g(s)\bigr)^2.
$$
\begin{definition}\label{def:pred-equivalence}
\normalfont 
Two imperfect experiments $\mu$ and $\nu$ are
said to be \emph{predictively equivalent} if
$\mathcal R_\mu(f)=\mathcal R_\nu(f)$ 
for every $f\in\R^n$.
\end{definition}

Predictive equivalence can be interpreted as the analogue of Blackwell equivalence between experiments restricted to quadratic prediction problems. 

\begin{axiom}[Predictive equivalence]\label{ax:pred}
For every $W\in\cW$ and every pair of imperfect experiments
$\mu$ and $\nu$,
$$
\mu \text{ and } \nu \text{ are predictively equivalent}
\quad\Longrightarrow\quad
C_W(\mu)=C_W(\nu).
$$
\end{axiom}

The axiom says that, if two experiments achieve the same minimum prediction error for every state feature, differences in their signal structures cannot justify different processing costs in the same perceptual environment.

Given two imperfect experiments $\mu$ and $\nu$ with
signal sets $S$ and $T$, respectively, define their
\textit{product experiment} $\mu\otimes\nu$ on $S\times T$
by
$(\mu\otimes\nu)_i(s,t):=\mu_i(s)\nu_i(t)$
for every $i\in\ThetaS$, $s\in S$, and $t\in T$. Under this experiment,
the decision maker observes both signals, whose realizations
are independent conditional on the state. Now, for a state feature $f\in\R^n$, define the minimum
expected squared additive prediction error by
$$
\mathcal R_{\mu,\nu}^{\otimes}(f)
:=
\min_{\substack{g:S\to\R\\ h:T\to\R}}\
\frac1n\sum_{i=1}^n\sum_{s\in S}\sum_{t\in T}
\mu_i(s)\nu_i(t)
\big(f_i-g(s)-h(t)\big)^2.
$$
This is the residual mean-squared error from the population
least-squares regression of $f_\theta$ on two sets of
signal indicators, one for each experiment, without
interaction terms. 

\begin{definition}\label{def:add-equivalence}
\normalfont
An imperfect experiment $\xi$ is said to be
\emph{additively equivalent} to a pair of imperfect
experiments $(\mu,\nu)$ if
$\mathcal R_\xi(f)=\mathcal R_{\mu,\nu}^{\otimes}(f)$
for every $f\in\R^n$.
\end{definition}

\begin{axiom}[Additive equivalence]
\label{ax:qadd}
For every $W\in\cW$ and every three imperfect experiments
$\mu$, $\nu$, and $\xi$,
$$
\xi\text{ is additively equivalent to }(\mu,\nu)
\quad\Longrightarrow\quad
C_W(\xi)=C_W(\mu)+C_W(\nu).
$$
\end{axiom}

Axiom \ref{ax:qadd} requires additivity when an
experiment reproduces the additive predictive
contributions of two conditionally independent signals.
Our cost satisfies
$C_W(\mu\otimes\nu)\geq C_W(\mu)+C_W(\nu)$ whenever
$\mu\otimes\nu$ is imperfect, with strict inequality
on connected graphs if interactions between the signals
improve prediction.\footnote{It is straightforward to prove this super-additivity property. The proof of Lemma \ref{lem:add-equivalence}
gives $\mathcal R_{\mu,\nu}^{\otimes}(f)
=n^{-1}f^\top(I+Q_\mu+Q_\nu)^{-1}f$ for every
$f\in\cH$. Since unrestricted joint prediction
weakly improves on additive prediction,
Lemma \ref{lem:pred-equivalence} implies
$(I+Q_{\mu\otimes\nu})^{-1}
\preceq(I+Q_\mu+Q_\nu)^{-1}$.
Inverting yields $Q_{\mu\otimes\nu}\succeq Q_\mu+Q_\nu$,
so \eqref{eq:maincost} gives the cost inequality.
If joint prediction strictly improves prediction
for some feature, the matrix difference is nonzero.
Connectedness then gives strict inequality because
$L_W$ is positive definite on $\cH$.} To interpret this property, consider
a physician acquiring information through a blood test
and a chest X-ray. If acquiring the results involves
independent expenditures, additivity is natural, as in
\citet{PomattoStrackTamuz2023}. If the tests share
laboratory resources, joint acquisition can generate
cost savings, as in \citet{BordoliIijima2026}.
Our model instead captures the additional effort
required to interpret the findings together when
the diagnostic value of one depends on the
other. This generates diseconomies of scope in information processing similar
to those arising from coordinating distinct activities
in organizations \citep{FallyHillberry2018} and
processing interacting elements of information
\citep{Sweller1994}. When interactions
do not improve prediction, $\mu\otimes\nu$ is
additively equivalent to $(\mu,\nu)$ and its cost is
additive.\footnote{For example, consider two conditionally
independent binary signals $s,t\in\{-1,1\}$ about
$\theta\in\{-1,1\}$, with
$\Proba_\mu(s=\theta|\theta)=(1+c)/2$ and
$\Proba_\nu(t=\theta|\theta)=(1+d)/2$, where
$c,d\in(0,1)$.
Bayes rule gives
$\E[\theta|s,t]
=(cs+dt)/(1+cdst)
=[c(1-d^2)s+d(1-c^2)t]/(1-c^2d^2)$.
Since every feature is affine in $\theta$,
its conditional mean is additively separable in the
two signals, so $\mu\otimes\nu$ is additively
equivalent to $(\mu,\nu)$.}
\begin{axiom}[Additivity of perceptual frictions]\label{ax:wadd}
For every pair $W,W'\in\cW$ and every imperfect experiment $\mu$,
$$
C_{W+W'}(\mu)
=
C_W(\mu)+C_{W'}(\mu).
$$
\end{axiom}

The sum $W+W'$ represents the superposition of two sources of perceptual difficulty on the same state space, which happens, for example, when information acquisition requires
resolving both visual and measurement frictions.
Axiom \ref{ax:wadd} abstracts from economies of scope in overcoming
these frictions, so that the resources required to
overcome one source of difficulty do not depend on
the presence of another. This is a standard property in some economic networks; e.g., \citet[][Property 4; p. 1039]{van2022degree} impose Axiom \ref{ax:wadd} on the degree measure in social networks and argue that ``Additivity is a standard axiom for allocation rules and graph power measures.''

For any pair of states $i<j$, let $E^{ij}\in\cW$ denote the unit single-link environment:
$E^{ij}_{ij}=E^{ij}_{ji}=1$ and all other entries are zero.

\begin{axiom}[Locality of perceptual frictions]\label{ax:edge}
For every pair $i<j$ and every imperfect Blackwell experiment
$\mu$,
$$
\mu_i(s)=\mu_j(s)\quad\forall s\in S
\quad\Longrightarrow\quad
C_{E^{ij}}(\mu)=0.
$$
\end{axiom}

Axiom \ref{ax:edge} requires a perceptual friction to be irrelevant
when the experiment does not distinguish the states connected
by that friction; the idea is that if states $i$ and $j$ generate identical signal distributions, observing the experiment cannot help the decision maker tell them apart.  This is natural in settings with separately costly
information-acquisition operations, such as the search problems of
\citet{GabaixLaibsonMolocheWeinberg2006} and \citet{sanjurjo2017search}, where resources are spent on opening boxes rather
than on those that remain unopened. 

\par For a permutation matrix $P$, let $\mu_P$ denote the experiment obtained by applying the same relabeling to the states of $\mu$, so its predictive-precision matrix is
$Q_{\mu_P}=PQ_\mu P^\top.$

\begin{axiom}[Label neutrality]\label{ax:anon}
For every permutation matrix $P$, every $W\in\cW$, and every imperfect experiment $\mu$,
$$
C_{PWP^\top}(\mu_P)=C_W(\mu).
$$
\end{axiom}

This axiom requires the cost of information to
depend on the perceptual relations among states
rather than on the names or labels assigned to them.

\begin{theorem}[Network-based representation]\label{thm:representation}
A family of information costs $\{C_W\}_{W\in\cW}$ satisfies Axioms
\ref{ax:pred}--\ref{ax:anon} if and only if there exists a unique constant
$\kappa\geq0$ such that, for every perceptual graph $W\in\cW$ and every imperfect experiment $\mu$,
\begin{equation}
C_W(\mu)=
\kappa\Tr(L_WQ_\mu)
=
\kappa\sum_{i<j}w_{ij}\delta_{ij}(Q_\mu).
\label{eq:maincost}
\end{equation}
\end{theorem}
Taken together, the axioms jointly
discipline how the cost of information varies with
both the experiment and the topology, so the representation provides a common
technology for studying information acquisition
across different perceptual environments.

\section{Applications}
\label{sec:applications}

This section applies our cost in three settings. Section \ref{sec:dot-application} examines perceptual tasks that are popular in psychophysics lab experiments. Section \ref{sec:traffic-application} analyzes route choice in transportation networks. Section
\ref{sec:regime-change-comparison} studies individual investment
decisions and equilibrium selection in
regime-change games. In these applications, it is without loss to identify
an experiment's signal with the optimal action it induces: garbling preserves expected gross payoff and weakly lowers information cost by Blackwell monotonicity (Proposition \ref{prop:blackwell}). This carries over to the continuum-state extension in Appendix \ref{sec:finite-signal-continuum} by taking limits.

\subsection{Perceptual tasks}
\label{sec:dot-application}

This application studies how perceptual difficulty shapes the
distribution of decision mistakes across states with identical
payoff consequences. Experiment 1.4 of \citet{DeanNeligh2023}
provides a natural setting for this analysis. Subjects observe a
display of 100 red and blue balls and choose between two actions:
one pays \$10 in the lower half of the possible states and the
other pays \$10 in the upper half. The $M$ equally likely states
are determined by the number of red balls, with the decision
cutoff at 50. Although payoffs are identical across states on
the same side of the cutoff, subjects make more mistakes near
it. We will show how our information cost accounts for this pattern
and how the distribution of mistakes changes with incentives.
\par Recenter ordered states around the payoff boundary, where
$\ThetaS=\{x_1,\ldots,x_M\}$ and
$$x_1<\cdots<x_\tau<0<x_{\tau+1}<\cdots<x_M,$$
with $M:=2\tau$, for $\tau\geq1$, so $x_j$ represents the distance from the payoff cutoff and
$$
\varDelta_j:=
\begin{cases}
-z,&j\leq \tau,\\
z,&j\geq \tau+1
\end{cases}
\label{eq:dot-delta}
$$
is the payoff difference where
$z>0$ is a constant. The experiment therefore corresponds to a common payoff difference on each side of the
cutoff, up to a normalization of utility. 
\par Recall from Section \ref{sec:graph-examples}  that numerical magnitudes can be ordered and represented by a path graph, so let this adjacent-state structure represent the perceptual topology as in \citet[][Section III.A]{HebertWoodford2021}. Let $s_j$ denote the probability of choosing the action
that is optimal above the cutoff. This is the binary-action
problem \eqref{eq:binary-choice-problem} with
$g=\varDelta/M$, since states are equally likely and $z$
already incorporates the stakes. Recall the definitions
of $D$ and $r$ from Section \ref{sec:decision-problems} and let $\eta:=D/(2\kappa M)$.

\begin{lemma}\label{thm:graph-smoothing}
An interior nonconstant rule $s$ is optimal if and only if
\begin{equation}
s=\eta(L_W+rI)^{-1}\varDelta+\tfrac12\one.
\label{eq:graph-smoothing}
\end{equation}
\end{lemma}

The payoff has a jump at the decision
boundary, but reproducing that jump in choice
probabilities is costly because adjacent counts are
 perceptually linked. The operator $(L_W+rI)^{-1}$
 spreads the influence
of the payoff boundary across neighboring states. To see which components of the payoff profile are most
strongly affected by perceptual difficulty, let
$\{\phi_k\}_{k=0}^{M-1}$ be an orthonormal eigenbasis
of $L_W$, with $\phi_0=\one/\sqrt M$ and
$L_W\phi_k=\lambda_k\phi_k$, where $\lambda_0=0$.
As in Proposition \ref{prop:spectral-prices},
$\lambda_k=D_W(\phi_k)$ measures the perceptual
difficulty of the feature $\phi_k$. The next result uses this spectral decomposition in Lemma \ref{thm:graph-smoothing}.
\begin{corollary}
\label{cor:spectral-filter}
If $\{\phi_k\}_{k=0}^{M-1}$ is an orthonormal eigenbasis
of $L_W$ and $W$ is connected, then
\begin{equation}
s=
\eta
\sum_{k=1}^{M-1}
\frac{\varDelta^\top\phi_k}{\lambda_k+r}\phi_k+\frac{1}{2}\,\one.
\label{eq:spectral-filter}
\end{equation}
\end{corollary}

Corollary \ref{cor:spectral-filter} shows that payoff
components that vary sharply across highly connected
states are attenuated more heavily than those that vary
smoothly, so perceptual difficulty determines which
incentive components are transmitted most
strongly into behavior.

\subsubsection{A tractable special case}
The solution in \eqref{eq:spectral-filter} takes an explicit form when the path graph is homogeneous as in \citet[][Section II.C]{HebertWoodford2021}, i.e., when every adjacent edge has
the same weight $w>0$. The interpretation is that it is equally difficult to distinguish two neighboring states at all points on the path. Define
$\vartheta:=\operatorname{arcosh}(1+r/(2w))$ and $c:=\eta z/r$.

\begin{corollary}
\label{cor:distance-profile}
For $d=1,\ldots,\tau$, every interior nonconstant solution $s$ satisfies
\begin{equation}
\begin{aligned}
s_{\tau+d}
&=
c\left(
1-
\frac{\cosh((\tau-d+\tfrac12)\vartheta)}
{\cosh(\tau\vartheta)\cosh(\vartheta/2)}
\right)+\frac12,\\
s_{\tau+1-d}&=1-s_{\tau+d},\\
s_{\tau+d+1}-s_{\tau+d}
&=
\frac{
2c\sinh(\vartheta/2)\sinh((\tau-d)\vartheta)}
{\cosh(\tau\vartheta)\cosh(\vartheta/2)}
>0
\qquad (d<\tau).
\end{aligned}
\label{eq:distance-profile}
\end{equation}
The increments in the last equation of \eqref{eq:distance-profile} are strictly decreasing in $d$.
\end{corollary}

The hyperbolic form in Corollary \ref{cor:distance-profile} clarifies the spatial decay of the threshold effect. The parameter
$\vartheta=\operatorname{arcosh}(1+\frac{r}{2w})$
acts as an inverse smoothing length. Holding $r$ fixed, a larger adjacent-state weight $w$
lowers $\vartheta$ and
allows the influence of the payoff boundary to propagate farther along the path; a larger
$r$ raises $\vartheta$ and localizes that influence more tightly around the threshold. The last
equation of \eqref{eq:distance-profile} gives the corresponding behavioral restriction: accuracy
improves as the stimulus moves outward, but the successive improvements shrink because
$\sinh((\tau-d)\vartheta)$ falls with distance. Moreover, \eqref{eq:distance-profile} gives the response profile explicitly
conditional on the two endogenous scalars $r$ and $c$. Substituting this profile into the definitions of $r$
and $c$ yields two scalar consistency conditions.

\par A numerical example illustrates how the perceptual
topology shapes the distribution of decision mistakes.
Consider the eight-state treatment of Experiment 1.4
in \citet{DeanNeligh2023}, where $\tau=4$ and the
states correspond to 47 through 54 red balls.
We normalize $z=1$ and consider a homogeneous
path with $w=\kappa=1$. Solving the consistency
conditions in \eqref{eq:distance-profile} gives
$r\approx0.089$ and $c\approx0.894$.

\begin{figure}[hbt!]
\centering
\begin{tikzpicture}
\begin{axis}[
    width=.80\textwidth,
    height=.48\textwidth,
    xlabel={Number of red balls},
    ylabel={Probability of correct choice},
    xmin=46.7,
    xmax=54.3,
    ymin=.55,
    ymax=.95,
    xtick={47,48,49,50,51,52,53,54},
    ytick={.55,.60,.65,.70,.75,.80,.85,.90,.95},
    yticklabel style={
        /pgf/number format/fixed,
        /pgf/number format/precision=2
    },
    axis lines=left,
    ymajorgrids=true,
    grid style={gray!20},
    legend style={
        at={(0.5,-0.20)},
        anchor=north,
        legend columns=2,
        draw=black,
        font=\footnotesize,
        /tikz/every even column/.append style={
            column sep=0.35cm
        }
    }
]

\addplot[black,densely dotted,forget plot]
    coordinates {(50.5,.55) (50.5,.95)};

\addplot[darkblue,very thick,mark=none]
    coordinates {
        (47,.896732)
        (48,.852283)
        (49,.759416)
        (50,.609832)
        (51,.609832)
        (52,.759416)
        (53,.852283)
        (54,.896732)
    };
\addlegendentry{Homogeneous path}

\addplot[green!60!black,thick,only marks,mark=*,
    mark size=2.2pt,
    mark options={
        draw=green!60!black,
        fill=green!60!black
    }]
    coordinates {
        (47,.807)
        (48,.831)
        (49,.798)
        (50,.696)
        (51,.655)
        (52,.756)
        (53,.788)
        (54,.790)
    };
\addlegendentry{Experimental data}

\end{axis}
\end{tikzpicture}
\caption{Decision accuracy across states in Experiment
1.4.}
\label{fig:distance-profile-example}
\end{figure}
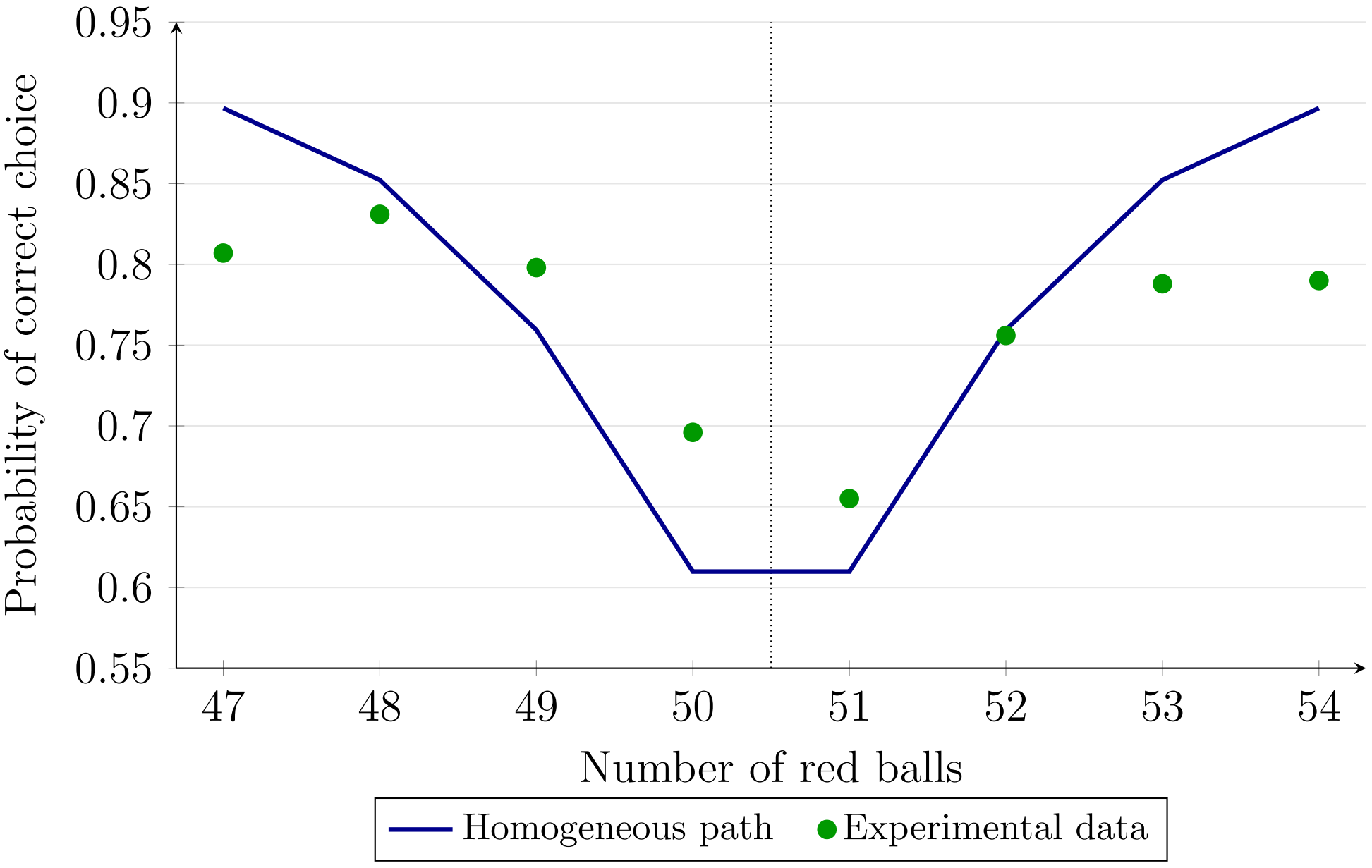

Figure \ref{fig:distance-profile-example} compares
our model's response profile with the aggregate
state-dependent choice frequencies in
\citet[][Figure 5]{DeanNeligh2023}.
This illustration shows that our simple parametrization $z=w=\kappa=1$ reproduces the qualitative shape of the aggregate-level data, so the concentration of
mistakes near the boundary emerges from the
interaction between the perceptual topology and
payoffs. 
{
\paragraph{Psychometric curves.} The explicit response profile in Corollary \ref{cor:distance-profile} also allows us to
study how economic incentives affect the shape of
the psychometric curve. For $\tau\geq2$, the difference $s_{\tau+1}-s_\tau$ measures the change in the probability of
choosing the high-state action across the decision
boundary, and $s_{\tau+d+1}-s_{\tau+d}$ measures the corresponding
change between adjacent states farther from the
boundary for $d=1,\ldots,\tau-1$.

\begin{corollary}[Psychometric curve]
\label{cor:psychometric-shape}
If the
optimal rule is interior and nonconstant, then
\begin{equation}
\frac{s_{\tau+d+1}-s_{\tau+d}}{s_{\tau+1}-s_\tau}
=
\frac{\sinh((\tau-d)\vartheta)}
{\sinh(\tau\vartheta)};\qquad \vartheta
=
\operatorname{arcosh}\left(
1+
\frac{\sum_{j=1}^{M-1}(s_{j+1}-s_j)^2}
{2\sum_{j=1}^M s_j(1-s_j)}
\right),
\label{eq:psychometric-slope-ratio}
\end{equation}
for $d=1,\ldots,\tau-1$ and $\tau\geq2$. Holding $W$ and $\kappa$ fixed,
an increase in $z$ strictly
reduces every ratio on the left of \eqref{eq:psychometric-slope-ratio},
provided the optimal rules at both stake levels are
interior.
\end{corollary}

Corollary \ref{cor:psychometric-shape} shows that higher stakes make the psychometric
curve steeper near the decision boundary relative
to its slope elsewhere. Economically, as the
decision maker acquires more information, her
behavior becomes increasingly sensitive to small
changes in the stimulus where those changes affect
which action is optimal. 
}

\par
\begin{figure}[hbt!]
\centering
\begin{tikzpicture}
\begin{axis}[
    width=.78\textwidth,
    height=.50\textwidth,
    xlabel={Number of red balls},
    ylabel={Probability of choosing the high-state action},
    xmin=47,
    xmax=54,
    ymin=0,
    ymax=1,
    xtick={47,48,49,50,51,52,53,54},
    ytick={0,.25,.5,.75,1},
    grid=major,
    legend style={
        at={(0.5,-0.20)},
        anchor=north,
        legend columns=4,
        font=\scriptsize
    }
]

\addplot+[blue,thick,mark=triangle*] coordinates {
    (47,.193447)
    (48,.229823)
    (49,.304103)
    (50,.419410)
    (51,.580590)
    (52,.695897)
    (53,.770177)
    (54,.806553)
};
\addlegendentry{$z=0.5$}

\addplot+[black,thick,mark=*,
    mark options={draw=black,fill=black}] coordinates {
    (47,.103268)
    (48,.147717)
    (49,.240584)
    (50,.390168)
    (51,.609832)
    (52,.759416)
    (53,.852283)
    (54,.896732)
};
\addlegendentry{$z=1$}

\addplot+[orange,thick,mark=square*,
    mark options={draw=orange,fill=orange}] coordinates {
    (47,.036631)
    (48,.084117)
    (49,.186912)
    (50,.361947)
    (51,.638053)
    (52,.813088)
    (53,.915883)
    (54,.963369)
};
\addlegendentry{$z=2$}

\addplot+[black,dashed,thick,mark=none] coordinates {
    (47,.220434)
    (50.5,.220434)
    (50.5,.779566)
    (54,.779566)
};
\addlegendentry{Shannon}

\addplot[gray,dotted,forget plot] coordinates {
    (50.5,0)
    (50.5,1)
};

\end{axis}
\end{tikzpicture}
\caption{Psychometric curves for the eight-state
perceptual task. 
}
\label{fig:psychometric-profile}
\end{figure}
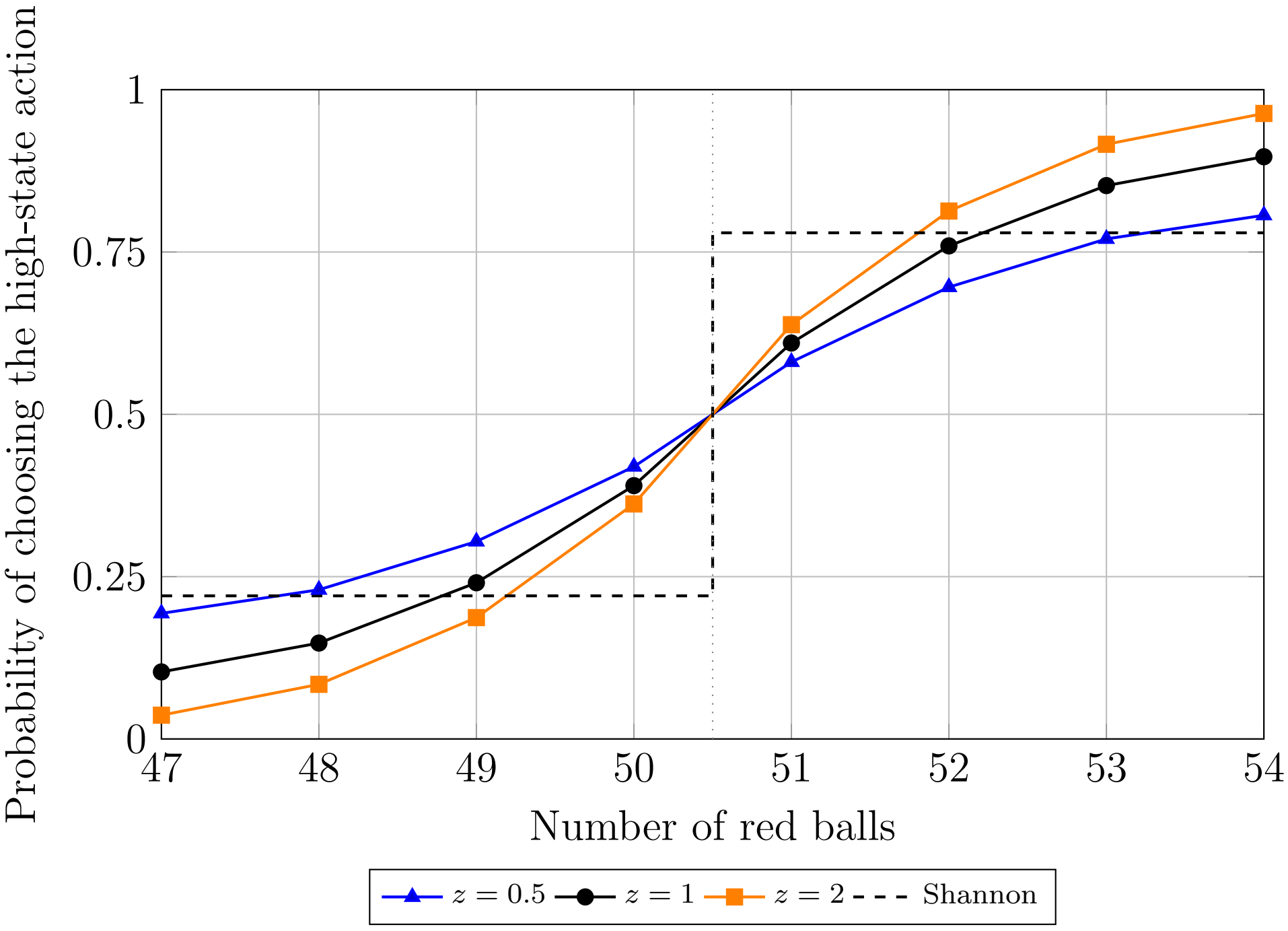

 To examine the psychometric curve, Figure
\ref{fig:psychometric-profile} plots the probability
of choosing the action that is optimal above the
cutoff. We retain the homogeneous normalization
$w=\kappa=1$ with three values of $z\in\{0.5,1,2\}$ and their associated response profiles are interior. For comparison, we also plot the Shannon response
calibrated to match the average accuracy generated
by our model at $z=1$. The figure illustrates two implications of the model. First, at a given stake level, choice
probabilities vary across states
with identical payoff consequences, while
the Shannon response is constant within each
payoff region. Second, higher stakes concentrate
the variation in choice probabilities more heavily
around the decision boundary, as established in
Corollary \ref{cor:psychometric-shape}. 

{\paragraph{Summary.} This application illustrates why the way perceptual difficulties are aggregated matters. \citet[Section III.A]{HebertWoodford2021}
study the same adjacent-state perceptual structure,
but evaluate information separately within each
neighborhood. With Shannon entropy as the local
measure of information, the marginal cost of
improving discrimination depends nonlinearly on choice probabilities within that neighborhood.
Similarly, the pairwise relative entropies in
\citet[Section V.E]{PomattoStrackTamuz2023}
produce nonlinear optimality conditions in
individual choice probabilities, including when
positive difficulty is assigned only to adjacent
states. Both papers illustrate numerically how
their costs generate psychometric curves, but they do not obtain explicit closed-form solutions such as \eqref{eq:distance-profile} and \eqref{eq:psychometric-slope-ratio}. Our model's restriction on how incentives change the psychometric curve could be tested by
combining the variation in rewards of Experiment 1.2
with the variation in perceptual distance of Experiment
1.4 in \citet{DeanNeligh2023}.
}
\subsection{Traffic map and route choice}
\label{sec:traffic-application}

The value of traffic information depends on the routes available to travelers and on how conditions on individual roads affect their relative travel times.  We build on
\citet{JiangFosgerauLo2019}, who introduce rational inattention into route choice under uncertain travel times. This application studies how the configuration of available routes determines which distinctions in the traffic map are valuable and how costly those distinctions are to make.

The transportation network is composed of road segments (or links) that connect an origin to a destination, and each route is a collection of links. Travel times are stochastic, and a traveler chooses how much costly information to process before selecting a route. The network has links $\{1,\ldots,L\}$ and a traffic state is a vector $$\theta=(\theta_1,\ldots,\theta_L)\in\ThetaS:=\{-1,1\}^L,$$ distributed uniformly, where $-1$ and $1$ denote the good $(G)$ and bad $(B)$ conditions, respectively, and link $\ell$ has travel time $t_\ell(\theta_\ell)=\bar t_\ell+\sigma_\ell\theta_\ell$, where $\bar t_\ell>\sigma_\ell\geq0$. For each $\ell$, write $\theta^{(\ell)}$ for the state obtained by reversing only coordinate $\ell$. Two traffic states are neighbors when they differ only in the condition of one link and all other link conditions are unchanged. To preserve the link symmetry of the benchmark model, impose the following invariance on these one-link differences: before route payoffs are considered, resolving a good/bad condition has the same primitive processing requirement for every link. The common scale is absorbed by $\kappa$, so each such neighboring pair receives unit weight. The state vector records the individual road conditions that must be processed, so the resulting perceptual graph is the $L$-dimensional hypercube with
\begin{equation}
 w_{\theta\theta'}=\mathds{1}\big\{\theta'=\theta^{(\ell)}\text{ for some }\ell\big\},
 \qquad
 D_W(f)=\frac12\sum_{\theta\in\ThetaS}\sum_{\ell=1}^L
 \bigl(f_\theta-f_{\theta^{(\ell)}}\bigr)^2.
 \label{eq:traffic-cube}
\end{equation}

\begin{figure}[hbt!]
\centering
\begin{tikzpicture}[scale=0.95,every node/.style={font=\small}]
  
  \node[circle,draw,minimum size=0.55cm] (o) at (0,0) {$O$};
  \node[circle,draw,minimum size=0.55cm] (d) at (3.4,0) {$D$};
  \draw[->] (o) to[bend left=28] node[above] {link 1} (d);
  \draw[->] (o) to[bend right=28] node[below] {link 2} (d);
  \node at (1.7,-2.7) {Transport network};

  \begin{scope}[xshift=1.5cm]
    \node[circle,draw,minimum size=0.92cm] (gg) at (6.0,1.30) {$(G,G)$};
    \node[circle,draw,minimum size=0.92cm] (bg) at (8.7,1.30) {$(B,G)$};
    \node[circle,draw,minimum size=0.92cm] (gb) at (6.0,-1.10) {$(G,B)$};
    \node[circle,draw,minimum size=0.92cm] (bb) at (8.7,-1.10) {$(B,B)$};
    \draw (gg) -- node[midway,above=3pt] {link 1} (bg);
    \draw (gb) -- node[midway,below=3pt] {link 1} (bb);
    \draw (gg) -- node[midway,left=5pt] {link 2} (gb);
    \draw (bg) -- node[midway,right=5pt] {link 2} (bb);
    \node at (7.35,-2.7) {Traffic-state topology};
  \end{scope}
\end{tikzpicture}
\caption{A route-choice network and the induced traffic-state topology. $O$ and $D$ denote the origin and destination. Each link is in either a good state $G$ or a bad state $B$, and the ordered pair at a node of the right panel lists the conditions of links 1 and 2, respectively. 
}
\label{fig:traffic-cube}
\end{figure}
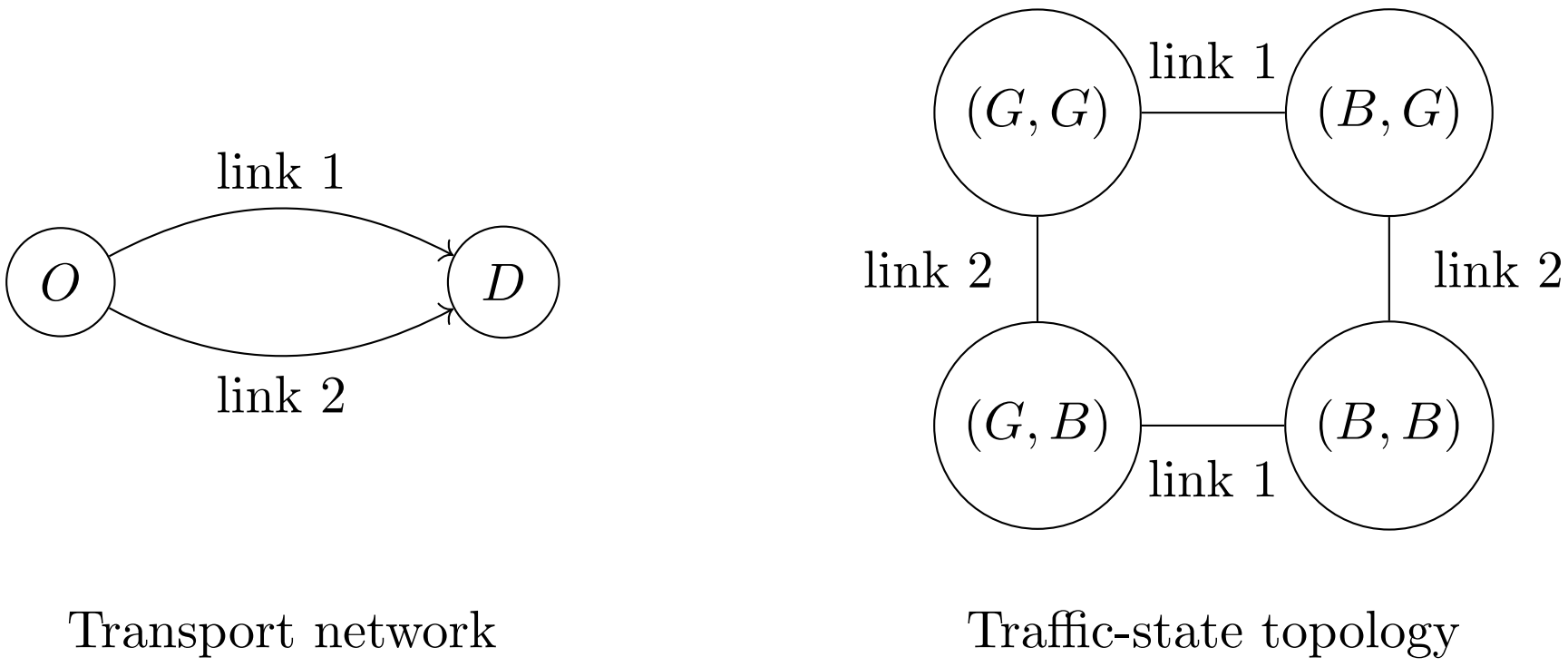

Economically, the hypercube represents a road-by-road breakdown of the traffic map. Each of the $L$ dimensions corresponds to one road, each corner is a full list of road conditions, and each edge connects two maps that differ on only a single road. Thus, the perceptual topology of the information problem is inherited from the same link-by-link decomposition that generates route travel times; Figure \ref{fig:traffic-cube} illustrates this.

\par Fix two routes $a$ and $b$, and let $R_{\ell a}\in\{0,1\}$ indicate whether route $a$ uses link $\ell$, so that route $r \in \{a,b\}$ has total travel time $c_r(\theta) := \sum_{\ell=1}^L R_{\ell r} t_\ell(\theta_\ell)$, and the traveler's gross payoff from taking $r$ is $-c_r(\theta)$. Let $\varDelta_\theta:=c_b(\theta)-c_a(\theta)$ be the travel-time advantage of route $a$. Then, $\varDelta_\theta=\bar\varDelta+\sum_{\ell=1}^L\beta_\ell\theta_\ell$, where $\bar\varDelta:=\sum_\ell\bar t_\ell(R_{\ell b}-R_{\ell a})$ and $\beta_\ell:=\sigma_\ell(R_{\ell b}-R_{\ell a})$. Let $g_\theta=\mathds{1}\{\varDelta_\theta>0\}$ indicate which route is shorter. Link $\ell$ is  \textit{pivotal} at $\theta$ when $g_\theta\neq g_{\theta^{(\ell)}}$. Define $\varrho_\ell:=\Proba_\pi(g_\theta\neq g_{\theta^{(\ell)}})$ under the uniform reference distribution $\pi$. For $\zeta\in[0,1)$, let $\mu_\zeta$ recommend the shorter route with probability $(1+\zeta)/2$ in every state.

\begin{lemma}\label{prop:traffic-pivotal}
If $\varDelta_\theta\neq0$ for every $\theta$, then the symmetric recommendation $\mu_\zeta$ has cost
\begin{equation*}
 C_W(\mu_\zeta)=2\kappa\frac{\zeta^2}{1-\zeta^2}\sum_\ell\varrho_\ell.
\end{equation*}
\end{lemma}

For any given accuracy $(1+\zeta)/2\in(1/2,1)$, the cost $C_W(\mu_\zeta)$ depends on the network only through $\sum_\ell\varrho_\ell$, which measures how frequently a change in a single road's condition reverses the route ranking. This sharpens the
shortest-path frequencies emphasized in the
numerical analysis of \citet{JiangFosgerauLo2019}:
two environments can give each route the same
unconditional probability of being shortest while
differing in the cost of identifying the shorter
route with a given accuracy in every state.

\begin{obs}[Pivotal links]\label{cor:traffic-pivotal-link}
Suppose $\varDelta_\theta\neq0$ for every $\theta$. Then, for every link $\ell$,
$\varrho_\ell=\Proba_\pi\big(|\bar\varDelta+\sum_{m\neq\ell}\beta_m\theta_m|<|\beta_\ell|\big)$.
Thus, a link shared by both routes is never pivotal, and, holding all other link exposures fixed, $\varrho_\ell$ is weakly increasing in $|\beta_\ell|$.
\end{obs}

Observation \ref{cor:traffic-pivotal-link} shows that a route-specific link matters in states where the remaining network leaves the two routes close enough that this link can reverse their ranking. Greater variability on that link enlarges the set of such states. A common link moves both route travel times, so it carries no information relevant for choosing between them.

\par We now let information choice be endogenous. Let $s_\theta$ be the probability of choosing route $a$ in state $\theta$. Measuring payoffs relative to always taking route $b$, the traveler solves
\begin{equation}
 \max_{s\in[0,1]^{2^L}}
 \left\{
 \frac1{2^L}\sum_{\theta\in\ThetaS}\varDelta_\theta s_\theta
 -\kappa\,\frac{s^\top L_Ws}{\sum_{\theta\in\ThetaS}s_\theta(1-s_\theta)}
 \right\}.
 \label{eq:traffic-choice}
\end{equation}

\begin{lemma}[Common-link irrelevance]\label{prop:traffic-common-link}
Every finite-cost rule can be replaced by a weakly cheaper rule with the same expected travel payoff that is independent of the traffic condition on every link shared by routes $a$ and $b$.
\end{lemma}

Lemma \ref{prop:traffic-common-link} is stronger than saying that common links cancel from the realized travel-time gap. It says that an optimal information strategy never spends predictive precision on those links. Route overlap therefore reduces the dimension of the information problem before the traveler chooses how precisely to discriminate among the remaining states. This irrelevance of shared links is natural in a route-choice setting: traffic information is valuable only insofar as it changes the relative attractiveness of the available routes.

To obtain a closed-form solution, consider the balanced case $\bar\varDelta=0$ and define $\tau:=\E_\pi[\varDelta_\theta^2]=\sum_\ell\beta_\ell^2>0$. The next result exploits the geometry of the traffic-state cube: every additive link feature $\sum_\ell\beta_\ell\theta_\ell$ is an eigenvector of $L_W$ with eigenvalue $2$.

\begin{theorem}[Travel-time-gap response]\label{thm:traffic-gap}
Let
$\alpha^*\in\big(0,\frac{1}{2\sqrt{\tau} }\big)$
be the unique solution to
\begin{equation}
 \kappa\alpha^*=\Big(\frac14-(\alpha^*)^2\tau\Big)^2.
 \label{eq:traffic-alpha}
\end{equation}
If $\alpha^*\max_\theta|\varDelta_\theta|<\frac{1}{2}$, the unique optimum of
\eqref{eq:traffic-choice} is
$s_\theta^*=\frac{1}{2}+\alpha^*\varDelta_\theta$. Also, $\alpha^*$ is
strictly decreasing in $\kappa$ and $\tau$, while $\alpha^*\sqrt{\tau}$ is strictly
decreasing in $\kappa$ and strictly increasing in $\tau$.
\end{theorem}
Although the  state contains $2^L$ realizations,
the interior optimum depends on the state only through
the  travel-time gap. More expensive information
flattens the response to a  cost difference.
Across balanced environments with interior optima,
greater  travel-time variability lowers
the response per unit of realized gap but raises
the cross-state dispersion of route choice,
$\sqrt{\E[(s_\theta^*-1/2)^2]}=\alpha^*\sqrt{\tau}$.
Since
$\tau=\sum_{\ell:R_{\ell a}\neq R_{\ell b}}\sigma_\ell^2$,
route overlap reduces rerouting insofar as it reduces
$\tau$ while preserving balance and interiority.
\par  \citeauthor{JiangFosgerauLo2019}'s (\citeyear{JiangFosgerauLo2019}) Shannon model
has a different  restriction. In a symmetric
two-route problem, its first-order condition makes
the log odds of choosing route $a$ affine in
$\varDelta_\theta$, while Theorem
\ref{thm:traffic-gap} makes the choice probability
 affine in $\varDelta_\theta$ on the interior region.

\subsubsection{Congestion feedback}
\label{sec:traffic-equilibrium}

Cheaper traffic information allows travelers to respond more
effectively to changing road conditions. When many travelers
respond to the same conditions, however, their decisions affect
congestion and hence the value of the information they acquire.
To study this interaction, we introduce congestion into the
preceding route-choice problem, following the equilibrium
approach of \citet{JiangFosgerauLo2019}.

\par Consider the two-route network of Figure \ref{fig:traffic-cube}
with a unit mass of ex ante identical travelers and independent,
uniform route-specific traffic conditions. Following
\citet[][eq. (17)]{JiangFosgerauLo2019}, we use the so-called Bureau of
Public Roads travel-time function
$$
f_\chi(m):=t_\chi^0
\left[1+\beta\Big(\frac{m}{h_\chi}\Big)^\gamma\right],
\qquad \chi\in\{-1,1\},
$$
where $m$ denotes route flow, $t_\chi^0:=\bar t+\sigma\chi$ is
free-flow travel time, $h_{-1}>h_1>0$ are road capacities,
$\bar t>\sigma\geq0$, and $\beta,\gamma>0$.
As in \citet{JiangFosgerauLo2019}, adverse road conditions
reduce capacity. We also allow them to increase free-flow
travel time. Write $b_\chi:=\beta t_\chi^0/h_\chi^\gamma$.

\par If $s_\theta$ is the share choosing route 1 in state
$\theta$, travel times are
$c_1(\theta;s)=f_{\theta_1}(s_\theta)$ and
$c_2(\theta;s)=f_{\theta_2}(1-s_\theta)$.
Each traveler takes travel times as given when choosing an
information strategy. Under exact aggregation, equilibrium
conditional choice probabilities coincide with the route
shares that generate these travel times. When road conditions differ, let $p$ denote the share
choosing the route in good condition. Its travel-time advantage
is $\varDelta(p):=
f_1(1-p)-f_{-1}(p)
=2\sigma+b_1(1-p)^\gamma-b_{-1}p^\gamma.$
Assume $b_{-1}>2\sigma$, so that sufficiently heavy traffic
can eliminate the advantage of the road in good condition.

\begin{proposition}\label{thm:traffic-equilibrium}
For every $\kappa>0$, there exists a unique equilibrium
in conditional choice probabilities. It is interior and satisfies
$s_\theta=\frac12+
(p_\kappa-\frac12)
\frac{\theta_2-\theta_1}{2},$
where $p_\kappa\in(1/2,1)$ is the unique solution to
$\varDelta(p_\kappa)=
\frac{16\kappa(p_\kappa-1/2)}
{[1-2(p_\kappa-1/2)^2]^2}.$
Moreover, $p_\kappa$ is strictly decreasing in $\kappa$,
while the equilibrium travel-time advantage
$\varDelta(p_\kappa)>0$ is strictly increasing in $\kappa$.
As $\kappa\downarrow0$, $p_\kappa$ converges to the share
that equalizes travel times.
\end{proposition}

Cheaper information makes route choices more responsive to
traffic conditions and compresses the travel-time gap between
routes, consistent with \citet{JiangFosgerauLo2019}.
Congestion dampens the value of information because rerouting
reduces the travel-time advantage that makes information valuable.

\par The \textit{system travel time}, denoted $T(\kappa)$, is
the expected total physical travel time across travelers, excluding
information costs:
$T(\kappa):=\E_\pi[s_\theta c_1(\theta;s)
+(1-s_\theta)c_2(\theta;s)]$.

\begin{obs}\label{cor:traffic-system-time}
If $\sigma=0$, $T(\kappa)$ is strictly increasing in $\kappa$.
If $\sigma>0$, system travel time is uniquely minimized at
some $\kappa^*>0$, characterized by
$\varDelta(p_{\kappa^*})
=\frac{2\gamma\sigma}{1+\gamma}.$
Moreover, $T(\kappa)$ is strictly decreasing for
$\kappa<\kappa^*$ and strictly increasing for
$\kappa>\kappa^*$.
\end{obs}

The effect of cheaper information on system travel time depends on the source of travel-time differences. When road conditions affect capacity alone, information improves traffic assignment. When they also affect free-flow travel times, travelers can overuse the road with lower free-flow travel time because they disregard the congestion imposed on others. This mechanism arises from the congestion externality; our cost determines how equilibrium rerouting responds to $\kappa$ and hence the information-cost level that minimizes system travel time.
This provides an analytic counterpart to the role
of free-flow travel-time differences in the numerical
analysis of \citet[][Section 4.3.2]{JiangFosgerauLo2019}.

{\subsection{Regime-change game}
\label{sec:regime-change-comparison}
This application studies how perceptual difficulty affects
the coordination of economic agents. We consider
\citeauthor{MorrisShin1998}'s
(\citeyear{MorrisShin1998}) regime-change problem,
studied with costly information by
\citet{HebertWoodford2021} and \citet{MorrisYang2022}.

\par The environment consists of a continuum of
agents deciding whether to invest. The state
$x$ is uniformly distributed on $[0,1]$, investment
costs $t\in(0,1)$, and an investor receives one
if the regime changes. If $l(x)$ denotes the
fraction investing in state $x$, the regime changes
when $l(x)\geq1-x$. Following
\citet{HebertWoodford2021}, we study symmetric
monotone equilibria and assume exact aggregation:
the fraction investing in state $x$ equals each
agent's probability of investing in that state. In a symmetric monotone equilibrium with
an interior regime-change cutoff $\Psi\in(0,1)$,
the regime changes if and only if $x\geq\Psi$.
Taking the aggregate outcome as given, an agent
therefore faces the payoff difference
$\varDelta_\Psi(x)=\mathds{1}\{x\geq\Psi\}-t$
between investing and not investing.}
\par  If $s(x)$ denotes the probability of
investing in state $x$, the interior problem becomes
\begin{equation}
\max_{s}
\left\{
\int_0^1\varDelta_\Psi(x)s(x)\,dx
-
\kappa
\frac{\int_0^1(s'(x))^2\,dx}
{\int_0^1s(x)(1-s(x))\,dx}
\right\},
\label{eq:regime-change-problem}
\end{equation}
where the second term is the continuous-state limit of our binary-signal cost in \eqref{eq:binarycost}; see Appendix \ref{sec:continuum} for derivations.
The maximization is over absolutely continuous rules taking values in
$[0,1]$ whose slope is square-integrable.\footnote{Appendix
\ref{sec:regime-technical} states the domain of optimization formally and proves existence
of an optimum.} Call a rule interior if $0<s(x)<1$ for all $x\in[0,1]$. For an interior
nonconstant rule $s$ in \eqref{eq:regime-change-problem}, define
$N:=\int_0^1(s'(x))^2dx$, $D:=\int_0^1s(x)(1-s(x))dx$,
$r:=N/D$, $\eta:=D/(2\kappa)$, $c:=\eta/r$, and
$\omega:=\sqrt r$.

\begin{theorem}[Regime-change response]
\label{prop:regime-change-response}
Fix $\Psi\in(0,1)$. Problem \eqref{eq:regime-change-problem} has at most
one interior nonconstant optimum. Whenever such an optimum $s$ exists, it
satisfies
\begin{equation}
s(x)
=
\begin{cases}
\displaystyle
\frac12+c\Big[
-t+
\frac{\sinh(\omega(1-\Psi))}{\sinh(\omega)}
\cosh(\omega x)
\Big],
& x\leq\Psi,\\[3mm]
\displaystyle
\frac12+c\Big[
1-t-
\frac{\sinh(\omega\Psi)}{\sinh(\omega)}
\cosh(\omega(1-x))
\Big],
& x\geq\Psi.
\end{cases}
\label{eq:regime-change-response}
\end{equation}
\begin{enumerate}
    \item The response is continuously differentiable, strictly increasing on
    $(0,1)$, strictly convex on $(0,\Psi)$, and strictly concave on
    $(\Psi,1)$. Thus, its slope is maximized at $\Psi$.
    \item Under exact aggregation, a symmetric monotone
equilibrium with an interior nonconstant investment rule
and regime-change cutoff $\Psi$ satisfies
    \begin{equation}
    s(\Psi)=1-\Psi.
    \label{eq:regime-change-fixed-point}
    \end{equation}
    Conversely, if \eqref{eq:regime-change-fixed-point} holds, then the strictly
    increasing rule in \eqref{eq:regime-change-response} generates regime
    change if and only if $x\geq\Psi$.
\end{enumerate}
\end{theorem}
The optimal response in \eqref{eq:regime-change-response} is explicit conditional on the scalars $r$ and $c$. Substituting it into the definitions $r=N/D$ and $c=\eta/r$ yields two scalar consistency conditions for these quantities, so the infinite-dimensional information problem reduces to determining two scalars and then evaluating the explicit response formula. 

\begin{figure}[hbt!]
\centering
\begin{tikzpicture}
\begin{axis}[
    width=.74\textwidth,
    height=.440\textwidth,
    xlabel={\footnotesize State $x$},
    ylabel={\footnotesize Fraction investing},
    xmin=0,
    xmax=1,
    ymin=0,
    ymax=1,
    xtick={0,.25,.5,.75,1},
    ytick={0,.25,.5,.75,1},
    legend style={at={(0.5,-0.22)},anchor=north,legend columns=2}
]
\addplot+[thick,mark=none] coordinates {
    (0,.127833)
    (.05,.131234)
    (.10,.141476)
    (.15,.158672)
    (.20,.183011)
    (.25,.214760)
    (.30,.254270)
    (.35,.301975)
    (.40,.358400)
    (.45,.424167)
    (.50,.500000)
    (.55,.575833)
    (.60,.641600)
    (.65,.698025)
    (.70,.745730)
    (.75,.785240)
    (.80,.816989)
    (.85,.841328)
    (.90,.858524)
    (.95,.868766)
    (1,.872167)
};
\addlegendentry{\footnotesize Optimal investment $s(x)$}

\addplot+[dashed,mark=none] coordinates {
    (0,1)
    (1,0)
};
\addlegendentry{\footnotesize Critical mass $1-x$}

\addplot[dotted] coordinates {(.5,0) (.5,1)};

\node[anchor=south west] at (axis cs:.5,.03) {\footnotesize $\Psi=\frac12$};
\end{axis}
\end{tikzpicture}
\caption{Explicit regime-change response.}
\label{fig:regime-change-response}
\end{figure}
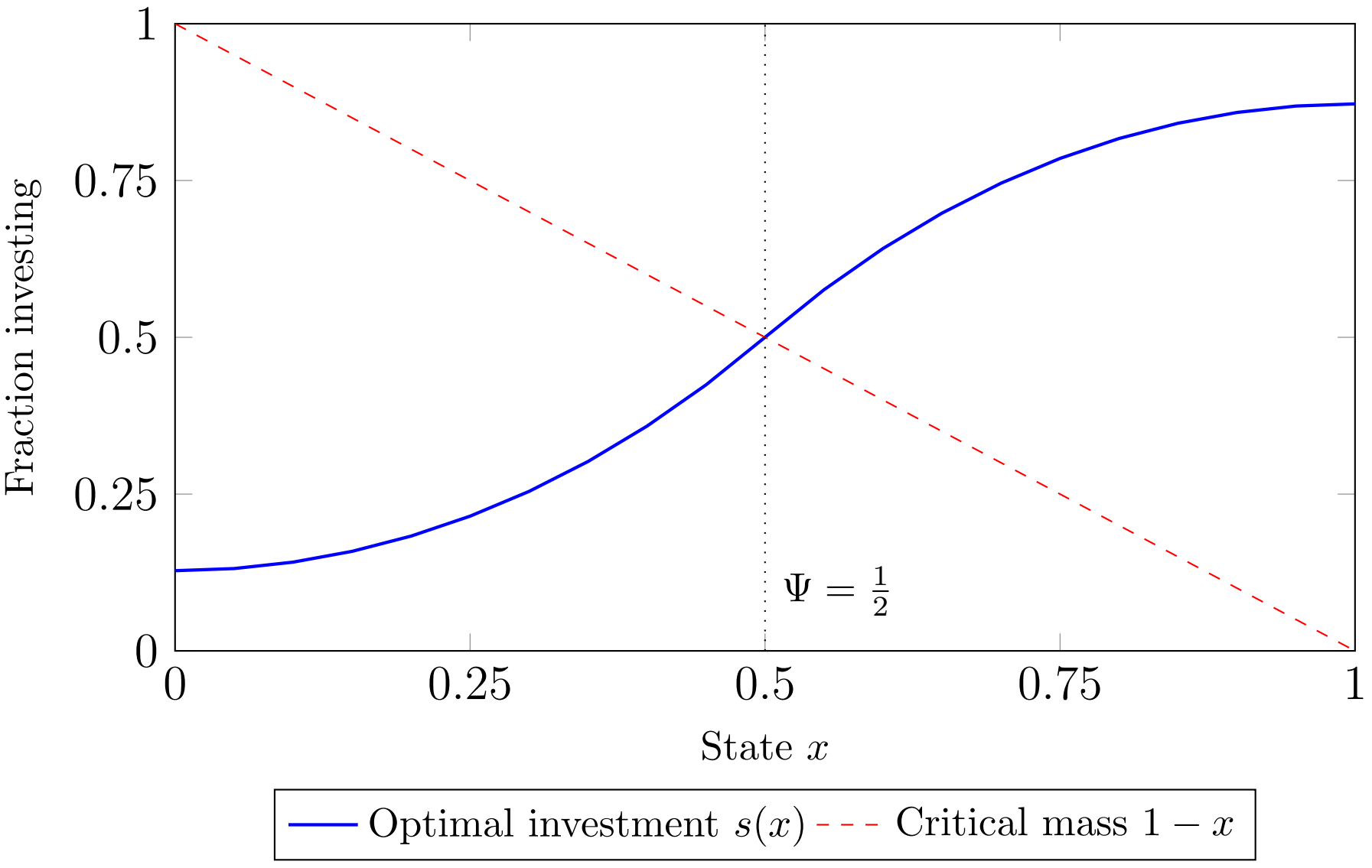

Figure \ref{fig:regime-change-response} illustrates the symmetric case
$t=\Psi=1/2$ and $\kappa=0.01$, for which the consistency conditions give
$r\approx4.4$ and $c\approx1.98$. The solid curve is the
investment probability $s(x)$, the dashed line is the critical investment share
$1-x$, the dotted line is the payoff cutoff, and the intersection is the equilibrium condition $    s(\Psi)=1-\Psi$ in \eqref{eq:regime-change-fixed-point}. 
{The response has a sigmoid form: agents react
most strongly to changes in fundamentals near
the state at which the regime changes, while
their behavior becomes progressively less
sensitive farther away from that state.}

\paragraph{Equilibrium selection.} We now study how information determines the cutoff. To adapt the limit-dominance
condition in \citet[][Assumption A3]{MorrisYang2022}
to our bounded state space, fix
$0<\underline{\Psi}<t<\overline{\Psi}<1$
as a ``dominance region'' and suppose that regime change never occurs when
$x<\underline{\Psi}$ and always occurs when
$x\geq\overline{\Psi}$. For intermediate fundamentals,
regime change occurs when $l(x)\geq1-x$, as before.
Every symmetric monotone equilibrium therefore has
a cutoff $\Psi\in[\underline{\Psi},\overline{\Psi}]$,
and the individual's problem remains
\eqref{eq:regime-change-problem}. Following \citet{MorrisYang2022}, a uniform belief over the fraction of other agents investing is called a \textit{Laplacian belief}.\footnote{This is referring to Laplace's
principle of insufficient reason and is unrelated to
graph Laplacian.} Under this belief, the expected
net payoff from investing at intermediate
fundamentals is $x-t$, so the Laplacian cutoff is $t$.

\begin{proposition}
\label{prop:regime-finite-selection}
For sufficiently small $\kappa>0$, there exists a unique symmetric monotone
equilibrium, with cutoff $\Psi^*=t$.
The set of fundamentals for which investment probabilities
are strictly between zero and one is an interval containing
$t$. Its length, the ex ante probability of an investment
mistake, and information expenditure are each proportional
to $\kappa^{1/3}$, with strictly positive proportionality
constants depending only on $t$.
\end{proposition}

As in \citet[][Proposition 16]{MorrisYang2022},
Laplacian selection can occur at strictly positive
information costs. While their max-slope cost
generates a piecewise linear investment rule, our
cost determines the shape of the transition through
local perceptual difficulty and aggregate residual
uncertainty. Once information is sufficiently
inexpensive, further reductions in its cost leave
the aggregate regime-change outcome unchanged but
reduce individual investment mistakes. The cube-root
rate in $\kappa^{1/3}$ describes how the transition
region, decision errors, and information expenditure
contract under our model.

\par The construction also applies to the original game without dominance regions:
for sufficiently small $\kappa$, the equilibrium is unique among
symmetric monotone equilibria whose cutoffs belong to any fixed
compact interval in $(0,1)$ containing $t$ in its interior.
The dominance regions ensure that all candidate cutoffs belong
to such an interval.

\section{Discussion}\label{sec:disc}
\subsection{Related literature}\label{sec:review}
\par \citet{BloedelDentiPomatto2026} provide another way to make the structure of the state space matter for information acquisition: similar states are placed into groups, and learning can occur both across and within those groups. Our cost and theirs differ in both the informational object being priced and the structure of state dependence; see Appendix \ref{sec:nested-shannon} for details.
\par Beyond the papers discussed
in the introduction, \citet{FosgerauMeloDePalmaShum2020}
use Bregman-information costs to connect rational
inattention to random-utility models.
\citet{Denti2022} considers convex transformations
of posterior-separable costs, and \citet{ups25}
study optimal information acquisition under
uniform posterior separability.
\citet{BordoliIijima2026} axiomatize convex costs
based on statistical divergences. From an
experiment-based perspective,
\citet{DentiMarinacciRustichini2022} study when
costs on posterior distributions can be derived
from primitive costs of experimentation and show
why this distinction matters when prior beliefs
are endogenous.
\par Our framework also relates to experimental work
that identifies information costs from decision
performance. \citet{DewanNeligh2020} exploit 
variation in rewards to distinguish alternative cost
specifications. \citet{DeanNeligh2023}
find that allowing for both greater curvature of
information costs and perceptual neighborhoods improves
the joint fit to their Experiments 1.2 and 1.4.
Our model axiomatizes a new information
cost that incorporates both margins.
Beyond perceptual tasks, \citet{GotfredsenNielsenSebaldWebb2021}
vary the visual similarity of goods while holding their
 values fixed and find that greater difficulty
in distinguishing goods compresses differences in
valuations. 

\par A bit further afield, \citet{mandler2024increasing} takes a different
approach to costly information acquisition by studying
how to organize questions whose answers partition
the state space. The cost of each question depends
on the number of possible answers, and combining
coarse partitions exploits increasing returns in
the number of events that can be distinguished. A separate  literature allows information costs to be heterogeneous across attributes or alternatives, but does not allow a topology among states. \citet{HuettnerBoyaciAkcay2019} study limited attention when alternatives have different costs and distinguish between direct and implied information. \citet{WalkerJones2023} allows different attributes of a choice environment to carry different learning costs while retaining much of the tractability of Shannon costs, and \citet{WalkerJones2025} provides an axiomatic foundation. 
\subsection{Conclusion}
Economic networks typically describe how agents
interact, how goods are related, or how disturbances
propagate through an economy. This paper develops
another role for networks: they can describe how
economic agents perceive and learn about their
environment. This perspective makes the effectiveness
of economic incentives depend on the structure of
the underlying information problem. It also helps
explain why agents may make systematically different
decisions in circumstances that appear economically
equivalent. More broadly, studying the organization
of information can help us understand how economic
behavior responds to changes in markets, institutions,
and incentives.

\appendix

\section{Appendix: Proofs of Main Results}\label{app:proof}
This appendix contains the proofs of all the main theorems. The proofs of all propositions, lemmas, corollaries, and observations from the main text are in  Appendix \ref{app:moproof}. The proofs of technical lemmas, Lemmas \ref{prop:lapid}--\ref{lem:Qmono}, are located in Appendix \ref{ass:tproof}.

\begin{proof}[Proof of Theorem \ref{prop:effective-resistance}]
Fix $i\neq j$ and write $b=b_{ij}$. Since $W$ is connected, the restriction of
$L_W$ to $\cH$ is positive definite. On $\cH$, write $L_W^{-1}$ for this inverse;
as an operator on $\R^n$ it is $L_W^\dagger$. Let
$\zeta:=b^\top L_W^\dagger b>0$. Take any symmetric $Q\succeq0$ satisfying $Q\one=0$. On $\cH$, define
$A:=L_W^{1/2}QL_W^{1/2}\succeq0$ and $y:=L_W^{-1/2}b$. Then,
$\|y\|_2^2=\zeta$, $\delta_{ij}(Q)=y^\top Ay$, and
$\Tr(A)=\Tr(L_WQ)$. If $A=\sum_r a_ru_ru_r^\top$ is an orthonormal spectral
decomposition, then $y^\top Ay=\sum_r a_r(u_r^\top y)^2\leq
\zeta\sum_r a_r=\zeta\Tr(A)$. Therefore, every feasible $Q$ satisfies
$\kappa\Tr(L_WQ)\geq\kappa\iota/\zeta$. Now, define
$Q^*:=\frac{\iota}{\zeta^2}L_W^\dagger bb^\top L_W^\dagger$. This matrix is symmetric,
positive semidefinite, and annihilates $\one$, so it is feasible for the stated optimization
problem. Moreover,
$b^\top Q^*b=\frac{\iota}{\zeta^2}(b^\top L_W^\dagger b)^2=\iota$, while
$\Tr(L_WQ^*)=\frac{\iota}{\zeta^2}b^\top L_W^\dagger b=\iota/\zeta$, where
$L_WL_W^\dagger b=b$ because $b\in\cH$. Thus, $Q^*$ attains the lower bound.

It remains to establish uniqueness. If $\iota=0$, zero objective implies
$L_W^{1/2}QL_W^{1/2}=0$. Since $L_W$ is invertible on $\cH$ and $Q\one=0$, this
implies $Q=0=Q^*$. Suppose $\iota>0$. Any minimizer must satisfy
$\delta_{ij}(Q)=\iota$, since otherwise scaling $Q$ down by
$\iota/\delta_{ij}(Q)<1$ would preserve feasibility and strictly lower the objective.
It must also attain equality in $y^\top Ay\leq \zeta\Tr(A)$. Equality in the spectral
argument requires every eigenvector of $A$ associated with a positive eigenvalue to
be parallel to $y$. Thus, $A$ has rank one with range $\operatorname{span}\{y\}$.
The conditions $y^\top Ay=\iota$ and $\|y\|_2^2=\zeta$ then imply
$A=(\iota/\zeta^2)yy^\top$. Conjugating by $L_W^{-1/2}$ gives $Q=Q^*$.

Notice that every imperfect experiment $\mu$'s matrix $Q_\mu$ satisfying
$\delta_{ij}(Q_\mu)\geq\iota$ is feasible for the relaxed problem and satisfies
$C_W(\mu)=\kappa\Tr(L_WQ_\mu)$, so $C_W(\mu)\geq\kappa\iota/\zeta^W_{ij}$. Finally, the local attainability argument in the proof
of Theorem \ref{thm:representation} implies that every
sufficiently small positive multiple of
$L_W^\dagger b_{ij}b_{ij}^\top L_W^\dagger$ belongs
to $\cQ$. Since $Q^*_{ij}(\iota)$ is proportional
to $\iota$, the relaxed minimizer is attainable for
all sufficiently small $\iota>0$. For $\iota=0$,
an uninformative experiment attains the bound.
\end{proof}

\begin{proof}[Proof of Theorem \ref{prop:decision-value}]
For every experiment $\mu$, the decision maker can ignore its signal and choose an
action that maximizes prior expected utility, so $\mathcal{I}_q(\mu;u)\geq0$. An
uninformative experiment has both gross instrumental value and cost equal to zero,
so $\mathcal V_W(v;q,u)\geq0$ for every $v\geq0$. Fix $v\leq v^*(W,q,u)$. If $\mathcal{I}_q(\mu;u)=0$, then
$v\mathcal{I}_q(\mu;u)-C_W(\mu)\leq0$. If $\mathcal{I}_q(\mu;u)>0$, the definition of
$v^*$ gives $C_W(\mu)/\mathcal{I}_q(\mu;u)\geq v^*(W,q,u)\geq v$, so again
$v\mathcal{I}_q(\mu;u)-C_W(\mu)\leq0$. The uninformative experiment attains zero, hence
$\mathcal V_W(v;q,u)=0$. Conversely, if $v>v^*(W,q,u)$, the definition of
the infimum implies that some experiment with $\mathcal{I}_q(\mu;u)>0$ satisfies
$C_W(\mu)/\mathcal{I}_q(\mu;u)<v$. That experiment has strictly positive net value. This
proves part (i). For every fixed $\mu$, $v\mathcal{I}_q(\mu;u)-C_W(\mu)$ is affine and nondecreasing in
$v$. A supremum of affine functions is convex, and a supremum of nondecreasing
functions is nondecreasing, which proves part (ii).

For part (iii), suppose $w'_{ij}\geq w_{ij}$ for every $i<j$. By Theorem \ref{thm:representation},
$C_{W'}(\mu)-C_W(\mu)=\kappa\sum_{i<j}(w'_{ij}-w_{ij})
\delta_{ij}(Q_\mu)\geq0$ for every $\mu$. Thus, the net payoff from every
experiment is weakly lower under $W'$, which gives
$\mathcal V_{W'}(v;q,u)\leq\mathcal V_W(v;q,u)$. The same inequality implies
$C_{W'}(\mu)/\mathcal{I}_q(\mu;u)\geq C_W(\mu)/\mathcal{I}_q(\mu;u)$ whenever
$\mathcal{I}_q(\mu;u)>0$; taking infima gives
$v^*(W',q,u)\geq v^*(W,q,u)$. If $a>0$, then
$L_{aW}=aL_W$, so $C_{aW}(\mu)=aC_W(\mu)$ for every $\mu$ and therefore
$v^*(aW,q,u)=a v^*(W,q,u)$. The identical argument applies when
$\kappa$ is multiplied by $a$.

Finally, let $\mu_k$ be optimal at $v_k$, where $0\leq v_1<v_2$, and write
$B_k:=\mathcal{I}_q(\mu_k;u)$ and $C_k:=C_W(\mu_k)$. Optimality gives
$v_1B_1-C_1\geq v_1B_2-C_2$ and
$v_2B_2-C_2\geq v_2B_1-C_1$. Hence,
$v_1(B_2-B_1)\leq C_2-C_1\leq v_2(B_2-B_1)$. If $B_2<B_1$, the left
endpoint of this interval is strictly larger than the right endpoint because
$v_2>v_1$, a contradiction. Thus, $B_2\geq B_1$, and the first inequality then
implies $C_2\geq C_1$.
\end{proof}

\begin{lemma}\label{prop:lapid}
For every $f\in\R^n$,
$f^\top L_Wf
=
\sum_{i<j}w_{ij}(f_i-f_j)^2,$ so $L_W\succeq0$ and $L_W\one=0$.
\end{lemma}

\begin{lemma}\label{prop:tracepair}
Let $\{v_r\}_{r=1}^{n-1}$ be an orthonormal eigenbasis of $Q\in\cQ$ on
$\cH$, with $Qv_r=\tau_rv_r$ and $\tau_r\geq0$. Then, $Q=\sum_{r}\tau_r v_rv_r^\top$ and
$\Tr(L_WQ)
=\sum_{i<j}w_{ij}\delta_{ij}(Q)=\sum_{r}\tau_rD_W(v_r).$
\end{lemma}

\begin{lemma}\label{lem:pred-equivalence}
For every imperfect experiment $\mu$ and every $f\in\cH$,
$\mathcal R_\mu(f)=n^{-1}f^\top(I+Q_\mu)^{-1}f$.
Consequently, two imperfect experiments $\mu$ and $\nu$
are predictively equivalent if and only if $Q_\mu=Q_\nu$.
\end{lemma}

\begin{lemma}\label{lem:add-equivalence}
For every three imperfect experiments $\mu$, $\nu$,
and $\xi$, experiment $\xi$ is additively equivalent
to $(\mu,\nu)$ if and only if $Q_\xi=Q_\mu+Q_\nu$.
\end{lemma}

\begin{proof}[Proof of Theorem \ref{thm:representation}]
 The proof has three steps. First, we establish
two properties of attainable precision profiles
that allow us to use Axioms \ref{ax:pred} and
\ref{ax:qadd} to show that costs are linear in
predictive precision. Second,
Axiom \ref{ax:edge} restricts the cost
in single-link environments to the precision supplied
to the associated distinction. Finally, Axioms
\ref{ax:wadd} and \ref{ax:anon} determine how these
local costs aggregate across perceptual environments,
which yields the graph-Laplacian form.
We then verify that the representation satisfies
all five axioms.
\paragraph{Necessity.}
 Assume Axioms \ref{ax:pred}--\ref{ax:anon}.
By Axiom \ref{ax:pred} and Lemma
\ref{lem:pred-equivalence}, for each $W\in\cW$
and $Q\in\cQ$, we can define
$c_W(Q):=C_W(\mu)$ for any imperfect experiment
satisfying $Q_\mu=Q$. 
Write $P_0:=\one\one^\top/n$ and let
$\mathcal P_+$ denote the cone of symmetric
positive-semidefinite matrices $A$ satisfying
$A\one=0$.

\emph{Local attainability.}
We first show that every sufficiently small positive
multiple of any $A\in\mathcal P_+$ belongs to $\cQ$.
Fix such an $A$ and choose $\varepsilon>0$
sufficiently small that every eigenvalue of
$K:=\varepsilon A(I+\varepsilon A)^{-1}$ on
$\cH$ is at most $1/[n(n-1)]$. Let
$v_1,\ldots,v_{n-1}$ be an orthonormal eigenbasis
of $K$ on $\cH$, with corresponding eigenvalues
$\lambda_1,\ldots,\lambda_{n-1}$. Construct
$2(n-1)$ signals $(r,k)$, where $r=1,\ldots,n-1$
and $k\in\{1,2\}$, each with unconditional probability
$m(r,k):=1/[2(n-1)]$. For each $r$, let
$a_r:=\sqrt{(n-1)\lambda_r/n}$ and assign posteriors
$p_{r,1}:=\pi+a_rv_r$ and $p_{r,2}:=\pi-a_rv_r$.
These are probability vectors: their coordinates
sum to one because $\one^\top v_r=0$, and
they are nonnegative because
$\|v_r\|_\infty\leq1$ and $a_r\leq1/n$.
Since $p_{r,1}+p_{r,2}=2\pi$ for every $r$,
their weighted average satisfies
$\sum_{r,k}m(r,k)p_{r,k}=\pi$.
Define $\mu_i(r,k):=n m(r,k)p_{r,k}(i)$.
These conditional probabilities are nonnegative and satisfy
$\sum_{r,k}\mu_i(r,k)=n\pi_i=1$ for every $i$.
Thus, $\mu$ is a Blackwell experiment with unconditional
signal probabilities $m(r,k)$ and corresponding posteriors
$p_{r,k}$. Substitution into \eqref{eq:K} gives
$K_\mu=\sum_r\frac{na_r^2}{n-1}v_rv_r^\top
=\sum_r\lambda_rv_rv_r^\top=K$,
and hence $Q_\mu=\varepsilon A$.
Since the eigenvalues of $K$ are strictly
below one, this experiment is imperfect.
The construction works for every sufficiently
small $\varepsilon>0$, proving the claim.

\emph{Attainability under scaling.}
We next establish that $tQ\in\cQ$ for every
$Q\in\cQ$ and $t\in[0,1]$.
Fix an imperfect experiment $\mu$,
write $K:=K_\mu$, and define
$M:=K+P_0=n\sum_s m_\mu(s)p_sp_s^\top$.
The matrix $M$ is symmetric, entrywise
nonnegative, and satisfies $M\one=\one$;
hence it is doubly stochastic. It acts as
the identity on $\operatorname{span}\{\one\}$
and agrees with $K$ on $\cH$, so all its
eigenvalues lie in $[0,1]$. For $t\in(0,1]$, define
$T_t:=\sqrt t[I-(1-t)M]^{-1/2}$.
The binomial expansion
$[I-(1-t)M]^{-1/2}
=\sum_{r\geq0}\binom{2r}{r}(1-t)^rM^r/4^r$
converges in operator norm because
$(1-t)\|M\|_2<1$. Each coefficient
and each entry of $M^r$ is nonnegative.
Thus, $T_t$ is entrywise nonnegative.
Moreover, $M\one=\one$ implies
$T_t\one=\one$, and symmetry implies
$\one^\top T_t=\one^\top$. Hence, $T_t$
is doubly stochastic.

Define an experiment $\mu^{(t)}$ on the
same signal set by
$\mu_i^{(t)}(s):=\sum_j(T_t)_{ij}\mu_j(s)$.
Row stochasticity guarantees that these
are conditional probability distributions,
while column stochasticity guarantees that
$m_{\mu^{(t)}}(s)=m_\mu(s)$.
For signals of positive unconditional
probability, Bayes rule yields
$p_s^{(t)}=T_tp_s$. Since $T_t\pi=\pi$,
equation \eqref{eq:K} gives
$K_{\mu^{(t)}}=T_tKT_t$.
The matrices $K$, $M$, and $T_t$ commute,
and on $\cH$ we have
$T_t=\sqrt t\,[I-(1-t)K]^{-1/2}$.
Consequently,
$K_{\mu^{(t)}}=tK[I-(1-t)K]^{-1}$.
If $\rho\in[0,1)$ is an eigenvalue of
$K$ on $\cH$, the corresponding
eigenvalue of $K_{\mu^{(t)}}$ is
$t\rho/[1-(1-t)\rho]<1$.
Thus, $\mu^{(t)}$ is imperfect.
Since
$I-K_{\mu^{(t)}}=
(I-K)[I-(1-t)K]^{-1}$,
we obtain
$Q_{\mu^{(t)}}=
K_{\mu^{(t)}}(I-K_{\mu^{(t)}})^{-1}
=tK(I-K)^{-1}=tQ_\mu$.
For $t=0$, an uninformative experiment generates
$Q=0$, so $tQ\in\cQ$ whenever $Q\in\cQ$
and $t\in[0,1]$.

\emph{Linearity in predictive precision.}
By Lemma \ref{lem:add-equivalence}, Axiom \ref{ax:qadd}
is equivalent to $c_W(Q+Q')=c_W(Q)+c_W(Q')$
when $Q,Q',Q+Q'\in\cQ$. Applying Axiom \ref{ax:qadd} to three
uninformative experiments gives $c_W(0)=0$.
Fix $Q\in\cQ$. Since $tQ\in\cQ$ for every
$t\in[0,1]$, Axiom \ref{ax:qadd} implies that
$a(t):=c_W(tQ)$ satisfies $a(t+u)=a(t)+a(u)$
when $t,u,t+u\in[0,1]$. Since $a\geq0$,
$a(v)=a(u)+a(v-u)\geq a(u)$ when
$0\leq u\leq v\leq1$.
For integers $0\leq k\leq m$ with $m\geq1$,
additivity gives $a(1)=ma(1/m)$, so
$a(k/m)=(k/m)a(1)$. For every $t\in[0,1]$,
monotonicity gives
$\frac{\lfloor mt\rfloor}{m}a(1)
\leq a(t)\leq
\frac{\lceil mt\rceil}{m}a(1)$.
Letting $m\to\infty$ yields
$c_W(tQ)=tc_W(Q)$.

For $A\in\mathcal P_+$, choose
$\varepsilon>0$ sufficiently small
that $\varepsilon A\in\cQ$ and define
$F_W(A):=\varepsilon^{-1}c_W(\varepsilon A)$.
This definition is independent of $\varepsilon$:
if $0<\varepsilon'\leq\varepsilon$ are admissible,
applying the preceding identity with
$Q=\varepsilon A$ and
$t=\varepsilon'/\varepsilon$ gives
$c_W(\varepsilon'A)
=(\varepsilon'/\varepsilon)c_W(\varepsilon A)$, so
$c_W(\varepsilon'A)/\varepsilon'
=c_W(\varepsilon A)/\varepsilon$.
Given $A,B\in\mathcal P_+$, choose
a common $\varepsilon>0$ sufficiently
small that $\varepsilon A$,
$\varepsilon B$, and
$\varepsilon(A+B)$ are attainable.
Axiom \ref{ax:qadd} then yields
$F_W(A+B)=F_W(A)+F_W(B)$.
For $t>0$, choose $\varepsilon>0$ sufficiently
small that $\varepsilon tA\in\cQ$. By the
independence of the scaling factor in the
definition of $F_W$,
$F_W(tA)=\varepsilon^{-1}c_W(\varepsilon tA)
=t(\varepsilon t)^{-1}c_W(\varepsilon tA)
=tF_W(A)$.
The same identity holds for $t=0$ because
$c_W(0)=0$.

Every symmetric matrix annihilating
$\one$ can be expressed as $A-B$
for some $A,B\in\mathcal P_+$,
by its spectral decomposition.
The rule
$F_W(A-B):=F_W(A)-F_W(B)$
is well defined: if $A-B=A'-B'$,
then $A+B'=A'+B$, and additivity
gives $F_W(A)+F_W(B')
=F_W(A')+F_W(B)$.
For $X=A-B$ and $Y=A'-B'$ with
$A,B,A',B'\in\mathcal P_+$, additivity on
$\mathcal P_+$ gives
$F_W(X+Y)=F_W(A+A')-F_W(B+B')
=F_W(X)+F_W(Y)$.
For $t\geq0$, the preceding scaling identity gives
$F_W(tX)=F_W(tA)-F_W(tB)=tF_W(X)$.
Since $F_W(-X)=F_W(B)-F_W(A)=-F_W(X)$,
the same identity holds for $t<0$, so $F_W$ is a real-linear functional on the
space of symmetric matrices annihilating $\one$. Equipping this space with the Frobenius inner product $\langle X,Y\rangle:=\Tr(XY)$, there exists a unique symmetric matrix $B_W$ satisfying $B_W\one=0$ and $F_W(X)=\Tr(B_WX)$ for every symmetric matrix $X$ with $X\one=0$. For every $v\in\cH$,
$v^\top B_Wv=F_W(vv^\top)\geq0$.
Since $B_W\one=0$, the same inequality holds for every
$v\in\R^n$ by decomposing $v$ into its components in
$\cH$ and $\operatorname{span}\{\one\}$, so $B_W\succeq0$.
For any $Q\in\cQ$, choose a sufficiently
small $\varepsilon\in(0,1]$. Since
$c_W(\varepsilon Q)=\varepsilon c_W(Q)$,
the definition of $F_W$ gives
$F_W(Q)=\varepsilon^{-1}c_W(\varepsilon Q)
=c_W(Q)$, so
$C_W(\mu)=\Tr(B_WQ_\mu)$ for every
imperfect $\mu$.

\emph{Locality.}
Fix $i<j$, put $b:=e_i-e_j$, and
write $B:=B_{E^{ij}}$. Let
$v\in\cH$ satisfy $v^\top b=0$.
By local attainability, there exist
$\varepsilon>0$ and an imperfect
experiment $\mu$ satisfying
$Q_\mu=\varepsilon vv^\top$.
Since $Q_\mu b=0$ and
$K_\mu=Q_\mu(I+Q_\mu)^{-1}$,
we have $K_\mu b=0$. \eqref{eq:K} then gives
$0=b^\top K_\mu b
=n\sum_s m_\mu(s)(p_s(i)-p_s(j))^2$.
Thus, $p_s(i)=p_s(j)$ whenever
$m_\mu(s)>0$, which by Bayes rule
implies $\mu_i(s)=\mu_j(s)$.
For signals with $m_\mu(s)=0$,
all conditional probabilities vanish,
so this equality holds there as well.
 Axiom \ref{ax:edge}
therefore gives
$0=C_{E^{ij}}(\mu)
=\Tr(BQ_\mu)=\varepsilon v^\top Bv$.

Because $B\succeq0$, we have
$v^\top Bv=\|B^{1/2}v\|_2^2$, so $v^\top Bv=0$
implies $B^{1/2}v=0$ and hence $Bv=0$.
Thus, $B$ annihilates $\cH\cap b^\perp$,
as well as $\one$. Since
$b^\perp=\operatorname{span}\{\one\}
\oplus(\cH\cap b^\perp)$,
$B$ annihilates every vector orthogonal to $b$.
By symmetry, its range is therefore contained in
$\operatorname{span}\{b\}$. It follows that
$B=\kappa_{ij}bb^\top$ for some $\kappa_{ij}\geq0$,
where nonnegativity follows from $B\succeq0$.
Therefore,
$C_{E^{ij}}(\mu)
=\kappa_{ij}(e_i-e_j)^\top
Q_\mu(e_i-e_j)$
for every imperfect experiment $\mu$.

\emph{Label neutrality and aggregation.}
Consider $\mu_*$ that
reveals the state with probability
$1/3$ and otherwise produces an
uninformative signal. Its predictive-content
matrix is $K_{\mu_*}=I_0/3$,
so $Q_{\mu_*}=I_0/2$ and $\mu_*$
is imperfect. For every $i<j$,
$(e_i-e_j)^\top Q_{\mu_*}(e_i-e_j)=1$.
Thus
$C_{E^{ij}}(\mu_*)=\kappa_{ij}$.
Given any pairs $i<j$ and $k<\ell$,
choose a permutation matrix $P$
with $Pe_i=e_k$ and $Pe_j=e_\ell$.
Then $PE^{ij}P^\top=E^{k\ell}$,
while $Q_{(\mu_*)_P}
=PQ_{\mu_*}P^\top=Q_{\mu_*}$.
Axiom \ref{ax:anon} therefore implies
$\kappa_{ij}=\kappa_{k\ell}$.
Denote their common value by
$\kappa\geq0$.

Fix an imperfect experiment $\mu$
and a pair $i<j$. The function
$h(t):=C_{tE^{ij}}(\mu)$ on $\R_+$
is nonnegative and satisfies
$h(t+u)=h(t)+h(u)$ by
Axiom \ref{ax:wadd}, so $h$ is nondecreasing. Additivity gives
$h(k/m)=(k/m)h(1)$ for integers $k\geq0$ and
$m\geq1$. Bounding $h(t)$ between
$h(\lfloor mt\rfloor/m)$ and
$h(\lceil mt\rceil/m)$ and letting $m\to\infty$
gives $h(t)=th(1)$ for every $t\geq0$.
Since every $W\in\cW$ has the
decomposition
$W=\sum_{i<j}w_{ij}E^{ij}$,
repeated application of Axiom
\ref{ax:wadd} yields
$C_W(\mu)
=\kappa\sum_{i<j}w_{ij}
(e_i-e_j)^\top Q_\mu(e_i-e_j)$.
By Lemma \ref{prop:tracepair},
this equals $\kappa\Tr(L_WQ_\mu)$.
Substituting
$Q_\mu=K_\mu(I-K_\mu)^{-1}$
establishes \eqref{eq:maincost}.
Moreover,
$C_{E^{ij}}(\mu_*)=\kappa$
shows that the cost family
uniquely determines $\kappa$.

\paragraph{Sufficiency.} Conversely, suppose there exists
$\kappa\geq0$ such that
$C_W(\mu)=\kappa\Tr(L_WQ_\mu)$
for every $W\in\cW$ and every
imperfect experiment $\mu$.
These costs are nonnegative because
$L_W$ and $Q_\mu$ are positive
semidefinite. If $\mu$ and $\nu$ are predictively equivalent,
Lemma \ref{lem:pred-equivalence} implies $Q_\mu=Q_\nu$.
Hence, $C_W(\mu)=C_W(\nu)$, verifying Axiom
\ref{ax:pred}. If $\xi$ is additively equivalent to $(\mu,\nu)$,
Lemma \ref{lem:add-equivalence} implies
$Q_\xi=Q_\mu+Q_\nu$. Hence, linearity of the trace gives
$C_W(\xi)=C_W(\mu)+C_W(\nu)$, verifying Axiom
\ref{ax:qadd}.
Similarly,
$L_{W+W'}=L_W+L_{W'}$
gives
$C_{W+W'}(\mu)=C_W(\mu)+C_{W'}(\mu)$,
verifying Axiom \ref{ax:wadd}.

For Axiom \ref{ax:edge},
fix $i<j$ and suppose
$\mu_i(s)=\mu_j(s)$ for every $s$.
Put $b=e_i-e_j$.
Bayes rule implies
$p_s(i)=p_s(j)$ whenever
$m_\mu(s)>0$, so \eqref{eq:K}
gives $b^\top K_\mu b=0$.
Since $K_\mu\succeq0$, we have
$K_\mu b=0$, and consequently
$Q_\mu b=0$. As
$L_{E^{ij}}=bb^\top$, it follows that
$C_{E^{ij}}(\mu)
=\kappa b^\top Q_\mu b=0$,
as required.

Finally, for every permutation
matrix $P$,
$L_{PWP^\top}=PL_WP^\top$
and $Q_{\mu_P}=PQ_\mu P^\top$.
By cyclicity of the trace,
$C_{PWP^\top}(\mu_P)
=\kappa\Tr(PL_WQ_\mu P^\top)
=\kappa\Tr(L_WQ_\mu)
=C_W(\mu)$,
establishing Axiom \ref{ax:anon}.
This proves sufficiency and
completes the proof.
\end{proof}

\begin{lemma}\label{lem:traffic-convexity}

$s\mapsto
\frac{s^\top L_Ws}{\sum_i s_i(1-s_i)}$
is convex on
$\big\{s\in\R^M:\|s-\frac12\one\|^2<\frac{M}{4}\big\}$ for all $W$.
If $W$ is connected, its Hessian is positive definite at all nonconstant
$s$ in this set, so its restriction to every nontrivial line
segment containing a nonconstant point is strictly convex.
\end{lemma}

\begin{proof}[Proof of Theorem \ref{thm:traffic-gap}]
Let $M:=2^L$, $N(s):=s^\top L_Ws$, $D(s):=\sum_\theta s_\theta(1-s_\theta)$, and $y:=s-\frac12\one$. At an interior nonconstant optimum, $N(s)>0$ because the hypercube is connected. Put $r=N(s)/D(s)>0$. Since $L_W\one=0$, differentiation gives
$\nabla[N(s)/D(s)]=2(L_W+rI)y/D(s)$. The first-order condition for \eqref{eq:traffic-choice} becomes
$M^{-1}\varDelta=(2\kappa/D(s))(L_W+rI)y$. Since $\bar\varDelta=0$,  $\one^\top\varDelta=0$. Premultiplying the first-order condition by $\one^\top$ and using $\one^\top L_W=0$ gives $\one^\top y=0$. Moreover, for every $\theta$,
$(L_W\varDelta)_\theta=\sum_{\ell=1}^L(\varDelta_\theta-\varDelta_{\theta^{(\ell)}})=2\sum_\ell\beta_\ell\theta_\ell=2\varDelta_\theta$. Hence, the first-order condition implies $y=\alpha\varDelta$ for some $\alpha>0$. Now $\|\varDelta\|^2=M\tau$, so $N(s)=2\alpha^2M\tau$ and $D(s)=M(1/4-\alpha^2\tau)$. Let $d=1/4-\alpha^2\tau>0$. Then, $r=2\alpha^2\tau/d$, and the first-order condition along $\varDelta$ reduces to $\kappa\alpha=d^2$, which is \eqref{eq:traffic-alpha}.

Define $F(\alpha)=\kappa\alpha-(1/4-\tau\alpha^2)^2$ on $[0,1/(2\sqrt \tau)]$, so $F(0)=-1/16$, $F(1/(2\sqrt \tau))=\kappa/(2\sqrt \tau)>0$, and
$F'(\alpha)=\kappa+4\tau\alpha(1/4-\tau\alpha^2)>0$ on this interval. Thus, \eqref{eq:traffic-alpha} has a unique positive solution $\alpha^*\in(0,1/(2\sqrt \tau))$. If $\alpha^*\max_\theta|\varDelta_\theta|<1/2$, the candidate $s^*=\frac12\one+\alpha^*\varDelta$ is interior and satisfies the first-order condition. By Lemma \ref{lem:traffic-convexity}, the information-cost term is convex
on the positive-residual-randomness domain. Since $s^*$ is nonconstant, it is strictly convex along every nontrivial line segment joining $s^*$ to another rule in that domain. The objective is therefore concave and is strictly concave along every such segment. Because $s^*$ satisfies its first-order condition, it uniquely dominates every other feasible rule with positive residual randomness. The two constant deterministic rules have zero information cost and, because $\bar\varDelta=0$, zero incremental travel payoff. At $s^*$, writing $d=1/4-(\alpha^*)^2\tau$ and using $\kappa\alpha^*=d^2$, the objective equals $\alpha^*\tau-2\kappa(\alpha^*)^2\tau/d=\alpha^*\tau(1-2d)>0$. Nonconstant deterministic rules have infinite cost. Thus, $s^*$ is the unique optimum over the full feasible set.

For comparative statics, implicit differentiation of $F(\alpha^*,\tau,\kappa)=0$ gives
$F_\alpha=\kappa+4\tau\alpha^*(1/4-\tau(\alpha^*)^2)>0$, $F_\kappa=\alpha^*>0$, and $F_\tau=2(\alpha^*)^2(1/4-\tau(\alpha^*)^2)>0$. Thus, $\partial\alpha^*/\partial\kappa<0$ and $\partial\alpha^*/\partial \tau<0$. Now, set $z=\alpha^*\sqrt \tau$.  \eqref{eq:traffic-alpha} becomes $\kappa z=\sqrt \tau(1/4-z^2)^2$. On $z\in(0,1/2)$, the left side minus the right side has $z$-derivative equal to $\kappa+4\sqrt \tau z(1/4-z^2)>0$, $\kappa$-derivative equal to $z>0$, and $\tau$-derivative equal to $-(1/2\sqrt \tau)(1/4-z^2)^2<0$. The implicit-function theorem gives $\partial z/\partial\kappa<0$ and $\partial z/\partial \tau>0$.
\end{proof}

\begin{proof}[Proof of Theorem \ref{prop:regime-change-response}]
We first establish uniqueness within the interior nonconstant class. Write
$y:=s-\frac12$, $N(y):=\|y'\|_2^2$, and
$D(y):=\frac14-\|y\|_2^2$, and let $F(y):=N(y)/D(y)$ whenever
$D(y)>0$. Fix a nonzero direction $h\in H^1([0,1])$, and write
$a:=\langle y',h'\rangle$, $b:=\langle y,h\rangle$,
$J:=\|h'\|_2^2$, and $M:=\|h\|_2^2$. Direct differentiation along the
line $y+\varepsilon h$ gives
$\frac{d^2}{d\varepsilon^2}F(y+\varepsilon h)|_{\varepsilon=0}
=2J/D+8ab/D^2+2NM/D^2+8Nb^2/D^3$, where $N=N(y)$ and
$D=D(y)$. By Cauchy--Schwarz, $|a|\leq\sqrt{NJ}$, so the preceding
expression is bounded below by
$\frac{2}{D}(\sqrt J-2\sqrt N|b|/D)^2+2NM/D^2$. It is therefore
nonnegative for every $y$ and $h$, and it is strictly positive whenever
$y$ is nonconstant and $h\neq0$. Hence, $F$ is convex on the interior
feasible set and strictly convex along every nontrivial line segment containing
a nonconstant rule. The payoff term in \eqref{eq:regime-change-problem}
is linear, so the objective is concave and is strictly concave along every such
segment. Therefore, there can be at most one interior nonconstant optimum.
Moreover, any interior nonconstant local maximizer is a global maximizer within
the interior class.

Let $s$ now denote such an optimum. Since its continuous representative is
strictly between zero and one on the compact interval $[0,1]$, it is uniformly
bounded away from both endpoints. Hence, every fixed $h\in H^1([0,1])$ is a
feasible two-sided perturbation for sufficiently small perturbation size. Since
$s$ is nonconstant, $N>0$, while interiority gives $D>0$. Thus
$r:=N/D>0$, $\eta:=D/(2\kappa)>0$, $c:=\eta/r>0$, and
$\omega:=\sqrt r$. The directional derivatives satisfy
$dN(s;h)=2\int_0^1s'(x)h'(x)\,dx$ and
$dD(s;h)=\int_0^1(1-2s(x))h(x)\,dx$. The quotient rule therefore gives
$d(N/D)(s;h)=(2/D)\int_0^1[s'(x)h'(x)+r(s(x)-1/2)h(x)]\,dx$.
The first-order condition is consequently
$\int_0^1[s'h'+r(s-1/2)h]\,dx
=\eta\int_0^1\varDelta_\Psi h\,dx$ for every $h\in H^1([0,1])$. Taking compactly supported test functions shows in the distributional sense that
$-s''+r(s-1/2)=\eta\varDelta_\Psi$. Since the right-hand side belongs to
$L^2([0,1])$, then $s\in H^2([0,1])$, so $s'$ has a
continuous representative. Integrating the weak equation by parts with arbitrary
endpoint values of $h$ gives the natural boundary conditions $s'(0)=s'(1)=0$.
In particular, both $s$ and $s'$ are continuous at $\Psi$.

On $(0,\Psi)$ the differential equation is
$-s''+r(s-1/2)=-\eta t$. The solution satisfying $s'(0)=0$ is
$s(x)=1/2-ct+A\cosh(\omega x)$ for some constant $A$. On
$(\Psi,1)$ the equation is
$-s''+r(s-1/2)=\eta(1-t)$, and the solution satisfying $s'(1)=0$ is
$s(x)=1/2+c(1-t)+B\cosh(\omega(1-x))$ for some constant $B$.
Continuity of $s'$ at $\Psi$ gives
$B=-A\sinh(\omega\Psi)/\sinh(\omega(1-\Psi))$. Continuity of $s$
then gives $A\sinh(\omega)/\sinh(\omega(1-\Psi))=c$. Hence
$A=c\sinh(\omega(1-\Psi))/\sinh(\omega)$ and
$B=-c\sinh(\omega\Psi)/\sinh(\omega)$, which proves
\eqref{eq:regime-change-response}.

Because $c>0$, $\omega>0$, and $\Psi\in(0,1)$, differentiating the first
branch shows that $s'(x)>0$ for every $x\in(0,\Psi]$, and differentiating
the second branch shows that $s'(x)>0$ for every $x\in[\Psi,1)$. Thus
$s$ is strictly increasing. A second differentiation gives $s''(x)>0$ on
$(0,\Psi)$ and $s''(x)<0$ on $(\Psi,1)$. Since $s'$ is continuous at
$\Psi$, it increases up to $\Psi$ and decreases thereafter, so its unique
maximum occurs at $\Psi$.

Finally, as in \citet{HebertWoodford2021}, assume exact aggregation so that,
conditional on state $x$, the aggregate fraction investing equals $s(x)$. The
regime changes exactly when $s(x)\geq1-x$. Since $s$ is strictly increasing,
$x\mapsto s(x)+x-1$ is strictly increasing. Hence, a monotone equilibrium with
cutoff $\Psi$ must satisfy $s(\Psi)=1-\Psi$. Conversely, if this equality
holds, strict monotonicity gives $s(x)<1-x$ for every $x<\Psi$ and
$s(x)>1-x$ for every $x>\Psi$. Thus, the regime changes if and only if
$x\geq\Psi$.
\end{proof}

\bibliographystyle{apalike}
\bibliography{ref}

\clearpage

\renewcommand{\thepage}{OA-\arabic{page}} \setcounter{page}{1}
{\noindent\LARGE\bf For Online Publication}

\section{Appendix: Foundation and Boundary Cases}
\label{sec:boundary}

\paragraph{Signal-to-noise ratio.} The transformation $\rho\mapsto\frac{\rho}{1-\rho}$ in Section \ref{sec:precision-cost} has an interpretation in regression testing. Fix a nonconstant feature $f$ and experiment $\mu$, and consider a sample of $N$ independent realizations of $(f_\theta,s)$. Regress $f_\theta$ on an intercept and a saturated set of signal indicators, as in the regression \eqref{eq:r2}. After deleting signal realizations that occur with zero probability, the regression contains $|S|-1$ nonconstant signal indicators. Let $\widehat R_N^2(f)$ denote its sample coefficient of determination and let $F_N(f)$ denote the regression $F$-statistic for the restriction that all signal-indicator coefficients are jointly zero. When the regression has full rank,
$|S|\geq2$, $N>|S|$, and the total and residual
sums of squares are strictly positive,
\begin{equation*}
F_N(f)
=
\frac{\widehat R_N^2(f)/(|S|-1)}
{\bigl(1-\widehat R_N^2(f)\bigr)/(N-|S|)},
\end{equation*}
or equivalently
$\frac{\widehat R_N^2(f)}
{1-\widehat R_N^2(f)}
=
\frac{|S|-1}{N-|S|}F_N(f)$, so the sample signal-to-noise ratio coincides with the $F$-statistic normalized by its numerator and denominator degrees of freedom. Since the state and signal spaces are finite, sample second moments converge almost surely to their population counterparts. This implies that  $\widehat R_N^2(f)\rightarrow R_\mu^2(f)$ a.s., 
and for every imperfect $\mu$ with at least
two positive-probability signals,
$\frac{|S|-1}{N-|S|}F_N(f)
\rightarrow
\frac{R_\mu^2(f)}{1-R_\mu^2(f)}$ $\text{a.s.}$
The normalized $F$-statistic therefore converges to
the population signal-to-noise ratio for predicting
$f_\theta$, which equals $f^\top Q_\mu f$ whenever
$f$ is a centered unit predictive eigenvector.

\paragraph{Boundary cases.} The representation of our cost function has two relevant boundary cases. For any matrix $A$, define its kernel as the set
$\ker(A):=\{x:Ax=0\}$, so $\ker(L_W)$ consists of features that are constant on each
connected component of the graph $W$. For any attainable precision profile $Q\in\cQ$, it is convenient to write $c_W(Q):=\kappa\Tr(L_WQ)$. The proofs of all the results from this appendix are in Appendix \ref{app:oappproof}.

\begin{obs}\label{prop:zero}
For every $W$ and every $Q\in\cQ$,
$c_W(Q)=0\Longleftrightarrow
\operatorname{range}(Q)\subseteq\ker(L_W).$
In particular, if $W$ is connected, then $c_W(Q)=0\Longleftrightarrow Q=0$.
\end{obs}

Observation \ref{prop:zero} describes what a disconnected graph makes free. If the graph has several connected components, any finite amount of precision devoted only to distinguishing those components has zero cost, because such information need not resolve any positive-weight link within a component. Precision that varies within a component is costly. Thus, connectedness rules out unintended free information: every nontrivial predictive improvement must cross some positively weighted distinction. At the opposite boundary, our framework restricts perfect prediction.
\par Define
$C_W(\mu)
:=
\sup_{0\leq\beta<1}
\kappa\Tr\big(
L_W
\beta K_\mu
(I-\beta K_\mu)^{-1}\big)$ for an arbitrary experiment $\mu$, possibly perfect. For each $\beta<1$, this expression is continuous in
$K_\mu$, so the supremum defines a lower-semicontinuous extension of the
cost. If $\mu$ is imperfect, monotonicity in $\beta$ implies that the supremum equals the expression in \eqref{eq:framework-cost}. 

\begin{obs}\label{prop:perfect}
Suppose $W$ is connected. If an experiment perfectly reveals any nonconstant feature of the state, then its network-based cost is infinite.
\end{obs}

While connectedness guarantees that every nonconstant feature varies across some costly part of the graph, perfect prediction instead drives residual prediction error to zero and therefore requires unbounded predictive precision. This is related to the ``infeasible perfect discrimination'' force in \citet{MorrisYang2022}: in their continuous-state coordination problem, infinitely costly discontinuous choice rules prevent perfect discrimination between arbitrarily nearby states and generate continuous stochastic choice. Although the formal environments differ, the common mechanism is the scarcity of arbitrarily sharp discrimination. Here, that scarcity is generated by the combination of a connected graph and the predictive-precision technology rather than imposed on stochastic choice. 

\begin{obs}\label{prop:experiment-existence}
For every decision problem $(A,q,u)$, perceptual environment
$W$, and stakes $v\geq0$, the supremum in
\eqref{eq:net-information-value} equals the maximum over
all experiments under the extended cost. If $W$ is
connected, this maximum is attained by an imperfect
experiment.
\end{obs}

\section{Appendix: Relation to Other Costs}
\label{sec:comparisons}
 The comparison with
\citet{PomattoStrackTamuz2023} identifies conditions
under which inverse-square pairwise weights arise
from our perceptual topology. The comparison with
\citet{HebertWoodford2021} examines how local
perceptual difficulty is aggregated and establishes
the corresponding continuous-state and Gaussian
connections. We also compare our perceptual topology with
the nested information structures of
\citet{BloedelDentiPomatto2026}. The proofs of all the results from this appendix are in Appendix \ref{app:oappproof}.

\subsection{LLR costs}
\label{sec:comparison-pst}

\citet{PomattoStrackTamuz2023} characterize LLR costs of the form
$C^{\mathrm{LLR}}(\mu)
:=
\sum_{i\neq j}\beta_{ij}\KL(\mu_i\Vert\mu_j),$
where $\KL$ denotes the relative entropy. Their coefficients $\beta_{ij}$ price ordered-pair log-likelihood-ratio
improvements. Our cost instead prices predictive precision across the links of
$W$:
$C_W(\mu)=\kappa\sum_{i<j}w_{ij}\delta_{ij}(Q_\mu).$
Thus, the two models differ both in the informational object being priced and in the
structure imposed on state dependence. LLR costs allow asymmetric ordered-pair
coefficients; our model imposes symmetric local confusability but retains the way
those local relations are connected.

The inverse-square coefficient in \citet[][Proposition 2]{PomattoStrackTamuz2023} can
also arise directly from the primitives of our model. To see this, suppose $W$ is complete and the states are ordered as $1,\ldots,n$, and let
$x:=(1,\ldots,n)^\top$. Since $x_i=i$, the
contribution of a distinct pair $\{i,j\}$ to the difficulty $D_W(x)$ is
$w_{ij}(i-j)^2$; recall that $w_{ii}=0$. We say that the coordinate has \emph{equal link difficulty}
when this full contribution, rather than the primitive weight $w_{ij}$ itself, is the same
for every distinct pair. Thus, every pair contributes equally to the difficulty of learning
the ordered coordinate even though different pairs span different distances. When
equal link difficulty holds, let $c>0$ denote the common contribution and let
$\bar d>0$ denote a normalization of the total difficulty $D_W(x)$.

\begin{obs}[Inverse-square weights]\label{prop:inverse-square}
Equal link difficulty holds if and only if
\begin{equation}
w_{ij}=\frac{c}{(i-j)^2}
\quad\forall i<j.
\label{eq:inverse-square-weights}
\end{equation}
If $D_W(x)=\bar d$, then $c=\frac{2\bar d}{n(n-1)}.$
\end{obs}

The restriction has a simple economic meaning. The quadratic form mechanically makes
a fixed slope generate a squared difference four times as large when the distance between
two states doubles. Equal link difficulty offsets that increase by dividing
the price of the pair by four. Thus, the price of local precision is homogeneous of
degree $-2$ in distance.  Under \eqref{eq:inverse-square-weights}, $C_W(\mu)
=
\kappa c
\sum_{i<j}
\frac{\delta_{ij}(Q_\mu)}{(i-j)^2}.$ If $D_W(x)=\bar d$, then
the cost becomes $C_W(\mu)
=
\frac{2\kappa\bar d}{n(n-1)}
\sum_{i<j}
\frac{\delta_{ij}(Q_\mu)}{(i-j)^2}.$
The factor $2$ relative to an ordered-pair representation is a convention: the
present model sums each undirected pair once, whereas LLR sums
ordered pairs. Thus, the same $n(n-1)(i-j)^2$ structure emphasized by
\citet{PomattoStrackTamuz2023} emerges when two restrictions are imposed in our framework:
all pairs are perceptually linked, and every pair contributes equally to the difficulty of
learning the ordered coordinate. The binary formula \eqref{eq:binarycost} makes the comparison more transparent:
\begin{equation*}
C_W(\mu)
=
\frac{2\kappa\bar d}{n(n-1)}
\frac{\sum_{i<j}\frac{(\mu_i-\mu_j)^2}{(i-j)^2}}
{\sum_k \mu_k(1-\mu_k)}.
\end{equation*}
Nearby changes in behavior receive a larger price than equally sized changes
between distant states. The distinction from LLR remains in the object being
priced: here the inverse-square factor multiplies squared changes in a binary rule and is
scaled by global residual randomness; in LLR, it multiplies pairwise
log-likelihood-ratio divergence. 

\subsection{Neighborhood-based costs}
\label{sec:comparison-hw}

\citet{HebertWoodford2021} also make similarity among states primitive. Their Proposition 1 derives
a neighborhood decomposition of their cost. Their  compression
assumption identifies Shannon entropy as the local
uncertainty measure, with a coefficient $c_r$
scaling the cost of learning within a neighborhood, denoted
$X_r$ (Proposition 2). This pairwise
topology can be represented by
$w_{ij}=\sum_{r:\,i,j\in X_r}c_r$ for $i\neq j$,
with $w_{ii}=0$. Unlike their model, our network generally  permits
 weights of individual links to vary independently.

\par An important difference concerns overlapping
neighborhoods. Their Assumption 3 permits a state
shared by several neighborhoods to be split into
separate copies without changing the information
cost, preserving its probability mass and conditional
signal distribution within each neighborhood.
Our cost need not satisfy this
invariance. Consider a three-state path with unit
weights and a binary experiment
$\mu=(1/4,1/2,3/4)^\top$. By
\eqref{eq:binarycost}, $C_W(\mu)=\kappa/5$.
Split the middle state into two copies, each
retaining one of its original links, and let
$\mu'=(1/4,1/2,1/2,3/4)^\top$.
Under the uniform reference distribution on the
split space, $C_{W'}(\mu')=\kappa/7$. The split preserves the signal distributions inherited
by the copies and leaves the numerator of
\eqref{eq:binarycost} unchanged. However, it changes
the technological reference distribution and increases
the residual randomness against which local variation
is priced. Thus, unlike neighborhood-based costs,
our pooled precision cost is not invariant to this
change in the representation of perceptual
neighborhoods.

\par The difference between the two models is
more transparent in continuous ordered-state
environments. \citet{HebertWoodford2021} obtain
a local Fisher-information cost, while our model
aggregates predictive precision using the global
perceptual topology. We next derive the continuous
limit of our cost to compare how these two technologies
price local changes in the state-dependent signal.

\subsubsection{Continuous extension: binary signal}
\label{sec:continuum}

Recall the binary-signal environment in Section \ref{sec:binary}; Appendix \ref{sec:finite-signal-continuum} extends this to finite signals. Consider $[0,1]$ with grid points $x_i=ih$, where $h=1/N$ and
$i=0,\ldots,N$. Let $a:[0,1]\to(0,\infty)$ be continuous and assign adjacent
weights
$w_{i,i+1}^{(h)}
=
\frac{a(x_i+h/2)}{h^2}$.\footnote{This continuous extension parallels the approach in \citet[][Section II.C]{HebertWoodford2021}.}
The function $a(x)$ measures local perceptual difficulty: larger $a(x)$ means sharper discrimination around $x$ is more expensive. The
normalization by $h^{-2}$ keeps the cost of a smooth local change nondegenerate as the
 grid is refined.  Now, let $H^1([0,1])$ denote the space of square-integrable
functions whose weak first derivative is also
square-integrable. Every such function has a unique
absolutely continuous representative, which we use
throughout. For $\mu\in H^1([0,1])$ taking values
in $[0,1]$, let $C_h(\mu)$ denote the cost of its
restriction to the grid. Whenever the denominator
below is positive, Observation \ref{prop:binary} gives
$$
C_h(\mu)
=
\kappa
\frac{
\sum_{i=0}^{N-1}
a(x_i+h/2)
\big(
\frac{\mu(x_{i+1})-\mu(x_i)}{h}
\big)^2}
{
\sum_{j=0}^{N}\mu(x_j)(1-\mu(x_j))}.
$$
\begin{obs}
\label{prop:continuum}
If $\mu\in H^1([0,1])$ takes values in $[0,1]$
and $\int_0^1\mu(x)(1-\mu(x))dx>0$, then
\begin{equation}
\lim_{h\downarrow0}C_h(\mu)
=
\kappa
\frac{
\int_0^1a(x)(\mu'(x))^2dx}
{
\int_0^1\mu(x)(1-\mu(x))dx}.
\label{eq:continuouscost}
\end{equation}
\end{obs}
The numerator
adds local squared changes in the binary rule, weighted by the difficulty of making those
changes. The denominator pools residual randomness over the entire state space. In the
homogeneous case $a(x)\equiv1$, \eqref{eq:continuouscost} becomes proportional to
$$\frac{\int_0^1(\mu'(x))^2\,dx}
{\int_0^1\mu(x)(1-\mu(x))\,dx}.$$ This expression sharpens the comparison with neighborhood-based costs.
Under a uniform state density, their Fisher-information cost, written in the equal-perceptual-distance coordinate used in \citet[][Section II.C]{HebertWoodford2021}, is proportional to
$$\int_0^1
\frac{(\mu'(x))^2}
{\mu(x)(1-\mu(x))}
\,dx.$$ 
 Both technologies penalize rapid changes in a binary rule across nearby states, but they
differ in where residual uncertainty enters. Fisher-information cost is an \emph{integral of
local ratios}: the same local slope is more expensive at points where the rule is already
nearly deterministic. The network-based cost is a \emph{ratio of global totals}:
local graph variation is aggregated first, residual randomness is aggregated separately,
and the two totals determine the amount of predictive precision required by the rule.
Thus, residual randomness in one part of the state space can affect the cost of
state sensitivity elsewhere. 

\subsubsection{Continuous extension: finite signals and Gaussian tracking}
\label{sec:finite-signal-continuum}

The continuous extension above is not specific to binary signals. Let
$S=\{1,\ldots,m\}$, $m\geq2$, and let
$\mu:[0,1]\to\operatorname{int}\Delta(S)$ be continuously differentiable, where
$\mu_s(x)$ is the probability of signal $s$ in state $x$. Define the average
residual signal covariance
$$\mathcal R(\mu):=\int_0^1\Big(\operatorname{diag}(\mu(x))-\mu(x)\mu(x)^\top\Big)dx$$
and the weighted local-variation matrix
$\mathcal G_a(\mu):=\int_0^1a(x)\mu'(x)\mu'(x)^\top dx$.

As before, take the grid $x_i=ih$, $h=1/N$, and assign the adjacent edge
$\{i,i+1\}$ weight $a(x_i+h/2)/h^2$. Let the finite experiment at state $x_i$
have signal distribution $\mu(x_i)$, and denote its network-based cost by
$C_h(\mu)$.

\begin{obs}[Finite-signal continuous limit]
\label{prop:finite-signal-continuum}
If $\mu\in C^1\big([0,1];\operatorname{int}\Delta(S)\big)$ and $a$ is continuous and
strictly positive, then
$\lim_{h\downarrow0}C_h(\mu)
=
\kappa\Tr\big(\mathcal R(\mu)^\dagger\mathcal G_a(\mu)\big)$.
When $m=2$ and $\mu(x)=(\mu_1(x),1-\mu_1(x))^\top$, this expression reduces to \eqref{eq:continuouscost}.
\end{obs}

This extension clarifies the comparison with \citet{HebertWoodford2021} for
a finite signal set. Under a uniform state density and their
equal-perceptual-distance coordinate, their Fisher-information cost is
$\frac{\theta}{4}\int_0^1\sum_{s=1}^m(\mu_s'(x))^2/\mu_s(x)\,dx$.
Both costs therefore penalize local changes in the entire signal distribution, but
they aggregate residual uncertainty differently. Their Fisher cost prices each local
change using signal probabilities at the same state. Our cost first pools residual
signal covariance across the whole state space and then uses that common covariance
to price local variation. The distinction between local and global residual
uncertainty therefore survives beyond binary signals.

A useful benchmark arises in the linear-quadratic-Gaussian tracking problem of
\citet[Section III.D]{HebertWoodford2021}. Following their extension from finite
recommendations to continuous Gaussian signals, consider a Gaussian state
$X\sim N(\mu_0,\Sigma_0)$ with $\Sigma_0\succ0$, and use this distribution as
the technological reference distribution. Restrict attention to jointly Gaussian
experiments whose posterior covariance $\Sigma\succ0$ is independent of the
realized signal. The natural Gaussian predictive-content matrix is
$K_\mu^G:=\Sigma_0^{-1/2}\Var(\E[X|S])\Sigma_0^{-1/2}$, with predictive
precision $Q_\mu^G:=K_\mu^G(I-K_\mu^G)^{-1}$. Let $\Gamma\succeq0$ be a
perceptual price matrix over linear state directions and define the Gaussian analogue of our cost by
$C_\Gamma^G(\mu):=\kappa\Tr(\Gamma Q_\mu^G)$.

\begin{obs}
\label{prop:gaussian-nesting}
For every Gaussian experiment described above, our cost becomes
$$C_\Gamma^G(\mu)
=
\kappa\Tr\big(\Sigma_0^{1/2}\Gamma\Sigma_0^{1/2}
[\Sigma^{-1}-\Sigma_0^{-1}]\big),$$
which equals the Fisher cost in
\citet[Corollary 3]{HebertWoodford2021},
$\frac{\theta}{4}\{\Tr(\Sigma^{-1})-\Tr(\Sigma_0^{-1})\}$,
for every positive-definite posterior covariance $\Sigma\preceq\Sigma_0$
if and only if
$\Gamma=\frac{\theta}{4\kappa}\Sigma_0^{-1}$.
\end{obs}

For jointly Gaussian experiments, prediction
errors are summarized by a signal-independent
posterior covariance, so predictive precision
becomes an increase in statistical precision.
The two models therefore coincide in this Gaussian class when
their perceptual prices assign the same cost to
these precision units, as required by the
restriction on $\Gamma$.

\subsubsection{Technical details for the regime-change game}
\label{sec:regime-technical}
Recall the regime-change game in Section \ref{sec:regime-change-comparison}.
Using the function space $H^1([0,1])$ (Appendix
\ref{sec:continuum}), the feasible set for
\eqref{eq:regime-change-problem} is
$\mathcal S:=\big\{s\in H^1([0,1]):0\leq s(x)\leq1
\,\forall x\in[0,1]\big\}$.
The information cost is defined as zero for the
constant rules $s\equiv0$ and $s\equiv1$, which
are the only feasible rules for which the denominator
in \eqref{eq:regime-change-problem} is zero.

\begin{lemma}\label{lem:regime-change-existence}
For every $\kappa>0$ and $t,\Psi\in(0,1)$,
\eqref{eq:regime-change-problem} admits a global maximizer in
$\mathcal S$.
\end{lemma}

\subsection{Nested information structures}
\label{sec:nested-shannon}

\citet{BloedelDentiPomatto2026} introduce
$f$-information and, to incorporate perceptual
structure, a Nested Shannon specialization.
A nest structure consists of a finite collection
$\mathcal N$ and a joint distribution over nests
and states. Let $B_r\subseteq\ThetaS$ denote
the states associated with nest $r\in\mathcal N$.
The decision maker can learn across nests and
refine information within them, so the structure
organizes the learning problem at two levels.
\par The relevant comparison with our model concerns
how these structures represent local perceptual
difficulty. Specifically, a nest structure induces a pairwise graph
$E_{\mathcal N}
:=
\big\{
\{i,j\}:i\neq j,\;
i,j\in B_r
\text{ for some }r\in\mathcal N
\big\}$, so when every nest contains two states, the nest structure can be represented by graph links. More generally, a nest containing several states generates all pairwise links among those states. This projection shows why our approach and theirs can describe similar environments: both identify collections of states that are difficult to distinguish locally.

\section{Appendix: Omitted Proofs}\label{app:oproof}

\subsection{Proofs from the main text}\label{app:moproof}
\subsubsection{Proofs of propositions}
\begin{lemma}\label{lem:garbling}
If $\mu$ Blackwell dominates $\nu$, then
$K_\nu\preceq K_\mu$
on $\cH$.
\end{lemma}

\begin{lemma}\label{lem:Qmono}
If $0\preceq A\preceq B\prec I_0$ on $\cH$, then
$A(I_0-A)^{-1}
\preceq
B(I_0-B)^{-1}.$
\end{lemma}

\begin{proof}[Proof of Proposition \ref{prop:blackwell}]
Lemma \ref{lem:garbling} gives $K_\nu\preceq K_\mu$. For imperfect experiments, Lemma \ref{lem:Qmono} yields
$Q_\nu\preceq Q_\mu.$
Hence, $Q_\mu-Q_\nu\succeq0$. Since $L_W\succeq0$ by Lemma \ref{prop:lapid},
\begin{align*}
C_W(\mu)-C_W(\nu)=\kappa\Tr\bigl(L_W(Q_\mu-Q_\nu)\bigr)=\kappa\Tr\bigl(L_W^{1/2}(Q_\mu-Q_\nu)L_W^{1/2}\bigr)\geq0,
\end{align*}
because the matrix inside the final trace is positive semidefinite.

For strictness, suppose $W$ is connected. Then $L_W$ is positive definite on $\cH$: by Lemma \ref{prop:lapid}, $f^\top L_Wf=0$ implies that $f$ is constant along every positive-weight edge and hence constant on a connected graph, while $f\in\cH$ then forces $f=0$. If $Q_\mu-Q_\nu$ is nonzero and positive semidefinite on $\cH$, the matrix
$L_W^{1/2}(Q_\mu-Q_\nu)L_W^{1/2}$ is nonzero and positive semidefinite, so its trace is strictly positive. A strict reduction of predictive content in some nonconstant direction implies $K_\mu\neq K_\nu$. The map from predictive content to predictive precision is injective for imperfect experiments because
$Q_\mu
=K_\mu(I-K_\mu)^{-1}
=(I-K_\mu)^{-1}-I.$
Thus, $Q_\mu=Q_\nu$ implies $(I-K_\mu)^{-1}=(I-K_\nu)^{-1}$ and hence $K_\mu=K_\nu$. Therefore, $K_\mu\neq K_\nu$ implies $Q_\mu-Q_\nu\neq0$, and consequently $C_W(\mu)>C_W(\nu)$.
\end{proof}

\begin{proof}[Proof of Proposition \ref{prop:spectral-prices}]
Let $\phi_1,\ldots,\phi_n$ be an orthonormal eigenbasis of $L_W$, with $\phi_1=\one/\sqrt n$ and $L_W\phi_k=\lambda_k(W)\phi_k$. Because $Q\one=0$, we have $Q\phi_1=0$. Define $q_k:=\phi_k^\top Q\phi_k$ for $k=2,\ldots,n$. Since $Q\succeq0$, each $q_k\geq0$. Using cyclicity of trace and the spectral decomposition of $L_W$,
$\Tr(L_WQ)=\sum_{k=2}^n\lambda_k(W)q_k$ and $
\Tr(Q)=\sum_{k=2}^n q_k.$
Since $\lambda_2(W)\leq\lambda_k(W)\leq\lambda_n(W)$ for every $k\geq2$,
$\lambda_2(W)\Tr(Q)
\leq \Tr(L_WQ)
\leq \lambda_n(W)\Tr(Q).$
Multiplying by $\kappa$ proves \eqref{eq:spectral-price-bounds}. For the lower-bound equality, equality in the first inequality holds exactly when $q_k=0$ for every $k$ with $\lambda_k(W)>\lambda_2(W)$. Because $Q\succeq0$, the identity $\phi_k^\top Q\phi_k=0$ implies $Q^{1/2}\phi_k=0$ and hence $Q\phi_k=0$. Together with $Q\phi_1=0$, this is equivalent to $\operatorname{range}(Q)$ being contained in the eigenspace associated with $\lambda_2(W)$. The converse is immediate. The upper-bound equality is identical, with $\lambda_n(W)$ in place of $\lambda_2(W)$.
\end{proof}

\begin{proof}[Proof of Proposition
\ref{prop:mixture-convexity}]
Fix imperfect experiments $\mu$ and $\nu$ and
$\alpha\in[0,1]$. By construction, the experiment
$\xi_\alpha$ has a signal space consisting of disjoint
copies of the signal spaces of $\mu$ and $\nu$.
The unconditional probability of a signal from $\mu$
is multiplied by $\alpha$, and its posterior remains
unchanged; analogously, a signal from $\nu$ has its
unconditional probability multiplied by $1-\alpha$.
Using the definition of predictive content in
\eqref{eq:K}, it follows that
$K_{\xi_\alpha}=\alpha K_\mu+(1-\alpha)K_\nu$.
Since both $\mu$ and $\nu$ are imperfect,
$I_0-K_\mu$ and $I_0-K_\nu$ are positive definite
on $\cH$. Their convex combination is therefore
positive definite on $\cH$, so $\xi_\alpha$ is
also imperfect.

Throughout the remainder of the proof, restrict
matrices to $\cH$ and write $I$ for the identity
on this space. Let $H:=K_\mu-K_\nu$,
$K(t):=K_\nu+tH$, and $A(t):=I-K(t)$ for
$t\in[0,1]$. By the preceding argument,
$A(t)$ is positive definite for every
$t\in[0,1]$. Define
$F(t):=\kappa\Tr(L_W[A(t)^{-1}-I])$.
Since $Q=K(I-K)^{-1}=(I-K)^{-1}-I$,
we have $F(0)=C_W(\nu)$,
$F(1)=C_W(\mu)$, and
$F(\alpha)=C_W(\xi_\alpha)$. Differentiating 
$A(t)A(t)^{-1}=I$, and noting that
$A'(t)=-H$, gives
$\frac{d}{dt}A(t)^{-1}
=A(t)^{-1}HA(t)^{-1}$.
Then,
$\frac{d^2}{dt^2}A(t)^{-1}
=2A(t)^{-1}HA(t)^{-1}HA(t)^{-1}$, so
$F''(t)=2\kappa\Tr(
L_WA(t)^{-1}HA(t)^{-1}HA(t)^{-1})$. Let $B(t):=A(t)^{-1/2}HA(t)^{-1/2}$.
Because $H$ is symmetric, $B(t)$ is symmetric,
and hence $B(t)^2$ is positive semidefinite.
Moreover,
$A(t)^{-1}HA(t)^{-1}HA(t)^{-1}
=A(t)^{-1/2}B(t)^2A(t)^{-1/2}$.
Thus, set
$M(t):=A(t)^{-1/2}B(t)^2A(t)^{-1/2}$,
so $M(t)\succeq0$.
Since $L_W\succeq0$,
$\Tr(L_WM(t))
=\Tr(L_W^{1/2}M(t)L_W^{1/2})\geq0$.
It follows that $F''(t)\geq0$
for every $t\in[0,1]$.
Therefore, $F$ is convex, and
$F(\alpha)\leq\alpha F(1)+(1-\alpha)F(0)$,
which proves $C_W(\xi_\alpha)
\leq
\alpha C_W(\mu)+(1-\alpha)C_W(\nu)$.

Suppose $W$ is connected and
$\kappa>0$. By Lemma \ref{prop:lapid},
$L_W$ is positive definite on $\cH$.
If $K_\mu\neq K_\nu$, then $H\neq0$.
Since $A(t)^{-1/2}$ is invertible,
$B(t)\neq0$, and therefore
$B(t)^2$ is a nonzero positive semidefinite
matrix. Hence, $M(t)$ is also nonzero and
positive semidefinite. Positive definiteness
of $L_W$ implies that
$L_W^{1/2}M(t)L_W^{1/2}$ is nonzero
and positive semidefinite, so its trace
is strictly positive. Consequently,
$F''(t)>0$ for every $t\in[0,1]$,
and $F$ is strictly convex.
It follows that the inequality in
$C_W(\xi_\alpha)
\leq
\alpha C_W(\mu)+(1-\alpha)C_W(\nu)$ is strict
whenever $\alpha\in(0,1)$. Conversely, if $K_\mu=K_\nu$,
then $K_{\xi_\alpha}=K_\mu=K_\nu$.
Predictive equivalence and the representation
\eqref{eq:framework-cost} imply that
$C_W(\xi_\alpha)=C_W(\mu)=C_W(\nu)$.
Thus, equality holds. This establishes
the stated necessary and sufficient condition
for equality when $W$ is connected and
$\kappa>0$.

Suppose next that $\nu$ is uninformative.
Then, $K_\nu=0$ and $C_W(\nu)=0$.
If $\mu$ is informative, then $K_\mu\neq0$.
Indeed, since
$K_\mu=n\sum_s m_\mu(s)
(p_s-\pi)(p_s-\pi)^\top$ is a sum of
positive semidefinite matrices,
$K_\mu=0$ would imply $p_s=\pi$
for every signal with positive unconditional
probability. Bayes rule would then give
$\mu_i(s)=m_\mu(s)$ for all states and
all such signals, contradicting
informativeness. Thus, $K_\mu\neq K_\nu$,
and strict mixture convexity gives
$C_W(\alpha\cdot\mu)<\alpha C_W(\mu)$.
\end{proof}

\begin{proof}[Proof of Proposition
\ref{prop:general-graph-smoothing}]
Since $W$ is connected and $s$ is nonconstant,
Lemma \ref{prop:lapid} implies $r>0$.
Using $L_W\one=0$, differentiation gives
$\nabla_s(s^\top L_Ws/D)
=2(L_W+rI)(s-\one/2)/D$.
Hence, the first-order condition for
\eqref{eq:binary-choice-problem} is
$g=(2\kappa/D)(L_W+rI)(s-\one/2)$.
Since $L_W+rI$ is positive definite, this is equivalent
to \eqref{eq:general-graph-smoothing}.

Conversely, suppose an interior nonconstant rule $s$
satisfies \eqref{eq:general-graph-smoothing}.
By Lemma \ref{lem:traffic-convexity}, the objective in
\eqref{eq:binary-choice-problem} is concave on the
domain with positive residual randomness and strictly
concave along every nontrivial segment containing $s$.
The first-order condition therefore implies that $s$
strictly dominates every other rule in this domain.
Nonconstant deterministic rules have infinite cost
by Observation \ref{prop:binary}. For either constant
deterministic rule $s^0$, consider
$s_t:=(1-t)s+ts^0$ for $t\in[0,1)$.
Since $L_Ws^0=0$ and the denominator of the cost is
concave, $C_W(s_t)\leq(1-t)C_W(s)$, so
$C_W(s_t)\to0=C_W(s^0)$ as $t\uparrow1$.
The objective is strictly concave along this segment,
has zero directional derivative at $t=0$, and therefore
strictly decreases for $t\in(0,1)$. Taking the limit
as $t\uparrow1$ shows that $s$ also strictly dominates
$s^0$, establishing uniqueness.
\end{proof}

\begin{proof}[Proof of Proposition \ref{prop:binary-incentives}]
By Proposition \ref{prop:blackwell}, it is without loss to identify the signal with
the chosen action. For any rule $(s_1,s_2)$, let
$d:=s_1-s_2$ and $\bar s:=(s_1+s_2)/2$. The probability of a correct choice is
$(1+d)/2$. Thus, gross utility depends only on $d$. The cost numerator is $\kappa wd^2$,
while its denominator is
$2\bar s(1-\bar s)-d^2/2$. For any fixed $d\neq0$, this denominator is uniquely
maximized at $\bar s=1/2$, so any informative optimum satisfies
$s_1=1-s_2$. Since Corollary \ref{prop:binary-threshold} gives
$v^*(1/2)=0$, every optimum is informative when $v>0$. Moreover, an
informative optimum must have $d>0$: if $d<0$, its probability of a correct
choice is below $1/2$, while its information cost is nonnegative, so it is
strictly dominated by remaining uninformed. Thus, every optimum satisfies
$s_1=1-s_2>1/2$. 

\par Write
$m:=s_1=1-s_2$. Relative to remaining uninformed, the objective is
$F_v(m)=v(m-1/2)-c(m)$, where
$c(m):=\kappa w(2m-1)^2/[2m(1-m)]$. Differentiation gives
$c'(m)=\kappa w(2m-1)/[2m^2(1-m)^2]$ and
$c''(m)=\kappa w(3m^2-3m+1)/[m^3(1-m)^3]>0$ on $(1/2,1)$. Hence,
$F_v$ is strictly concave. Since $c'(1/2)=0$ and $c'(m)\to\infty$ as
$m\uparrow1$, there is a unique maximizer $m(v)\in(1/2,1)$, characterized by
$v=c'(m(v))$. For small stakes, write $m(v)=1/2+\delta(v)$. The first-order condition implies
$\delta(v)\to0$, and dividing it by $\delta(v)$ gives
$v/\delta(v)\to16\kappa w$. Thus,
$m(v)-1/2\sim v/(16\kappa w)$. For large stakes, put $e(v):=1-m(v)$. The first-order condition implies
$e(v)\downarrow0$ and can be written as
$v e(v)^2=(\kappa w/2)(1-2e(v))/(1-e(v))^2$. Therefore,
$v e(v)^2\to\kappa w/2$, proving
$e(v)\sim\sqrt{\kappa w/(2v)}$.

Finally, the value of perfect information relative to remaining uninformed is $v/2$.
At the optimum, its gap from the net value of information is
$v e(v)+\kappa w(1-2e(v))^2/[2e(v)(1-e(v))]$. The preceding asymptotic gives
$e(v)\sqrt v\to\sqrt{\kappa w/2}$. Dividing each of the two terms in the gap by
$\sqrt v$ therefore shows that each converges to $\sqrt{\kappa w/2}$. Thus, the
gap is $\sqrt{2\kappa wv}+o(\sqrt v)$, which proves the stated value asymptotic.
\end{proof}

\begin{proof}[Proof of Proposition \ref{thm:traffic-equilibrium}]
Since $h_{-1}>h_1$ and $\sigma\geq0$, we have
$b_1>b_{-1}>0$. Therefore,
$\varDelta(1/2)=2\sigma+(b_1-b_{-1})/2^\gamma>0$,
while $\varDelta(1)=2\sigma-b_{-1}<0$.
Moreover, $\varDelta$ is continuous and strictly decreasing
on $[1/2,1]$. Hence, there exists a unique
$p^0\in(1/2,1)$ satisfying $\varDelta(p^0)=0$. Define $H(p):=16(p-1/2)/[1-2(p-1/2)^2]^2$.
This function is continuous and strictly increasing on
$[1/2,p^0]$, with $H(1/2)=0$ and $H(p^0)>0$.
Consequently, for every $\kappa>0$, the function
$\varDelta(p)-\kappa H(p)$ is continuous and strictly
decreasing, positive at $1/2$ and negative at $p^0$.
It has a unique zero $p_\kappa\in(1/2,p^0)$.

To verify equilibrium, let
$a:=p_\kappa-1/2$ and define the candidate rule
$s_\theta=1/2+a(\theta_2-\theta_1)/2$.
Write $y:=s-\one/2$.
The rule is interior and nonconstant. Since
$L_Wy=2y$ by the hypercube structure,
$\|y\|^2=2a^2$, so $N(s)=s^\top L_Ws=4a^2$
and $D(s)=1-2a^2$. The travel-time gap generated by $s$ is
$\varDelta^s_\theta=
\varDelta(p_\kappa)(\theta_2-\theta_1)/2$:
it vanishes when both roads have the same condition
and equals $\varDelta(p_\kappa)$ in absolute value otherwise. Taking these travel times as given, the individual's
prior-weighted payoff difference is $g=\varDelta^s/4$.
Let $r:=N(s)/D(s)$. Since $2+r=2/D(s)$,
the first-order condition associated with
\eqref{eq:general-graph-smoothing} becomes
$g=(2\kappa/D(s))(L_W+rI)y
=4\kappa y/D(s)^2$.
This condition holds by $\varDelta(p_\kappa)=
\frac{16\kappa(p_\kappa-1/2)}
{[1-2(p_\kappa-1/2)^2]^2}$.
Proposition \ref{prop:general-graph-smoothing} therefore
establishes that $s$ is the unique optimal response to
the travel times it generates. Hence, $s$ is an equilibrium.

For uniqueness, suppose $s$ and $\tilde s$ are two
equilibria, and let
$\varDelta^s_\theta:=c_2(\theta;s)-c_1(\theta;s)$,
with $\varDelta^{\tilde s}$ defined analogously.
Both rules have finite information costs because
constant rules are feasible at zero cost.
Optimality in the respective individual problems implies
$C_W(s)-C_W(\tilde s)
\leq(\varDelta^s)^\top(s-\tilde s)/4$ and
$C_W(\tilde s)-C_W(s)
\leq(\varDelta^{\tilde s})^\top(\tilde s-s)/4$.
Adding gives
$0\leq(\varDelta^s-\varDelta^{\tilde s})^\top
(s-\tilde s)/4$.
However, for every $\theta$, the travel-time gap
$f_{\theta_2}(1-s_\theta)-f_{\theta_1}(s_\theta)$
is strictly decreasing in $s_\theta$.
Thus, every summand is nonpositive and at least one
is strictly negative if $s\neq\tilde s$.
It follows that $s=\tilde s$.

Finally, increasing $\kappa$ strictly lowers
$\varDelta(p)-\kappa H(p)$ $\forall p>1/2$, so
its unique zero $p_\kappa$ strictly decreases,
and $\varDelta(p_\kappa)$ strictly increases.
The root condition gives
$0<H(p_\kappa)\leq\varDelta(1/2)/\kappa$,
so $p_\kappa\to1/2$ as $\kappa\to\infty$.
Also, $0<\varDelta(p_\kappa)\leq\kappa H(p^0)$,
so $p_\kappa\to p^0$ as $\kappa\downarrow0$.
\end{proof}

\begin{proof}[Proof of Proposition \ref{prop:regime-finite-selection}]
Fix $t\in(0,1)$ and let $c_0:=\max\{1/(2t),1/(2(1-t))\}$.
For $c\geq c_0$, define $a_-(c):=ct-1/2$ and
$a_+(c):=c(1-t)-1/2$. For $a\geq0$ and $b\in(0,1)$, let
$H(a,b):=\int_0^b[\sqrt{u^2+2au}
-u(1-u)/\sqrt{u^2+2au}]du$, where the integrand at zero
is defined by its right-hand limit. Set
$F_t(c):=H(a_-(c),1-t)+H(a_+(c),t)$.
The integrand of $H$ is strictly increasing in $a$ for
every $u>0$. Moreover,
$0\leq u(1-u)/\sqrt{u^2+2au}\leq1-u$, and the
square-root term is bounded on bounded intervals of $a$.
Dominated convergence implies that $F_t$ is continuous
and strictly increasing. Also, $F_t(c)\to\infty$ as $c\to\infty$,
since the square-root terms diverge uniformly on any subinterval
bounded away from zero.

By symmetry, it suffices to consider $t\leq1/2$ when evaluating
$F_t(c_0)$. Then $a_-(c_0)=0$ and
$a_+(c_0)=(1-2t)/(2t)$. Hence,
$H(0,1-t)=\int_0^{1-t}(2u-1)du=-t(1-t)$, while, writing
$a:=a_+(c_0)$, we have
$H(a,t)<\int_0^t\sqrt{u^2+2au}\,du
<t\sqrt{t^2+2at}=t(1-t)$.
Thus, $F_t(c_0)<0$, and there exists a unique $c_t>c_0$
such that $F_t(c_t)=0$.

Define $a_\pm:=a_\pm(c_t)$, 
$\ell_-:=\operatorname{arcosh}(1+(1-t)/a_-)$, and
$\ell_+:=\operatorname{arcosh}(1+t/a_+)$.
Construct $S_t:\R\to[0,1]$ by setting $S_t(y)=0$ for
$y\leq-\ell_-$,
$S_t(y)=a_-(\cosh(y+\ell_-)-1)$ for
$-\ell_-<y\leq0$,
$S_t(y)=1-a_+(\cosh(\ell_+-y)-1)$ for
$0<y<\ell_+$, and $S_t(y)=1$ for $y\geq\ell_+$.
Both middle branches take the value $1-t$ at zero and
have positive derivatives there whose squares equal
$t(1-t)(2c_t-1)$. At the outer endpoints, their
derivatives vanish, so $S_t$ is continuously
differentiable, nondecreasing, and strictly increasing
on $(-\ell_-,\ell_+)$.

Let $J_t:=\int_{-\ell_-}^{\ell_+}S_t(1-S_t)dy>0$.
On the lower transition region,
$(S_t')^2=S_t^2+2a_-S_t$, while on the upper region,
$(S_t')^2=(1-S_t)^2+2a_+(1-S_t)$. Changing variables
to $u=S_t$ and $u=1-S_t$ on the respective regions gives
$\int_{-\ell_-}^{\ell_+}[(S_t')^2-S_t(1-S_t)]dy
=F_t(c_t)=0$. The changes of variable are valid on the
open transition regions and extend to their endpoints
by integrability of the integrands defining $H$.
Consequently, $\int_{\R}(S_t')^2dy=J_t$.

For any candidate cutoff
$\Psi\in[\underline{\Psi},\overline{\Psi}]$, define
$s_\Psi(x):=S_t(\omega_\kappa(x-\Psi))$, where
$\omega_\kappa:=(J_t/(2\kappa c_t))^{1/3}$.
Since $\omega_\kappa\to\infty$ as $\kappa\downarrow0$,
for sufficiently small $\kappa$ we have
$\ell_-/\omega_\kappa<\underline{\Psi}$ and
$\ell_+/\omega_\kappa<1-\overline{\Psi}$.
Thus, $s_\Psi\in\mathcal S$ and its entire transition
region lies in $(0,1)$, uniformly over the candidate
cutoffs. Changing variables gives $D=J_t/\omega_\kappa$
and $N=\omega_\kappa J_t$, so $r=N/D=\omega_\kappa^2$
and $c=D/(2\kappa r)=c_t$.

We verify global optimality of $s_\Psi$. The convexity calculation in the proof of Theorem \ref{prop:regime-change-response} applies on $\{s\in\mathcal S:D(s)>0\}$, since it requires only $D>0$. The objective in \eqref{eq:regime-change-problem}
is therefore concave on this set and strictly concave along every nontrivial segment containing a nonconstant rule. For any $\tilde s\in\mathcal S$, write
$h:=\tilde s-s_\Psi$. Since $s_\Psi'$ is continuous
and vanishes at zero and one, the directional derivative
of the objective, after integration by parts, equals
$\int_0^1R_\Psi(x)h(x)dx$, where
$R_\Psi:=\varDelta_\Psi-(2\kappa/D)
[-s_\Psi''+r(s_\Psi-1/2)]$.
Direct differentiation of $S_t$ shows that
$R_\Psi=0$ on the open transition regions.
Where $s_\Psi=0$, we have
$R_\Psi=-t+1/(2c_t)<0$ and $h\geq0$;
where $s_\Psi=1$, we have
$R_\Psi=1-t-1/(2c_t)>0$ and $h\leq0$.
Thus, the directional derivative is nonpositive
in every feasible direction, establishing optimality
and uniqueness on the positive-denominator domain.

For either constant deterministic rule
$\tilde s\equiv j$, $j\in\{0,1\}$, let
$s_\alpha:=\alpha s_\Psi+(1-\alpha)\tilde s$.
Then $N(s_\alpha)=\alpha^2N(s_\Psi)$ and
$D(s_\alpha)=\alpha D(s_\Psi)
+\alpha(1-\alpha)\|s_\Psi-\tilde s\|_2^2
\geq\alpha D(s_\Psi)$.
Hence, $N(s_\alpha)/D(s_\alpha)\to0$ as
$\alpha\downarrow0$, so the objective converges
to that of $\tilde s$, whose information cost is zero.
By continuity, neither deterministic rule yields a
higher value than $s_\Psi$. Equality would, by concavity
along the segment extended by continuity, make every
interior point of that segment optimal, contradicting
uniqueness on the positive-denominator domain.
Therefore, $s_\Psi$ is the unique global optimum.

In particular, $s_\Psi(\Psi)=1-t$, and
$x\mapsto s_\Psi(x)+x-1$ is strictly increasing.
An equilibrium cutoff strictly between the dominance
regions must satisfy $s_\Psi(\Psi)=1-\Psi$,
which implies $\Psi=t$. The endpoints are excluded:
at $\Psi=\underline{\Psi}$,
$s_\Psi(\Psi)=1-t<1-\underline{\Psi}$, so continuity
implies regime failure immediately above the proposed
cutoff; at $\Psi=\overline{\Psi}$,
$s_\Psi(\Psi)=1-t>1-\overline{\Psi}$, so regime
change occurs immediately below it. Conversely,
at $\Psi=t$, the unique best response satisfies
$s_t(t)=1-t$, and strict monotonicity of
$x\mapsto s_t(x)+x-1$, together with the dominance
regions, establishes equilibrium consistency.

Finally, the transition interval is
$(t-\ell_-/\omega_\kappa,t+\ell_+/\omega_\kappa)$,
whose length is $(\ell_-+\ell_+)/\omega_\kappa$.
The ex ante probability of choosing the action with
the lower realized payoff is
$\omega_\kappa^{-1}
[\int_{-\ell_-}^0S_t(y)dy+
\int_0^{\ell_+}(1-S_t(y))dy]$,
and information expenditure is
$\kappa N/D=\kappa\omega_\kappa^2$.
Since $\omega_\kappa=(J_t/(2\kappa c_t))^{1/3}$,
all three quantities are proportional to $\kappa^{1/3}$,
with strictly positive proportionality constants
depending only on $t$.
\end{proof}

\subsubsection{Proofs of lemmas, corollaries, and observations}
\begin{proof}[Proof of Lemma \ref{prop:Kmeaning}]
Let $f\in\cH$ with $\|f\|_2=1$. Under the reference distribution,
$\E[f_\theta]=\frac1n\one^\top f=0$
and
$\Var(f_\theta)=\frac1n\sum_i f_i^2=\frac1n.$
Conditional on signal $s$,
$\E[f_\theta|s]
=
f^\top p_s
=
f^\top(p_s-\pi),$
because $f^\top \pi=0$. It follows that
$\Var\!\left(\E[f_\theta|s]\right)
=
\sum_s m_\mu(s)
\left[f^\top(p_s-\pi)\right]^2.$
Dividing by $\Var(f_\theta)=1/n$ and using the definition of $K_\mu$ yields
$R_\mu^2(f)
=
n\sum_s m_\mu(s)
f^\top(p_s-\pi)(p_s-\pi)^\top f
=
f^\top K_\mu f.$
For every $x\in\R^n$,
$x^\top K_\mu x
=
n\sum_s m_\mu(s)
\left[x^\top(p_s-\pi)\right]^2
\geq0,$
so $K_\mu\succeq0$. Since $\one^\top(p_s-\pi)=0$ for every signal,
$K_\mu\one=0$. The law of total variance gives
$\Var(f_\theta)
=
\Var\!\left(\E[f_\theta|s]\right)
+
\E\!\left[\Var(f_\theta|s)\right]$, so
$\Var\!\left(\E[f_\theta|s]\right)
\leq
\Var(f_\theta),$
which implies $f^\top K_\mu f\leq1$ for every unit vector $f\in\cH$, and
$K_\mu\preceq I_0$ on $\cH$.
\end{proof}

\begin{proof}[Proof of Observation \ref{cor:rankone}]
If $\rho=0$, then $K_\mu=Q_\mu=0$ and the result is immediate. If $\rho\in(0,1)$, the matrix $\upsilon\upsilon^\top$ is the orthogonal projection onto
$\operatorname{span}\{\upsilon\}$. Thus, by the spectral theorem,
$I-K_\mu=I-\rho \upsilon\upsilon^\top$ has eigenvalue $1-\rho$ in the direction $\upsilon$
and eigenvalue $1$ on its orthogonal complement. Its inverse therefore has
eigenvalue $(1-\rho)^{-1}$ in the direction $\upsilon$ and eigenvalue $1$
on the orthogonal complement, so
$Q_\mu
=
K_\mu(I-K_\mu)^{-1}
=
\frac{\rho}{1-\rho}\upsilon\upsilon^\top.$ Substituting this expression into \eqref{eq:framework-cost} and using
$\upsilon^\top L_W\upsilon=D_W(\upsilon)$ gives
$C_W(\mu)
=
\kappa\Tr(L_WQ_\mu)
=
\kappa\frac{\rho}{1-\rho}\upsilon^\top L_W\upsilon
=
\kappa\frac{\rho}{1-\rho}D_W(\upsilon).$
\end{proof}

\begin{proof}[Proof of Observation \ref{prop:binary}]
If $\mu$ is constant, both sides of \eqref{eq:binarycost} vanish, so suppose $\mu$ is nonconstant. Let
$\bar\mu:=\frac1n\sum_{i=1}^n\mu_i$ and $a:=\mu-\bar\mu\one.$
Since $\mu$ is nonconstant, $\bar\mu\in(0,1)$ and $a\neq0$. Under the uniform
reference distribution $\pi$,
$m_\mu(1)=\bar\mu$ and $m_\mu(0)=1-\bar\mu$. Bayes rule therefore gives
$p^1-\pi=\frac{a}{n\bar\mu}$ and $p^0-\pi=-\frac{a}{n(1-\bar\mu)}.$
Substituting these posterior displacements into \eqref{eq:K} yields
$K_\mu
=
n\big[
\bar\mu\frac{aa^\top}{n^2\bar\mu^2}
+
(1-\bar\mu)
\frac{aa^\top}{n^2(1-\bar\mu)^2}
\big]
=
\frac{aa^\top}{n\bar\mu(1-\bar\mu)}.$
Thus, $K_\mu$ has rank one, with unit eigenvector
$v=a/\|a\|_2$ and nonzero eigenvalue
$\rho
=
\frac{\|a\|_2^2}{n\bar\mu(1-\bar\mu)}.$
Moreover,
$n\bar\mu(1-\bar\mu)-\|a\|_2^2
=
n\bar\mu-n\bar\mu^2
-\sum_i(\mu_i-\bar\mu)^2=
\sum_i\mu_i-\sum_i\mu_i^2=
\sum_i\mu_i(1-\mu_i).$
The assumed positivity of the final expression implies $\rho<1$. Observation \ref{cor:rankone} therefore gives
$C_W(\mu)
=
\kappa\frac{\rho}{1-\rho}v^\top L_Wv
=
\kappa
\frac{a^\top L_Wa}
{n\bar\mu(1-\bar\mu)-\|a\|_2^2}.$
Since $L_W\one=0$,
$a^\top L_Wa=\mu^\top L_W\mu$. Lemma \ref{prop:lapid} then gives
$\mu^\top L_W\mu
=
\sum_{i<j}w_{ij}(\mu_i-\mu_j)^2.$
Substitution proves \eqref{eq:binarycost}. If $\mu$ is deterministic and nonconstant, then
$\sum_i\mu_i(1-\mu_i)=0$. The signal perfectly reveals the nonconstant
binary state feature $\mu$. If $W$ is connected, Lemma \ref{prop:lapid} implies
$\mu^\top L_W\mu>0$, so Observation \ref{prop:perfect} assigns the experiment
infinite cost.
\end{proof}

\begin{proof}[Proof of Corollary \ref{prop:binary-sharpening}]
Write
$a:=\mu-\bar\mu\one,$ $B:=n\bar\mu(1-\bar\mu),$ and $\mathfrak{a}:=\|a\|_2^2.$
Then,
$\mu^{(\beta)}=\bar\mu\one+\beta a$.
Because this vector is the convex combination
$\beta\mu+(1-\beta)\bar\mu\one$, it belongs to $[0,1]^n$ for every
$\beta\in[0,1]$. Its unconditional probability of signal $1$ is
$\frac1n\one^\top\mu^{(\beta)}
=
\bar\mu
+
\frac{\beta}{n}\one^\top a
=
\bar\mu,$
because $\one^\top a=0$. Since $L_W\one=0$,
$(\mu^{(\beta)})^\top L_W\mu^{(\beta)}
=
\beta^2a^\top L_Wa
=
\beta^2\mu^\top L_W\mu.$
Then, $\sum_i
\mu_i^{(\beta)}
\bigl(1-\mu_i^{(\beta)}\bigr)
=
\sum_i
(\bar\mu+\beta a_i)
(1-\bar\mu-\beta a_i)=
n\bar\mu(1-\bar\mu)
+\beta(1-2\bar\mu)\sum_i a_i
-\beta^2\sum_i a_i^2=
B-\beta^2\mathfrak{a},$
for the denominator in Observation \ref{prop:binary}. For $\beta=1$, the assumed imperfection of $\mu$ implies
$B-\mathfrak{a}=\sum_i\mu_i(1-\mu_i)>0$. Hence,
$B-\beta^2\mathfrak{a}>0$ for every $\beta\in[0,1]$.
Observation \ref{prop:binary} now gives
$C_W\big(\mu^{(\beta)}\big)
=
\kappa
\frac{\beta^2\mu^\top L_W\mu}
{B-\beta^2\mathfrak{a}},$
which is \eqref{eq:binary-sharpening}; at $\beta=0$ both sides equal zero.

It remains to establish the comparative statics. Because $W$ is connected and $\mu$
is nonconstant, Lemma \ref{prop:lapid} implies
$N:=\mu^\top L_W\mu>0$. Let
$F(\beta)
:=
\kappa N\frac{\beta^2}{B-\mathfrak{a}\beta^2}.$
Since $\bar\mu\in(0,1)$, $B>0$. Differentiation gives
$F'(\beta)
=
\frac{2\kappa NB\beta}
{(B-\mathfrak{a}\beta^2)^2},$ so $F'(\beta)>0$  $\forall\beta\in(0,1]$, and hence $F$ is strictly
increasing on $[0,1]$. Differentiating again,
$F''(\beta)
=
\frac{2\kappa NB(B+3\mathfrak{a}\beta^2)}
{(B-\mathfrak{a}\beta^2)^3}.$
Every factor in this expression is strictly positive on $[0,1]$.
Hence, $F$ is strictly convex on $[0,1]$.
\end{proof}

\begin{proof}[Proof of Corollary \ref{cor:binary-cut}]
Fix a nonempty proper ${\tilde{\ThetaS}}\subset\ThetaS$. For every pair $i<j$,
$$
\mu_i^{\tilde{\ThetaS}}(p)-\mu_j^{\tilde{\ThetaS}}(p)
=
\begin{cases}
0,
&
\mathds{1}\{i\in {\tilde{\ThetaS}}\}
=
\mathds{1}\{j\in {\tilde{\ThetaS}}\},\\[3pt]
2p-1,
&
i\in {\tilde{\ThetaS}},\ j\notin {\tilde{\ThetaS}},\\[3pt]
-(2p-1),
&
i\notin {\tilde{\ThetaS}},\ j\in {\tilde{\ThetaS}}.
\end{cases}
$$
Consequently,
$\sum_{i<j}
w_{ij}
\bigl(\mu_i^{\tilde{\ThetaS}}(p)-\mu_j^{\tilde{\ThetaS}}(p)\bigr)^2
=
(2p-1)^2\operatorname{cut}_W({\tilde{\ThetaS}}).$ Also, every coordinate of $\mu^{\tilde{\ThetaS}}(p)$ is either $p$ or $1-p$, and therefore
$\sum_{i=1}^n
\mu_i^{\tilde{\ThetaS}}(p)\bigl(1-\mu_i^{\tilde{\ThetaS}}(p)\bigr)
=
np(1-p).$
Since $p\in(1/2,1)$, this denominator is strictly positive.
Substituting the preceding two identities into Observation \ref{prop:binary} proves \eqref{eq:binary-cut}. Finally, suppose $W$ is connected. If
$\operatorname{cut}_W({\tilde{\ThetaS}})=0$, then no positive-weight edge joins a state in
${\tilde{\ThetaS}}$ to a state outside ${\tilde{\ThetaS}}$. Since ${\tilde{\ThetaS}}$ and its complement are both nonempty,
there can then be no positive-weight path connecting a state in ${\tilde{\ThetaS}}$ to a state
outside ${\tilde{\ThetaS}}$, contradicting connectedness. Hence,
$\operatorname{cut}_W({\tilde{\ThetaS}})>0$.
\end{proof}

\begin{proof}[Proof of Corollary
\ref{cor:precision-demand}]
By optimality of $\mu$ under $W$,
$v\mathcal I_q(\mu;u)-C_W(\mu)
\geq
v\mathcal I_q(\mu';u)-C_W(\mu').$
Similarly, optimality of $\mu'$ under $W'$ implies
$v\mathcal I_q(\mu';u)-C_{W'}(\mu')
\geq
v\mathcal I_q(\mu;u)-C_{W'}(\mu).$
Adding these inequalities yields
$C_{W'}(\mu)-C_W(\mu)
\geq
C_{W'}(\mu')-C_W(\mu').$
Since $W'$ differs from $W$ only in the weight
assigned to $\{i,j\}$, \eqref{eq:maincost} gives
$\kappa(w'_{ij}-w_{ij})
\big[\delta_{ij}(Q_\mu)-\delta_{ij}(Q_{\mu'})\big]
\geq0.$
The result follows because $\kappa>0$ and
$w'_{ij}>w_{ij}$.
\end{proof}
\begin{proof}[Proof of Corollary \ref{prop:binary-threshold}]
First suppose $q>1/2$. Without information, action $1$ is uniquely optimal. By
Proposition \ref{prop:blackwell}, it is without loss to identify the signal with the
action ultimately chosen. Let $x:=1-s_1$ and $y:=1-s_2$. Relative to always
choosing action $1$, the unit-stakes gross value is
$B(x,y)=(1-q)y-qx$. Rules with $B(x,y)\leq0$ cannot improve on the
uninformed benchmark, so consider $B(x,y)>0$. This requires $y>0$. Put
$r:=x/y$, so $0\leq r<(1-q)/q<1$.

Observation \ref{prop:binary} gives
$C_W(x,y)=\kappa w(y-x)^2/[x(1-x)+y(1-y)]$. Substituting $x=ry$ shows that
the cost-value ratio equals
$\kappa w(1-r)^2/\{[(1+r)-y(1+r^2)][(1-q)-qr]\}$. For fixed admissible
$r$, this expression is strictly increasing in $y$, and arbitrarily small positive
$y$ is feasible. Hence, the threshold is $\kappa w$ divided by the supremum, over
$0\leq r<(1-q)/q$, of
$\phi_q(r):=(1+r)[(1-q)-qr]/(1-r)^2$. Differentiation gives
$\phi_q'(r)=[(4q-1)r+4q-3]/(r-1)^3$. If $q\geq3/4$, this derivative is
nonpositive throughout the feasible interval, so the maximum occurs at $r=0$ and equals $1-q$. Thus, $v^*(q)=\kappa w/(1-q)$.

Now let $1/2<q<3/4$. The derivative vanishes uniquely at
$r^*:=(3-4q)/(4q-1)$. Moreover,
$(1-q)/q-r^*=(2q-1)/[q(4q-1)]>0$, so $r^*$ is feasible. The derivative is
positive below $r^*$ and negative above it, hence $r^*$ is the unique maximizer.
Substitution gives $\phi_q(r^*)=1/[8(2q-1)]$, and therefore
$v^*(q)=8\kappa w(2q-1)$. At $q=3/4$ the two expressions coincide. For $q=1/2$, take
$s_1=1/2+\varepsilon$ and $s_2=1/2-\varepsilon$. The unit-stakes gross value
relative to an uninformed action is $\varepsilon$, whereas Observation \ref{prop:binary} gives cost
$8\kappa w\varepsilon^2/(1-4\varepsilon^2)$. Their ratio converges to zero as
$\varepsilon\downarrow0$, so $v^*(1/2)=0$.

The first branch has derivative $16\kappa w>0$, while the second has derivative
$\kappa w/(1-q)^2>0$, and the second diverges as $q\uparrow1$.  Finally, consider the objective function
$F_v(x,y):=v[(1-q)y-qx]-C_W(x,y)$.
For $q\geq3/4$ and $v>v^*(q)$, its maximizer
along $x=0$ is
$y^*=1-\sqrt{\frac{\kappa w}{v(1-q)}}\in(0,1).$
At $(0,y^*)$, we have
$\partial_yF_v=0$ and
$\partial_xF_v
=
\frac{\kappa w}{(1-y^*)^2}
(3-2y^*-\frac{q}{1-q})<0.$
By convexity of the cost
(Lemma \ref{lem:traffic-convexity}), these
conditions are sufficient for global optimality;
the deterministic boundary rules follow using
the extended cost in Appendix \ref{sec:boundary}. Hence, information
changes behavior only in state $2$. For $1/2<q<3/4$, the cost-value ratio along
$x=0$ is bounded below by $\kappa w/(1-q)$.
Since
$v^*(q)=8\kappa w(2q-1)<\kappa w/(1-q)$,
any rule with positive net value must satisfy
$x>0$ and $y>0$ whenever stakes are sufficiently
close to the threshold from above.
\end{proof}

\begin{proof}[Proof of Corollary
\ref{cor:incentive-responsiveness}]
By Proposition \ref{prop:binary-incentives}, each
observation $(v_j,m_j)$ is optimal if and only if
$\kappa w=2v_jm_j^2(1-m_j)^2/(2m_j-1)$.
Equating these expressions for $j=1,2$ gives
\eqref{eq:incentive-responsiveness}. Conversely,
if this equality holds, choosing the common positive
scale $\kappa w$ given by either expression rationalizes
both observations by Proposition
\ref{prop:binary-incentives}.

For comparison across technologies, let
$x:=\log[m/(1-m)]>0$. By Proposition
\ref{prop:binary-incentives},
\citet[Proposition 7]{PomattoStrackTamuz2023}, and
\citet{MatejkaMcKay2015}, respectively, the stakes
required to attain accuracy $m$ under our cost,
symmetric LLR cost, and Shannon cost are proportional
to $2\sinh(x)(1+\cosh(x))$, $x+\sinh(x)$, and $x$.
All three expressions are strictly increasing in
$x>0$. Also, $\sinh(x)/x$ is strictly increasing
because its derivative has the sign of
$x\cosh(x)-\sinh(x)$, which vanishes at zero and has
derivative $x\sinh(x)>0$.
It follows that $(x+\sinh(x))/x$ and
$2\sinh(x)(1+\cosh(x))/(x+\sinh(x))$ are strictly
increasing in $x>0$, the latter because both
$1+\cosh(x)$ and $\sinh(x)/(x+\sinh(x))$ are strictly
increasing. Calibrating all three technologies to the
same accuracy at $v_1$ implies that every
higher accuracy requires strictly greater stakes
under our cost than under symmetric LLR cost, and
under symmetric LLR cost than under Shannon cost.
Strict monotonicity of the three accuracy functions
then gives the stated ordering at $v_2>v_1$.
\end{proof}

\begin{proof}[Proof of Lemma \ref{thm:graph-smoothing}]
Since the path graph is connected, the result follows
from Proposition \ref{prop:general-graph-smoothing}
upon substituting $g=\varDelta/M$ into
\eqref{eq:general-graph-smoothing} and using
$\eta=D/(2\kappa M)$.
\end{proof}

\begin{proof}[Proof of Corollary \ref{cor:spectral-filter}]
Connectedness implies that $L_W$ has an orthonormal eigenbasis with
$\phi_0=M^{-1/2}\one$, $\lambda_0=0$, and
$\lambda_k>0$ for $k\geq1$. Since the payoff vector is balanced,
$\one^\top\varDelta=0$, and therefore
$\varDelta=\sum_{k=1}^{M-1}\langle\varDelta,\phi_k\rangle\phi_k$.
Because $r>0$, the matrix $L_W+rI$ is positive definite and
$(L_W+rI)^{-1}\phi_k=(\lambda_k+r)^{-1}\phi_k$.
Applying its inverse to \eqref{eq:graph-smoothing} yields
\eqref{eq:spectral-filter}.
\end{proof}

\begin{proof}[Proof of Corollary \ref{cor:distance-profile}]
Define
$y:=s-\frac12\one$ and let $R$ reverse the state ordering:
$(Rx)_j=x_{M+1-j}$. The homogeneous path is invariant under reflection, so
$RL_W=L_WR$, while $R\varDelta=-\varDelta$. Hence,
$(L_W+rI)(-Ry)
=
-R(L_W+rI)y
=
-\eta R\varDelta
=
\eta\varDelta.$
Since $r>0$, $L_W+rI$ is positive definite and the solution to
\eqref{eq:graph-smoothing} is unique. Therefore, $-Ry=y$, implying
$y_{M+1-j}=-y_j$ and
$s_{M+1-j}=1-s_j$. If $\tau=1$, set $x_1:=y_2$. Reflection gives $y_1=-x_1$, and the second coordinate of \eqref{eq:graph-smoothing} is
$(2w+r)x_1=\eta z,$ so $x_1=\eta z/(2w+r)$. Using
$c=\eta z/r$ and $\cosh\vartheta=1+r/(2w)$,
$c\big(1-\frac{1}{\cosh\vartheta}\big)
=
\frac{\eta z}{r}
\frac{r/(2w)}{1+r/(2w)}
=
\frac{\eta z}{2w+r}
=
x_1.$
Thus, the first equation in \eqref{eq:distance-profile} holds for $\tau=d=1$, the second follows from reflection, and the increment statement is vacuous because there is no $d<\tau$. It therefore remains to consider only the case $\tau\geq2$.

For the right half define
$x_d=y_{\tau+d}$ for $d=1,\ldots,\tau$. Reflection gives $y_\tau=-x_1$.
The equation at the first state to the right of the threshold is
$(3w+r)x_1-wx_2=\eta z.$
For $1<d<\tau$ the interior equations are
$-wx_{d-1}+(2w+r)x_d-wx_{d+1}=\eta z,$
and at the right endpoint,
$-wx_{\tau-1}+(w+r)x_\tau=\eta z$. Set $c:=\eta z/r$ and $z_d:=c-x_d$. Since $rc=\eta z$, the interior
recurrence becomes
$z_{d-1}+z_{d+1}
=
\left(2+\frac rw\right)z_d.$
By definition of $\vartheta$,
$2+r/w=2\cosh\vartheta$. Thus, a sequence proportional to
$\cosh((\tau-d+\tfrac12)\vartheta)$ solves the recurrence. Set
$z_d
=
A\cosh((\tau-d+\tfrac12)\vartheta).$
The endpoint condition is equivalent to
$(w+r)z_\tau-wz_{\tau-1}=0$. Notice that the proposed sequence satisfies it because
$\frac{z_{\tau-1}}{z_\tau}
=
\frac{\cosh(3\vartheta/2)}{\cosh(\vartheta/2)}
=
4\cosh^2(\vartheta/2)-3
=
2\cosh\vartheta-1
=
1+\frac rw.$

Extend the formula formally to
$z_0=A\cosh((\tau+\tfrac12)\vartheta)$. The recurrence at $d=1$ gives
$(2w+r)z_1-wz_2=wz_0$. Substituting $x_d=c-z_d$ into
$(3w+r)x_1-wx_2=\eta z=rc$ therefore reduces the remaining boundary condition to
$z_0+z_1=2c$. The identity
$\cosh(a+b)+\cosh(a-b)=2\cosh(a)\cosh(b)$ gives
$A
=
\frac{c}
{\cosh(\tau\vartheta)\cosh(\vartheta/2)}.$
Since $x_d=c-z_d$ and $s_{\tau+d}=1/2+x_d$, the first line of
\eqref{eq:distance-profile} follows. For $d<\tau$,
$s_{\tau+d+1}-s_{\tau+d}
=
z_d-z_{d+1}
=
\frac{
2c\sinh(\vartheta/2)\sinh((\tau-d)\vartheta)}
{\cosh(\tau\vartheta)\cosh(\vartheta/2)}.$
Every factor in the numerator is positive, so the increment is strictly positive.
Because $\vartheta>0$ and
$\sinh((\tau-d)\vartheta)$ strictly decreases with $d$, the increments are strictly
decreasing. Reflection yields the corresponding statement for correct-choice probabilities
on the left side of the threshold.
\end{proof}

\begin{proof}[Proof of Corollary \ref{cor:psychometric-shape}]
For $\tau\geq2$ and $d=1,\ldots,\tau-1$, define $G_0:=s_{\tau+1}-s_\tau$
and $G_d:=s_{\tau+d+1}-s_{\tau+d}$. By the symmetry in \eqref{eq:distance-profile},
$G_0
=
2\left(s_{\tau+1}-\frac12\right).$
Using the first equation of \eqref{eq:distance-profile}
and the identity
$\cosh((\tau-\tfrac12)\vartheta)
=
\cosh(\tau\vartheta)\cosh(\vartheta/2)
-
\sinh(\tau\vartheta)\sinh(\vartheta/2),$
we obtain
$G_0
=
2c\tanh(\tau\vartheta)\tanh(\vartheta/2)>0.$
The last equation of \eqref{eq:distance-profile}
gives
$G_d
=
\frac{
2c\sinh(\vartheta/2)\sinh((\tau-d)\vartheta)
}{
\cosh(\tau\vartheta)\cosh(\vartheta/2)
}.$
Dividing the latter expression by $G_0$ proves the claimed ratio. Since the path graph is homogeneous,
$s^\top L_Ws
=
w\sum_{j=1}^{M-1}(s_{j+1}-s_j)^2$, so $\frac{r}{w}
=
\frac{\sum_{j=1}^{M-1}(s_{j+1}-s_j)^2}
{\sum_{j=1}^M s_j(1-s_j)}.$
Substituting this expression into
$\vartheta=\operatorname{arcosh}(1+r/(2w))$
completes the proof.

We next establish the comparative static with
respect to $z$. Let $b\in\R^M$ be the vector
whose first $\tau$ entries equal $-1$ and whose
remaining $\tau$ entries equal $1$, so that
$\varDelta=zb$. Write
$B(s):=\frac1M b^\top s$ and $r(s):=\frac{s^\top L_Ws}
{\sum_{j=1}^M s_j(1-s_j)}.$
The objective in \eqref{eq:binary-choice-problem}
becomes $zB(s)-\kappa r(s)$. Consider $0<z_1<z_2$, and let $s^1$ and $s^2$
denote the corresponding interior nonconstant
optimal rules. Set $B_i:=B(s^i)$ and
$r_i:=r(s^i)$ for $i=1,2$. Optimality gives
$z_1B_1-\kappa r_1
\geq
z_1B_2-\kappa r_2$
and
$z_2B_2-\kappa r_2
\geq
z_2B_1-\kappa r_1.$
Rearranging,
$z_1(B_2-B_1)
\leq
\kappa(r_2-r_1)
\leq
z_2(B_2-B_1).$
Since $z_2>z_1$, these inequalities imply
$B_2\geq B_1$ and $r_2\geq r_1$.

Suppose, toward a contradiction, that $r_2=r_1$.
Since $z_1>0$, the preceding inequalities imply
$B_2=B_1$. Hence, $s^1$ is also optimal at
$z_2$. Proposition
\ref{prop:general-graph-smoothing} establishes
uniqueness whenever an interior nonconstant
optimum exists, so $s^1=s^2$. At this common interior rule, the first-order
condition in \eqref{eq:graph-smoothing} implies
$(L_W+r_1I)(s^1-\tfrac12\one)
=
\frac{D(s^1)z_i}{2\kappa M}b,$ for $i=1,2,$
where $D(s):=\sum_j s_j(1-s_j)$.
Since $D(s^1)>0$ and $b\neq0$, these two
equalities imply $z_1=z_2$, a contradiction.
Therefore, $r_2>r_1$. As $w>0$ is fixed,
$\vartheta$ is strictly increasing in stakes
between the two interior optima. Finally, for every $d=1,\ldots,\tau-1$,
$\frac{d}{d\vartheta}
\log
\frac{\sinh((\tau-d)\vartheta)}
{\sinh(\tau\vartheta)}
=
(\tau-d)\coth((\tau-d)\vartheta)
-
\tau\coth(\tau\vartheta).$
This expression is strictly negative because
$x\mapsto x\coth x$ is strictly increasing on
$(0,\infty)$. Indeed,
$\frac{d}{dx}(x\coth x)
=
\frac{\sinh x\cosh x-x}{\sinh^2x}>0,$
where the numerator is positive for $x>0$,
since it is zero at zero and its derivative is
$2\sinh^2x>0$ for $x>0$.
Thus, every relative slope in
\eqref{eq:psychometric-slope-ratio} strictly
decreases with $\vartheta$, and hence with stakes.
\end{proof}

\begin{proof}[Proof of Lemma \ref{prop:traffic-pivotal}]
Let $M=2^L$ and write $s^\zeta_\theta$ for the probability that $\mu_\zeta$ recommends route $a$. Since $g_\theta\in\{0,1\}$,
$s^\zeta_\theta=(1-\zeta)/2+\zeta g_\theta$. Hence, $s^\zeta_\theta(1-s^\zeta_\theta)=(1-\zeta^2)/4$ for every $\theta$, so the denominator in \eqref{eq:binarycost} is $M(1-\zeta^2)/4$. By \eqref{eq:traffic-cube},
$(s^\zeta)^\top L_Ws^\zeta=\frac12\sum_\theta\sum_\ell(s^\zeta_\theta-s^\zeta_{\theta^{(\ell)}})^2$. The summand is $\zeta^2$ exactly when $g_\theta\neq g_{\theta^{(\ell)}}$ and is zero otherwise. For each $\ell$, the number of directed states with this property is $M\varrho_\ell$. Therefore, $(s^\zeta)^\top L_Ws^\zeta=M\zeta^2\sum_\ell\varrho_\ell/2$. Substitution into \eqref{eq:binarycost} gives
$C_W(\mu_\zeta)=2\kappa\sum_\ell\varrho_\ell\zeta^2/(1-\zeta^2)$.
\end{proof}

\begin{proof}[Proof of Observation \ref{cor:traffic-pivotal-link}]
Fix $\ell$ and write $X_{-\ell}:=\bar\varDelta+\sum_{m\neq\ell}\beta_m\theta_m$. Conditional on $\theta_{-\ell}$, the two states that differ only at link $\ell$ have route gaps $X_{-\ell}+\beta_\ell$ and $X_{-\ell}-\beta_\ell$. Because ties are excluded, their signs differ if and only if
$(X_{-\ell}+\beta_\ell)(X_{-\ell}-\beta_\ell)<0$, equivalently $|X_{-\ell}|<|\beta_\ell|$. Averaging over $\theta_{-\ell}$ gives the stated formula. If link $\ell$ is shared, then $R_{\ell a}=R_{\ell b}$ and hence $\beta_\ell=0$, so the event is empty. Holding the distribution of $X_{-\ell}$ fixed, enlarging $|\beta_\ell|$ weakly enlarges the event $\{|X_{-\ell}|<|\beta_\ell|\}$, proving the final claim.
\end{proof}

\begin{proof}[Proof of Lemma \ref{prop:traffic-common-link}]
If $\sum_\theta s_\theta(1-s_\theta)=0$, then every $s_\theta$ belongs to $\{0,1\}$, so the rule is deterministic. Because the hypercube is connected, any nonconstant deterministic rule perfectly reveals a nonconstant state feature and therefore has infinite cost by Observation \ref{prop:perfect}. Hence, a finite-cost rule with zero denominator must be constant, in which case it is already independent of every shared-link condition and the conclusion is immediate. We may therefore suppose that $\sum_\theta s_\theta(1-s_\theta)>0$. It is enough to eliminate one shared link at a time. Fix a link $\ell$ with $R_{\ell a}=R_{\ell b}$, so $\varDelta_\theta=\varDelta_{\theta^{(\ell)}}$ for every $\theta$. Given a finite-cost rule $s$, define $\widetilde s_\theta=(s_\theta+s_{\theta^{(\ell)}})/2$. Then, $\widetilde s_\theta=\widetilde s_{\theta^{(\ell)}}$, and pairing states that differ only in coordinate $\ell$ gives $\sum_\theta\varDelta_\theta\widetilde s_\theta=\sum_\theta\varDelta_\theta s_\theta$. Thus, the expected travel payoff is unchanged.

Write $N(s)=s^\top L_Ws$ and $D(s)=\sum_\theta s_\theta(1-s_\theta)$. For every $x,y\in[0,1]$, concavity of $q(x)=x(1-x)$ gives $2q((x+y)/2)\ge q(x)+q(y)$. Applying this to each $\ell$-pair yields $D(\widetilde s)\ge D(s)$. For the numerator, all edges in coordinate $\ell$ contribute zero under $\widetilde s$. Fix $m\neq\ell$ and a two-dimensional face generated by coordinates $\ell$ and $m$. Denote its values by $x:=s_\theta$, $y:=s_{\theta^{(\ell)}}$, $u:=s_{\theta^{(m)}}$, and $v:=s_{\theta^{(\ell,m)}}$. The two $m$-edges contribute $(x-u)^2+(y-v)^2$ under $s$ and
$2[((x+y)-(u+v))/2]^2$ under $\widetilde s$. Convexity of the square implies
$2[((x+y)-(u+v))/2]^2\le (x-u)^2+(y-v)^2$. Summing over all such faces and all $m\neq\ell$ gives $N(\widetilde s)\le N(s)$. Moreover, if $s_\theta\neq s_{\theta^{(\ell)}}$ for some $\theta$, the reduction in $N$ is strict, since
averaging eliminates a strictly positive contribution
from an edge in coordinate $\ell$, while weakly reducing
all remaining edge contributions. Since $D(\widetilde s)\ge D(s)>0$, \eqref{eq:binarycost} implies $C_W(\widetilde s)\le C_W(s)$. The averaging operators associated with different link coordinates commute.
Thus, once a rule has been made invariant to the condition of one shared link, averaging over another shared link preserves that invariance. Iterating over all shared links proves the result.
\end{proof}

\begin{proof}[Proof of Observation \ref{cor:traffic-system-time}]
By Proposition \ref{thm:traffic-equilibrium}, both routes
receive equal traffic when their conditions coincide,
while the route in good condition receives share
$p=p_\kappa$ when conditions differ. Since the four states
are equally likely,
$T(\kappa)=
\frac{f_{-1}(1/2)+f_1(1/2)}{4}
+\frac12\left[
p_\kappa f_{-1}(p_\kappa)
+(1-p_\kappa)f_1(1-p_\kappa)
\right].$
Regarding this expression as a function $\mathcal T(p)$
of the share $p$ gives
$\mathcal T'(p)
=\frac12\left[
-2\sigma+(1+\gamma)
\bigl(b_{-1}p^\gamma-b_1(1-p)^\gamma\bigr)
\right]
=\frac12\left[
2\gamma\sigma-(1+\gamma)\varDelta(p)
\right].$
Since $\varDelta$ is strictly decreasing,
$\mathcal T'$ is strictly increasing.

If $\sigma=0$, then $\mathcal T'(p)<0$ for all
$p\in(1/2,p^0)$, where $\varDelta(p^0)=0$.
Because $p_\kappa$ is strictly decreasing in $\kappa$,
$T(\kappa)=\mathcal T(p_\kappa)$ is strictly increasing
in $\kappa$.

Suppose instead that $\sigma>0$. Since
$\varDelta(1/2)>2\sigma$,
$\mathcal T'(1/2)<0$, but
$\mathcal T'(p^0)=\gamma\sigma>0$.
Thus, there is a unique $p^*\in(1/2,p^0)$
at which $\mathcal T$ attains its minimum, satisfying
$\varDelta(p^*)=2\gamma\sigma/(1+\gamma)$.
Setting $\kappa^*:=\varDelta(p^*)/H(p^*)>0$,
where $H$ is defined in the preceding proof,
the unique solution to $\varDelta(p_\kappa)=
\frac{16\kappa(p_\kappa-1/2)}
{[1-2(p_\kappa-1/2)^2]^2}$
at $\kappa^*$ is $p^*$.
Strict monotonicity of $p_\kappa$ then gives the claimed
uniqueness of $\kappa^*$ and the monotonicity of
$T(\kappa)$ on either side of it.
\end{proof}

\subsection{Proofs of technical lemmas}\label{ass:tproof}

\begin{proof}[Proof of Lemma \ref{prop:lapid}]
By definition,
$(L_W)_{ii}=\sum_{j\neq i}w_{ij}$ and $
(L_W)_{ij}=-w_{ij}$ $(i\neq j).$
Hence,
$f^\top L_Wf
=
\sum_i f_i^2\sum_{j\neq i}w_{ij}
-
\sum_{i\neq j}w_{ij}f_if_j.$
Then,
$\sum_i f_i^2\sum_{j\neq i}w_{ij}
=
\sum_{i<j}w_{ij}(f_i^2+f_j^2)$
and
$\sum_{i\neq j}w_{ij}f_if_j
=
2\sum_{i<j}w_{ij}f_if_j,$ by symmetry of $W$.
Thus,
$f^\top L_Wf
=
\sum_{i<j}
w_{ij}(f_i^2+f_j^2-2f_if_j)
=
\sum_{i<j}w_{ij}(f_i-f_j)^2.$
Every summand is nonnegative, so $L_W\succeq0$. Finally, every row of $L_W$ sums
to zero, and hence $L_W\one=0$.
\end{proof}
\begin{proof}[Proof of Lemma \ref{prop:tracepair}]
For $b_{ij}=e_i-e_j$,
$L_W
=
\sum_{i<j}w_{ij}b_{ij}b_{ij}^\top,$ so $\Tr(L_WQ)=
\sum_{i<j}w_{ij}
\Tr(b_{ij}b_{ij}^\top Q)=
\sum_{i<j}w_{ij}b_{ij}^\top Qb_{ij}=
\sum_{i<j}w_{ij}\delta_{ij}(Q).$
If $Q=\sum_r\tau_rv_rv_r^\top$, then linearity and cyclicity of the trace imply
$\Tr(L_WQ)=
\sum_r\tau_r\Tr(L_Wv_rv_r^\top)=
\sum_r\tau_rv_r^\top L_Wv_r=
\sum_r\tau_rD_W(v_r),$
where the final equality follows from Lemma \ref{prop:lapid}.
\end{proof}

\begin{proof}[Proof of Lemma \ref{lem:pred-equivalence}]
Fix an imperfect experiment $\mu$ and $f\in\R^n$.
For each signal with $m_\mu(s)>0$, the minimizing forecast
is $g(s)=p_s^\top f$. The law of total variance and
\eqref{eq:K} give
$\mathcal R_\mu(f)=n^{-1}f^\top(I_0-K_\mu)f$.
For $f\in\cH$, since $I_0f=f$ and
$I-K_\mu=(I+Q_\mu)^{-1}$, this yields
$\mathcal R_\mu(f)=n^{-1}f^\top(I+Q_\mu)^{-1}f$. Thus, $\mu$ and $\nu$ are predictively equivalent if
and only if $f^\top(K_\mu-K_\nu)f=0$ for every
$f\in\R^n$. Write $H:=K_\mu-K_\nu$. Taking $f=e_i$ gives
$H_{ii}=0$ for every $i$, while taking
$f=e_i+e_j$ for $i\neq j$ gives
$0=H_{ii}+H_{jj}+2H_{ij}=2H_{ij}$,
by symmetry. Thus, $H=0$, and the converse
is immediate. Finally,
$Q_\mu=K_\mu(I-K_\mu)^{-1}$ and
$K_\mu=Q_\mu(I+Q_\mu)^{-1}$ establish equivalence
between $K_\mu=K_\nu$ and $Q_\mu=Q_\nu$.
\end{proof}

\begin{proof}[Proof of Lemma \ref{lem:add-equivalence}]
Since adding a constant to $f$ affects neither prediction
error, it suffices to consider $f\in\cH$. All expectations
below are taken under the uniform reference distribution
and the product experiment $\mu\otimes\nu$.
The minimum defining $\mathcal R_{\mu,\nu}^{\otimes}(f)$
is attained because additive predictors form a
finite-dimensional linear subspace of $L^2$.
Moreover, centering both predictors weakly reduces the
prediction error, so choose centered minimizing predictors
$g(s)$ and $h(t)$. Define
$a_i:=\E[g(s)|\theta=i]$,
$b_i:=\E[h(t)|\theta=i]$, and $r:=f-a-b$.
By construction, $a,b,r\in\cH$.
The regression's normal equations and conditional
independence give
$g(s)=\E[(f-b)_\theta|s]$ and
$h(t)=\E[(f-a)_\theta|t]$ a.s. For any $k\in\cH$, Bayes rule and \eqref{eq:K} yield
$\E[\E[k_\theta|s]|\theta=i]
=n\sum_s m_\mu(s)p_s(i)p_s^\top k
=(K_\mu k)_i$, where the last equality follows from
$\sum_s m_\mu(s)p_s=\pi$ and $\pi^\top k=0$.
Hence, $a=K_\mu(f-b)=K_\mu(r+a)$ and
$b=K_\nu(r+b)$. Since both experiments are imperfect,
$a=Q_\mu r$ and $b=Q_\nu r$. Substituting into
$f=r+a+b$ gives $r=(I+Q_\mu+Q_\nu)^{-1}f$.
By orthogonality of the residual to the
fitted value,
$\mathcal R_{\mu,\nu}^{\otimes}(f)
=\E[f_\theta(f_\theta-g(s)-h(t))]
=n^{-1}f^\top r
=n^{-1}f^\top(I+Q_\mu+Q_\nu)^{-1}f$.
\par By Lemma \ref{lem:pred-equivalence}, additive
equivalence holds if and only if $f^\top Hf=0$
 $\forall f\in\cH$, where
$H:=(I+Q_\xi)^{-1}-(I+Q_\mu+Q_\nu)^{-1}$.
Since $H\one=0$, we have
$f^\top Hf=(I_0f)^\top H(I_0f)=0$ $\forall f\in\R^n$.
As in the proof of Lemma \ref{lem:pred-equivalence},
taking $f=e_i$ and $f=e_i+e_j$ gives $H=0$.
Taking inverses yields $Q_\xi=Q_\mu+Q_\nu$,
and the converse is immediate.
\end{proof}

\begin{proof}[Proof of Lemma \ref{lem:traffic-convexity}]
Write $y:=s-\frac12\one$, $a:=M/4$, $d:=a-\|y\|^2>0$, and $q:=y^\top L_Wy$. Apart from $\kappa$, the cost is $F(y)=q/d$. For any direction $h$,  differentiation gives
$h^\top\nabla^2F(y)h
 =\frac{2h^\top L_Wh}{d}
 +\frac{8(h^\top L_Wy)(h^\top y)}{d^2}
 +\frac{2q\|h\|^2}{d^2}
 +\frac{8q(h^\top y)^2}{d^3}.$
Since $L_W\succeq0$, Cauchy-Schwarz for the semidefinite bilinear form induced by $L_W$ gives
$|h^\top L_Wy|\le\sqrt{(h^\top L_Wh)q}$. Therefore,
$h^\top\nabla^2F(y)h
 \ge
 \frac{2}{d}
 \big(\sqrt{h^\top L_Wh}-\frac{2\sqrt q\,|h^\top y|}{d}\big)^2
 +\frac{2q\|h\|^2}{d^2}\ge0.$
Thus, $F$ is convex. If $W$ is connected and $s$ is nonconstant, then $q=y^\top L_Wy>0$ by Lemma \ref{prop:lapid}; hence the final term above is strictly positive for every nonzero $h$, so the Hessian is positive definite. It follows that the restriction of $F$ to any nontrivial line segment
containing a nonconstant point is strictly convex.
\end{proof}

\begin{proof}[Proof of Lemma \ref{lem:regime-change-existence}]
Write $\varDelta=\varDelta_\Psi$ and, for a nonconstant feasible rule
$s$, let $N(s):=\int_0^1(s'(x))^2dx$ and
$D(s):=\int_0^1s(x)(1-s(x))dx$. If $D(s)=0$, then
$s(x)\in\{0,1\}$ almost everywhere. Every element of $H^1([0,1])$
has a continuous representative, and the continuous image of the connected
interval $[0,1]$ is connected. Therefore, such a rule must be either
$s\equiv0$ or $s\equiv1$, which justifies the stated extension of the cost.

Let $(s_m)$ be a maximizing sequence. Since $s\equiv0$ is feasible and has
objective value zero, the supremum is nonnegative, and the sequence may be
chosen so that its objective value is at least $-1$ for every sufficiently
large $m$. Because $\varDelta(x)\leq1-t<1$ and $0\leq s_m\leq1$, the gross
payoff $\int_0^1\varDelta(x)s_m(x)dx$ is bounded above by one. It follows
that the information cost of every sufficiently large member of the
maximizing sequence is bounded above by two. Since
$D(s_m)\leq1/4$, this implies $N(s_m)\leq1/(2\kappa)$ whenever $s_m$
is nonconstant; the same bound holds trivially for a constant rule because
then $N(s_m)=0$. Also, $\|s_m\|_{L^2}\leq1$. Hence, $(s_m)$ is bounded in
$H^1([0,1])$.

The bound on $N(s_m)$ implies a uniform bound on $\|s_m'\|_{L^2}$.
Hence, for every $x,y\in[0,1]$, Cauchy-Schwarz gives
$|s_m(x)-s_m(y)|
\leq
\|s_m'\|_{L^2}|x-y|^{1/2}.$
Since also $0\leq s_m\leq1$, the sequence is uniformly bounded and
equicontinuous. The Arzel\`a-Ascoli theorem therefore yields a subsequence,
which we continue to denote by $(s_m)$, converging uniformly to some
continuous $s:[0,1]\to[0,1]$.

The sequence $(s_m')$ is bounded in $L^2([0,1])$, so, after taking a further
subsequence if necessary, $s_m'\rightarrow g$ weakly in $L^2$ for some
$g\in L^2([0,1])$. For every smooth compactly supported test function
$\phi$,
$\int_0^1 s_m\phi'dx
=
-\int_0^1 s_m'\phi dx.$
Uniform convergence on the left and weak $L^2$ convergence on the right
imply
$\int_0^1 s\phi' dx
=
-\int_0^1 g\phi dx.$
Thus, $g$ is the weak derivative of $s$, so $s\in H^1([0,1])$ and
$s\in\mathcal S$. Moreover, weak lower semicontinuity of the $L^2$ norm gives
$N(s)=\|s'\|_{L^2}^2
\leq
\liminf_m\|s_m'\|_{L^2}^2
=
\liminf_m N(s_m).$
Finally, uniform convergence implies
$D(s_m)\to D(s)$ and $\int_0^1\varDelta(x)s_m(x)dx
\to
\int_0^1\varDelta(x)s(x)dx.$

If $D(s)>0$, these facts imply
$N(s)/D(s)\leq\liminf_m N(s_m)/D(s_m)$. If $D(s)=0$, the preceding
argument shows that $s$ is one of the two constant rules, whose extended
cost is zero, so lower semicontinuity holds in this case as well.
Consequently the information-cost functional is lower semicontinuous along
the subsequence, while the gross-payoff functional is continuous. The
objective is therefore upper semicontinuous, and its value at $s$ is at
least the limit superior of the values along the maximizing sequence.
Thus, $s$ attains the supremum.
\end{proof}

\begin{proof}[Proof of Lemma \ref{lem:garbling}]
Since $\mu$ Blackwell dominates $\nu$, there exists a stochastic garbling of the signal generated by $\mu$ into the signal generated by $\nu$. Let $S$ denote the original signal and $Z$ the garbled signal. Fix any $f\in\cH$. The tower property gives
$\E[f_\theta|Z]
=
\E\bigl[\E[f_\theta|S]|Z\bigr].$
Conditional Jensen implies
$\E\left[\E[f_\theta|Z]^2\right]
\leq
\E\left[\E[f_\theta|S]^2\right].$
Since $f$ has zero mean under the uniform reference
distribution, each side is the variance of the corresponding
conditional expectation. By Lemma \ref{prop:Kmeaning},
these variances equal $n^{-1}f^\top K_\nu f$ and
$n^{-1}f^\top K_\mu f$, respectively. Hence,
$f^\top K_\nu f\leq f^\top K_\mu f$ for every
$f\in\cH$, which establishes the Loewner-order
inequality $K_\nu\preceq K_\mu$ 
on $\cH$ \citep[][p. 177]{lowner1934monotone}.
\end{proof}

\begin{proof}[Proof of Lemma \ref{lem:Qmono}]
The inequalities imply
$0\prec I_0-B\preceq I_0-A.$
For positive definite matrices, inversion reverses Loewner order \citep[][p. 177]{lowner1934monotone}. To verify this, suppose $0\prec X\preceq Y$. Then,
$X^{-1/2}YX^{-1/2}\succeq I_0.$
Taking inverses gives
$X^{1/2}Y^{-1}X^{1/2}\preceq I_0,$
and multiplying on the left and right by $X^{-1/2}$ yields $Y^{-1}\preceq X^{-1}$. Applying this to $X=I_0-B$ and $Y=I_0-A$ gives
$(I_0-A)^{-1}\preceq(I_0-B)^{-1}.$
Subtracting $I_0$ from both sides and using
$A(I_0-A)^{-1}=(I_0-A)^{-1}-I_0$
and the analogous identity for $B$ proves the result.
\end{proof}

\subsection{Proofs for Appendices \ref{sec:boundary} and \ref{sec:comparisons}}\label{app:oappproof}
\begin{proof}[Proof of Observation \ref{prop:zero}]
Because $L_W\succeq0$ and $Q\succeq0$,
$\Tr(L_WQ)
=
\Tr(L_W^{1/2}QL_W^{1/2})\geq0.$
The matrix $L_W^{1/2}QL_W^{1/2}$ is positive semidefinite. Its trace is zero if and only if the matrix itself is zero. Thus,
$c_W(Q)=0
\Longleftrightarrow
L_W^{1/2}QL_W^{1/2}=0.$
Since
$L_W^{1/2}QL_W^{1/2}
=
(Q^{1/2}L_W^{1/2})^\top(Q^{1/2}L_W^{1/2}),$
this is equivalent to
$Q^{1/2}L_W^{1/2}=0.$
Taking transposes gives $L_W^{1/2}Q^{1/2}=0$. Hence, every vector in $\operatorname{range}(Q^{1/2})=\operatorname{range}(Q)$ lies in $\ker(L_W^{1/2})=\ker(L_W)$. Thus, $c_W(Q)=0
\iff
\operatorname{range}(Q)\subseteq\ker(L_W).$ If $W$ is connected, Lemma \ref{prop:lapid} implies $\ker(L_W)=\operatorname{span}\{\one\}$. But $Q\one=0$ and $Q$ is symmetric, so $\operatorname{range}(Q)\subseteq\cH$. The only vector lying in both $\cH$ and $\operatorname{span}\{\one\}$ is zero. Hence, the range of $Q$ is $\{0\}$, so $Q=0$. The converse is immediate.
\end{proof}

\begin{proof}[Proof of Observation \ref{prop:perfect}]
Let $\widetilde f$ be a nonconstant feature perfectly revealed by $\mu$. Subtract its uniform mean and normalize to obtain $f\in\cH$ with $\|f\|_2=1$. Perfect revelation is preserved by this affine transformation, so $f_\theta$ is measurable with respect to the experiment's signal and hence $\E[f_\theta|s]=f_\theta$ almost surely. Therefore,
$\Var(\E[f_\theta|s])=\Var(f_\theta)$, and hence $R_\mu^2(f)=1$. Lemma \ref{prop:Kmeaning} implies
$f^\top K_\mu f=f^\top f$. Since $K_\mu\one=0$ and the restriction of $K_\mu$ to $\cH$ is bounded above by the identity, $I-K_\mu\succeq0$. Hence, $f^\top(I-K_\mu)f=0,$
which implies $(I-K_\mu)^{1/2}f=0$ and therefore $K_\mu f=f$.

For $\varepsilon\in(0,1)$, let $\mu_\varepsilon$ be the experiment that runs $\mu$ with probability $1-\varepsilon$ and otherwise produces a distinct uninformative signal. Then
$K_{\mu_\varepsilon}=(1-\varepsilon)K_\mu$. Hence, $f$ is an eigenvector of $K_{\mu_\varepsilon}$ with eigenvalue $1-\varepsilon$, and its predictive-precision eigenvalue is $(1-\varepsilon)/\varepsilon$. Let $v:=f/\|f\|_2$. Since $W$ is connected and $v$ is nonconstant, Lemma \ref{prop:lapid} gives $v^\top L_Wv>0$. By Lemma \ref{prop:tracepair},
$C_W(\mu_\varepsilon)
\geq
\kappa\frac{1-\varepsilon}{\varepsilon}v^\top L_Wv.$
The right-hand side diverges to infinity as $\varepsilon\downarrow0$. By the definition of the extended cost in Appendix \ref{sec:boundary}, the supremum over these regularizations is therefore infinite, so $C_W(\mu)=\infty$.
\end{proof}

\begin{proof}[Proof of Observation \ref{prop:experiment-existence}]
First, the weak Blackwell monotonicity property
in Proposition \ref{prop:blackwell} extends
to arbitrary experiments. Indeed, if $\mu$ Blackwell dominates $\nu$,
the law of total variance gives
$K_\mu\succeq K_\nu$. For every $\beta\in[0,1)$,
$(I-\beta K_\mu)^{-1}\succeq
(I-\beta K_\nu)^{-1}.$
Since $L_W\succeq0$, multiplying the difference by $L_W$
and taking the trace preserves the inequality.
Taking the supremum over $\beta$ in the definition of the
extended cost yields $C_W(\mu)\geq C_W(\nu)$. By this monotonicity, it is without loss to identify each
signal with an optimal action following that signal:
the resulting garbling preserves gross instrumental
value and weakly reduces information cost. Thus, it
suffices to consider experiments with signal set $A$,
represented by conditional probabilities
$\mu_i(a)$ in the compact set $\Delta(A)^n$. For each $a\in A$, let
$x_a:=(\mu_1(a),\ldots,\mu_n(a))^\top$.
By \eqref{eq:K} and Bayes rule,
$K_\mu
=
\sum_{a:\one^\top x_a>0}
\frac{x_ax_a^\top}{\one^\top x_a}
-\frac{\one\one^\top}{n}.$
The map $x\mapsto xx^\top/(\one^\top x)$ is continuous
on $\R_+^n\setminus\{0\}$ and extends continuously to
zero by assigning the zero matrix there, since
$\|\frac{xx^\top}{\one^\top x}\|_2
=
\frac{\|x\|_2^2}{\one^\top x}
\leq\one^\top x$, so $\mu\mapsto K_\mu$ is continuous.
The extended cost is lower semicontinuous in $K_\mu$
and hence in $\mu$. Also, $\mathcal I_q(\mu;u)$
is continuous in $\mu$, since it is a finite sum of
maxima of finitely many linear functions, minus a
constant. Hence,
$v\mathcal I_q(\mu;u)-C_W(\mu)$ is upper semicontinuous
on $\Delta(A)^n$. Since an uninformative experiment
yields zero net value, the maximum is finite and attained.

It remains to establish that admitting possibly perfect
experiments does not change the supremum in
\eqref{eq:net-information-value}. Let $\mu$ be any
finite-cost experiment and let $\alpha\cdot\mu$ denote
its dilution for $\alpha\in[0,1)$. By construction,
$K_{\alpha\cdot\mu}=\alpha K_\mu$ and $\mathcal I_q(\alpha\cdot\mu;u)
=\alpha\mathcal I_q(\mu;u).$
By Lemma \ref{prop:Kmeaning}, every eigenvalue of
$K_\mu$ is at most one, so $\alpha\cdot\mu$ is imperfect.
The definition of the extended cost gives
$\lim_{\alpha\uparrow1}C_W(\alpha\cdot\mu)
=C_W(\mu),$
because the expression inside the supremum is
nondecreasing in $\alpha$. Hence,
$\lim_{\alpha\uparrow1}
\big[v\mathcal I_q(\alpha\cdot\mu;u)
-C_W(\alpha\cdot\mu)\big]
=
v\mathcal I_q(\mu;u)-C_W(\mu).$
Every finite-cost experiment can therefore be
approximated in net value by imperfect experiments.
Since an optimizer over all experiments has finite cost,
the two optimization domains yield the same value.

Finally, suppose $W$ is connected. If an experiment
is not imperfect, Lemma \ref{prop:Kmeaning} implies
that $K_\mu$ has a unit eigenvector $f\in\cH$ with
eigenvalue one. Thus, $R_\mu^2(f)=1$, so
$\E[\Var(f_\theta|s)]=0$ by \eqref{eq:r2}.
Consequently, the signal perfectly reveals the
nonconstant feature $f$. Observation \ref{prop:perfect}
then implies $C_W(\mu)=+\infty$, ruling out such an
experiment as an optimizer. Hence, the maximum is
attained by an imperfect experiment.
\end{proof}

\begin{proof}[Proof of Observation \ref{prop:inverse-square}]
Equal link difficulty means that there is a constant $c>0$ such that
$w_{ij}(i-j)^2=c$ for every $i<j.$
This condition is equivalent, pair by pair, to
$w_{ij}=\frac{c}{(i-j)^2},$
which proves the first claim in both directions. Under this representation, Lemma \ref{prop:lapid} gives
$D_W(x)
=
\sum_{i<j}w_{ij}(i-j)^2
=
\sum_{i<j}c
=
\frac{n(n-1)}{2}c.$
Hence, $D_W(x)=\bar d$ if and only if
$c=\frac{2\bar d}{n(n-1)}$.
\end{proof}

\begin{proof}[Proof of Observation \ref{prop:continuum}]
Write $C_h(\mu)=\kappa N_h/D_h$, where
$N_h:=\sum_{i=0}^{N-1}a(x_i+h/2)
\big(\frac{\mu(x_{i+1})-\mu(x_i)}{h}\big)^2$
and $D_h:=\sum_{i=0}^{N}\mu(x_i)(1-\mu(x_i))$.
For any $g\in L^2([0,1])$, let $g_h$ equal
$h^{-1}\int_{x_i}^{x_{i+1}}g(y)dy$ on each
interval $[x_i,x_{i+1})$. Jensen's inequality
gives $\|g_h\|_2\leq\|g\|_2$.
For any continuous $b$, uniform continuity gives
$\|b_h-b\|_2\to0$. Since
$\|g_h-g\|_2\leq2\|g-b\|_2+\|b_h-b\|_2$
and continuous functions are dense in $L^2([0,1])$,
it follows that $\|g_h-g\|_2\to0$.

By absolute continuity,
$\frac{\mu(x_{i+1})-\mu(x_i)}{h}
=h^{-1}\int_{x_i}^{x_{i+1}}\mu'(y)dy$.
Let $g=\mu'$ and set $a_h$ equal to
$a(x_i+h/2)$ on each grid interval so that
$hN_h=\int_0^1a_h(x)g_h(x)^2dx$.
Since $\|a_h-a\|_\infty\to0$ and
$\int_0^1|g_h^2-g^2|dx
\leq\|g_h-g\|_2(\|g_h\|_2+\|g\|_2)\to0$,
$hN_h\to\int_0^1a(x)(\mu'(x))^2dx$. Since $\mu$ is continuous,
$\mu(1-\mu)$ is continuous, so
$hD_h\to\int_0^1\mu(x)(1-\mu(x))dx$,
where the extra endpoint contributes at most $h/4$.
By assumption, this limit is strictly positive, so $D_h>0$ for all sufficiently small $h$ and
$\lim_{h\downarrow0}C_h(\mu)
=\kappa\lim_{h\downarrow0}(hN_h)/(hD_h)
=\kappa
\frac{\int_0^1a(x)(\mu'(x))^2dx}
{\int_0^1\mu(x)(1-\mu(x))dx}$.
\end{proof}

\begin{proof}[Proof of Observation \ref{prop:finite-signal-continuum}]
Fix $h=1/N$ and write $n=N+1$. Let $P_h$ be the $n\times m$ matrix whose
$i$th row is $\mu(x_i)^\top$, let
$\bar\mu_h:=n^{-1}P_h^\top\one$, let
$A_h:=P_h-\one\bar\mu_h^\top$, and let
$D_h:=\operatorname{diag}(\bar\mu_h)$. Since every coordinate of
$\mu(x)$ is strictly positive on the compact interval $[0,1]$, every
coordinate of $\bar\mu_h$ is strictly positive.

We first express predictive precision in signal coordinates. Under the uniform
reference distribution, Bayes rule and \eqref{eq:K} give
$K_h=n^{-1}A_hD_h^{-1}A_h^\top$. Define
$Z_h:=n^{-1/2}A_hD_h^{-1/2}$ and
$R_h:=D_h-n^{-1}A_h^\top A_h$. Then $K_h=Z_hZ_h^\top$ and
$I_m-Z_h^\top Z_h=D_h^{-1/2}R_hD_h^{-1/2}$.

The matrix $R_h$ is positive definite. Indeed, expansion gives
$R_h=n^{-1}\sum_i[\operatorname{diag}(\mu(x_i))-\mu(x_i)\mu(x_i)^\top]
+\bar\mu_h\bar\mu_h^\top$. For any vector $z$, the quadratic form generated
by each matrix
$\operatorname{diag}(\mu(x_i))-\mu(x_i)\mu(x_i)^\top$ is the variance,
under the full-support distribution $\mu(x_i)$, of the coordinates of $z$.
It is therefore nonnegative and vanishes if and only if $z$ is constant
across signal realizations. If a nonzero constant vector makes the first
term vanish, the second term is strictly positive because
$\bar\mu_h^\top\mathbf 1_m=1$. Hence, $R_h\succ0$.

The matrix identity
$ZZ^\top(I-ZZ^\top)^{-1}=Z(I-Z^\top Z)^{-1}Z^\top$
therefore applies to $Z_h$. Substituting the preceding expressions gives
$Q_h=n^{-1}A_hR_h^{-1}A_h^\top$. If $L_h$ denotes the weighted path
Laplacian, cyclicity of the trace then gives
$C_h(\mu)=\kappa n^{-1}\Tr(R_h^{-1}A_h^\top L_hA_h)$.

Centering has no effect on differences across adjacent grid points. Hence
$A_h^\top L_hA_h$ is the sum, over $i=0,\ldots,N-1$, of
$a(x_i+h/2)h^{-2}[\mu(x_{i+1})-\mu(x_i)]
[\mu(x_{i+1})-\mu(x_i)]^\top$. Since $\mu'$ and $a$ are uniformly
continuous on $[0,1]$, the standard Riemann-sum argument, together with
$nh\to1$, implies
$n^{-1}A_h^\top L_hA_h\to\mathcal G_a(\mu)$. Next, $\bar\mu_h\to\bar\mu:=\int_0^1\mu(x)dx$, while
$n^{-1}A_h^\top A_h$ converges to
$\int_0^1[\mu(x)-\bar\mu][\mu(x)-\bar\mu]^\top dx$. It follows that
$R_h$ converges to
$\widetilde R:=\mathcal R(\mu)+\bar\mu\bar\mu^\top$.
The same variance argument used above implies that
$\ker\mathcal R(\mu)=\operatorname{span}\{\mathbf 1_m\}$ and that
$\widetilde R\succ0$. Thus, $R_h^{-1}\to\widetilde R^{-1}$, and
the preceding limits imply
$C_h(\mu)\to\kappa\Tr(\widetilde R^{-1}\mathcal G_a(\mu))$.

It remains to show that $\widetilde R^{-1}$ can be replaced by
$\mathcal R(\mu)^\dagger$ inside this trace. Let
$T:=\{u\in\mathbb R^m:\mathbf 1_m^\top u=0\}$ and fix $u\in T$.
Set $z_0:=\mathcal R(\mu)^\dagger u$ and
$z:=z_0-(\bar\mu^\top z_0)\mathbf 1_m$. Since
$\mathcal R(\mu)\mathbf 1_m=0$ and
$\mathcal R(\mu)\mathcal R(\mu)^\dagger u=u$, we have
$\mathcal R(\mu)z=u$. Moreover,
$\bar\mu^\top z=0$ because $\bar\mu^\top\mathbf 1_m=1$.
Thus, $\widetilde Rz=u$, so $\widetilde R^{-1}u=z$. For any $v\in T$,
the equality $v^\top\mathbf 1_m=0$ then gives
$v^\top\widetilde R^{-1}u=v^\top\mathcal R(\mu)^\dagger u$.
Since $\mathbf 1_m^\top\mu'(x)=0$ for every $x$, the range of
$\mathcal G_a(\mu)$ is contained in $T$. Therefore
$\Tr(\widetilde R^{-1}\mathcal G_a(\mu))
=\Tr(\mathcal R(\mu)^\dagger\mathcal G_a(\mu))$, which proves the
claimed limit.

Finally, suppose $m=2$ and
$\mu(x)=(\mu_1(x),1-\mu_1(x))^\top$. Writing
$D:=\int_0^1\mu_1(x)(1-\mu_1(x))dx$, we have
$\mathcal R(\mu)=D(1,-1)^\top(1,-1)$ and
$\mathcal R(\mu)^\dagger=(4D)^{-1}(1,-1)^\top(1,-1)$.
Since $\mu'(x)=(\mu_1'(x),-\mu_1'(x))^\top$, it follows directly that
$\mu'(x)^\top\mathcal R(\mu)^\dagger\mu'(x)
=(\mu_1'(x))^2/D$. Substitution gives \eqref{eq:continuouscost}.
\end{proof}

\begin{proof}[Proof of Observation \ref{prop:gaussian-nesting}]
Because the posterior covariance $\Sigma$ is independent of the realized signal,
the law of total covariance gives
$\Var(\E[X|S])=\Sigma_0-\Sigma$. Hence,
$K_\mu^G=I-\Sigma_0^{-1/2}\Sigma\Sigma_0^{-1/2}$.
Put $A:=\Sigma_0^{-1/2}\Sigma\Sigma_0^{-1/2}$, which is positive
definite. Then,
$Q_\mu^G=(I-A)A^{-1}=A^{-1}-I
=\Sigma_0^{1/2}(\Sigma^{-1}-\Sigma_0^{-1})\Sigma_0^{1/2}$.
Cyclicity of the trace therefore gives
$C_\Gamma^G(\mu)
=\kappa\Tr(\Sigma_0^{1/2}\Gamma\Sigma_0^{1/2}
[\Sigma^{-1}-\Sigma_0^{-1}])$, proving the first claim. If
$\Gamma=\frac{\theta}{4\kappa}\Sigma_0^{-1}$, then
$\kappa\Sigma_0^{1/2}\Gamma\Sigma_0^{1/2}
=\frac{\theta}{4}I$, and substitution immediately yields
$C_\Gamma^G(\mu)
=\frac{\theta}{4}\{\Tr(\Sigma^{-1})-\Tr(\Sigma_0^{-1})\}$, so the stated calibration is sufficient. To prove necessity, suppose that the two costs are equal for every positive-definite
$\Sigma\preceq\Sigma_0$, and define
$H:=\kappa\Sigma_0^{1/2}\Gamma\Sigma_0^{1/2}-\frac{\theta}{4}I$.
For every positive-semidefinite matrix $\Delta$, the matrix
$\Sigma:=(\Sigma_0^{-1}+\Delta)^{-1}$ is positive definite and satisfies
$\Sigma\preceq\Sigma_0$, while
$\Sigma^{-1}-\Sigma_0^{-1}=\Delta$. Equality of the two costs therefore
implies $\Tr(H\Delta)=0$ for every $\Delta\succeq0$. In particular, taking
$\Delta=vv^\top$ for an arbitrary vector $v$ gives $v^\top Hv=0$ for every
$v$. Taking $v=e_i$ and $v=e_i+e_j$ as in the proof of
Lemma \ref{lem:pred-equivalence} gives $H=0$. Thus,
$\kappa\Sigma_0^{1/2}\Gamma\Sigma_0^{1/2}=\frac{\theta}{4}I$, and
multiplying on both sides by $\Sigma_0^{-1/2}$ yields
$\Gamma=\frac{\theta}{4\kappa}\Sigma_0^{-1}$. This proves necessity and
completes the proof.
\end{proof}

\end{document}